\documentclass[onecolumn,aps,prd,superscriptaddress, nofootinbib,notitlepage,10pt]{revtex4-2}
\usepackage{silence}
\usepackage{times, mathrsfs, amsmath, amsfonts, graphics, graphicx, cancel, color, amsthm, bbm, mathtools, amssymb, physics}
\usepackage{upgreek} 
\usepackage{accents}
\usepackage{dcolumn}
\usepackage{bm}
\usepackage{comment}
\usepackage{tikz}
\usepackage[normalem]{ulem}
\usepackage[dvipsnames]{xcolor}
\usepackage{tcolorbox}
\usetikzlibrary{arrows.meta}
\usepackage{setspace}
\usepackage{array}[=2016-10-06]
\usepackage{tabularx}
\usepackage{soul}
\usepackage{cancel}
\usepackage{subcaption}
\usepackage{graphicx}
\usepackage[shortlabels]{enumitem}
\usepackage{tikz-cd}
\usetikzlibrary{arrows.meta, positioning, calc, decorations.pathmorphing, patterns, shadings, backgrounds, fit}

\newtheorem{proposition}{Proposition}
\theoremstyle{definition}
\newtheorem*{definition}{Definition}
\definecolor{qrfgreen}{RGB}{31, 102, 68}
\newtcolorbox{greenbox}{
    colframe=qrfgreen,
    colback=qrfgreen!4!white,
    boxrule=0.8pt,
    arc=5pt,
    left=8pt, right=8pt, top=7pt, bottom=7pt,
    before skip=10pt, after skip=10pt
}

\let\oldparagraph\paragraph
\renewcommand{\paragraph}{\vspace{0.5\baselineskip}\oldparagraph}

\newcommand{\unphysical}[1]{\textcolor{BrickRed}{#1}}

\usepackage[hidelinks]{hyperref}
\usepackage{cleveref}
\hypersetup{
colorlinks=true,
linkcolor=blue,
citecolor=red,
urlcolor=cyan
}

\begin{document}

\title{Quantum physics relative to a single particle
}
\author{Davide Mattei}
\email{davide.mattei@uniroma2.it}
\affiliation{Dipartimento di Fisica, Universit\`a di Roma ``Tor Vergata'' and INFN, Sezione di Roma Tor Vergata, Via della Ricerca Scientifica 1, 00133 Roma, Italy}
 \author{Vittorio D'Esposito}
 \affiliation{Dipartimento di Fisica, Universit\`a di Roma ``Tor Vergata'' and INFN, Sezione di Roma Tor Vergata, Via della Ricerca Scientifica 1, 00133 Roma, Italy}
 \author{Emanuele Panella}
 \affiliation{Dipartimento di Fisica, Universit\`a di Roma ``Tor Vergata'' and INFN, Sezione di Roma Tor Vergata, Via della Ricerca Scientifica 1, 00133 Roma, Italy}
 \author{Giorgio Lo Giudice}
 \affiliation{Dipartimento di Fisica, Universit\`a di Roma ``Tor Vergata'' and INFN, Sezione di Roma Tor Vergata, Via della Ricerca Scientifica 1, 00133 Roma, Italy}
 \author{Flaminia Giacomini}
 \email{flaminia.giacomini@uniroma2.it}
 \affiliation{Dipartimento di Fisica, Universit\`a di Roma ``Tor Vergata'' and INFN, Sezione di Roma Tor Vergata, Via della Ricerca Scientifica 1, 00133 Roma, Italy}

\begin{abstract}
A quantum particle provides a minimal model of a finite-mass reference body whose quantum properties and recoil cannot be neglected. Due to the Heisenberg uncertainty principle, it cannot serve as an ideal quantum reference frame (QRF) for the Galilei group, providing a natural setting in which to investigate the effects of non-ideality on the relational description of many-particle systems. In this article, we define the perspective of a QRF operationally as the structure induced by the available \emph{elementary} instruments, which are the resources defining the \emph{directly} measurable observables. For a system of $N$ particles in phase space, these observables are the positions and momenta relative to the chosen QRF, which together form a relational chart. For ideal QRFs, such as a pair of particles for the Galilei group, the relational chart is canonical, and a notion of independent subsystems is retained. In this setting, our formulation provides a unifying picture of different QRF approaches, in particular recovering the so-called perspectival QRF transformations without imposing constraints on the global symmetry generators. In contrast, the relational chart defined by a single-particle is non-canonical and leads to the \emph{loss of an independent subsystem structure}. We clarify the physical meaning of such a non-canonical structure, which reflects the operational restriction on the available instruments and manifests itself through measurement back-reaction between subsystems sharing the same reference particle. Formally, we realise the perspective of a single particle within that of an ideal two-particle QRF by means of a Stinespring dilation, where the absence of an internal degree of freedom translates into the loss of subsystem independence, and then construct invertible QRF transformations. Finally, we investigate the composition of subsystems and provide a natural resolution of the “paradox of the third-particle”.
\end{abstract}

\maketitle

\section{Introduction}

Physical observables are always described with respect to reference frames, typically regarded as abstract structures that do not enter the physical description. In practice, this is an approximation: reference frames are realised by physical systems and are ultimately subject to quantum theory. Going beyond this approximation motivates the study of quantum reference frames (QRFs). Their study encompasses the connections between symmetry, superselection rules and quantum information~\cite{QRF-QI,Bartlett2009BoundedQRF,QRF-Loveridge, GourSpekkens2008}, relational formulations of quantum mechanics~\cite{Giacomini2019QRF,Vanrietvelde2020changeof, QRF-trinity,CastroRuizOreshkov2025,delahamette2020quantum,PerspectiveNeutral2021}, and the definition of physical observables at the interface between quantum theory and gravity~\cite{Rovelli-Quantum-Reference-Systems, entanglement-clocks-gravity-Ruiz, Giesel2015Scalar, Fewster2025AlgebraType, DeVuyst2025CrossedProducts,GielenOriti2018}. Much of this work has focused on the so-called \emph{ideal} quantum reference frames, which retain an essential property of classical idealised frames: their different orientations are represented by perfectly distinguishable states. Ideal QRFs give rise to many interesting phenomena, most notably the fact that the subsystem structure of a quantum system depends on the choice of QRF \cite{Giacomini2019QRF}. However, perfectly distinguishable orientations typically require an idealised limit of unbounded physical resources~\cite{Bartlett2009BoundedQRF,QRF-Loveridge,EstebanBoundedQRF}, and going beyond this assumption has revealed a range of new effects. For instance, finite-size reference frames have limited resolution and can degrade through repeated use, both of which affect their performance in measurements and quantum communication~\cite{Bartlett2006Degradation,Bartlett2009BoundedQRF,Miyadera2016AccuracySize}. The physical limitations of reference systems are also central to the operational definition of spacetime quantities~\cite{Salecker-Wigner, Amelino-Camelia, Quantum-Geometric-Limit-SQL, entanglement-clocks-gravity-Ruiz}, making non-ideal QRFs particularly relevant to the interface between quantum theory and relativity.

In the context of Galilean quantum mechanics of particles moving in Euclidean space, the relevant symmetry consists of spatial translations and Galilean boosts, which change the external spatial origin and state of rest. An elementary example of a QRF is a quantum particle defining a spatial origin and a state of rest relative to which other (quantum) systems can be described \cite{AharonovKaufherr1984}. Such a particle provides a minimal model of a reference body whose quantum properties and interactions with other systems are explicitly taken into account. Because of the uncertainty principle, however, it is not possible to define a sharp joint observable for both its position and velocity, making such a system fundamentally \emph{non-ideal}, as it does not have enough degrees of freedom to sharply define its orientation with respect to the symmetry group. In the limit of infinitely large mass with respect to the system of interest, the uncertainty relations become negligible, and ideality is recovered. 

Despite its conceptual simplicity, the description relative to a single particle presents several challenges, some of which arise already at the level of classical phase space. To see this, it suffices to consider a simple setup of $N\geq3$ particles in one spatial dimension, described from an external reference frame by canonical pairs ${(x_i,p_i)}_{i=1}^N$, and choose a particle $A$ as a reference for the remaining ones. The relative variables to particle $A$ are then $\big\{(x_i-x_A,p_i-\tfrac{m_i}{m_A}p_A)\big\}_{i\neq A}$ and they do not constitute independent canonical pairs. Quantum-mechanically, this implies that no unitary transformation can simultaneously map the original canonical pairs to these relative variables~\cite{Angelo2011, AngeloRibeiro2012, KnopkiAngelo2025} and, more importantly, that the corresponding relational observable algebras do not define mutually independent subsystems. This loss of independence in the subsystems structure has also been identified in other studies of non-ideal QRFs~\cite{PerspectiveNeutral2021, AhmadAli2022Subsystems, EstebanBoundedQRF}.

The existence of an independent subsystem structure plays a central role in quantum theory, underpinning, for instance, the standard prescription for composing quantum systems via the tensor product of their Hilbert spaces. When dealing with non-canonical phase-space variables, it is easy to see that the same physical phase-space could be described by means of canonical coordinates, \emph{e.g.} by keeping the momenta relative to $A$ and refer positions to the centre of mass \cite{AharonovKaufherr1984,Angelo2011,Giacomini2019QRF}. Does identifying the perspective of a quantum particle with these non-canonical coordinates have a physical meaning? Can we construct this perspective from the kinematical description relative to an external frame and still define invertible transformations between different perspectives? Finally, can subsystems be meaningfully composed without relying on a tensor product structure?

In this work, we answer these questions positively. We give a formulation of QRFs in phase space in terms of relational charts made out of positions and momenta relative to the chosen frame and transformations between them. In \cref{sec:general_construction} we set up the model, \emph{i.e.} N particles with (centrally-extended) Galilean symmetry, and we identify a QRF perspective with the subsystem structure induced by the available elementary instruments. For a single-particle frame $A$, we take each elementary probe to couple to the position or momentum of individual particles relative to $A$: the frame’s back-reaction during these measurements disturbs the relative momenta of other particles, giving operational meaning to the loss of independent subsystems. Having established its operational meaning, we construct QRFs perspectives for both ideal and non-ideal frames through a weak approach to QRFs \cite{QRF-QI,QRF-Loveridge, CastroRuizOreshkov2025}. In \cref{sec:ideal_QRF_galilei} we show that, in the latter case, our formulation brings together different frameworks for ideal Galilean QRFs, in particular the perspectival quantum reference frame transformations (QRFTs) for translations and boosts of \cite{Giacomini2019QRF}, usually associated with the “perspective-neutral” approach and strong symmetry reduction, and the extra-particle QRFTs of \cite{CastroRuizOreshkov2025}. 

In \cref{sec:bounded-frames} we extend this formulation to a single particle $A$ by identifying it with the centre of mass of a two-particle ideal frame whose relational degrees of freedom are inaccessible. This identification leads to a Stinespring dilation of the relativisation map, through which we obtain the complete non-canonical chart of $A$ from the kinematical description. In doing so, we naturally recover the embedding introduced in ref.~\cite{EstebanBoundedQRF} and provide an explicit realisation of this construction for the non-Abelian centrally extended Galilei group. This allows us to realise the perspective of $A$ within a subspace of that of the ideal frame $\boldsymbol A$, thereby characterising the non-ideality of a QRF in terms of what its perspective lacks compared with that of an ideal frame. In particular, we show how the absence of the internal degree of freedom of the ideal frame translates into the loss of independence of the particle-relative subsystems. We then explicitly construct QRFTs between the perspectives of different reference particles, which are invertible despite the non-unitarity of the relativisation map and amount to passive changes of relational variables. Finally, in \cref{sec:compositionality}, we discuss how to compose subsystems in the absence of a tensor product structure from the internal perspective of a non-ideal QRF. Specifically, we adopt an algebraic approach to subsystem composition and state reduction, which also provides a natural resolution of the so called “paradox of the third-particle”.

\section{Quantum reference frames in phase space}
\label{sec:general_construction}

\paragraph*{\textbf{Notations and conventions}}

In the following, operators are denoted by hatted symbols. For a bounded operator $\widehat{O}_X$, we denote its associated map on operators by $\mathrm{O}_X[\,\cdot\,]=\widehat{O}_X(\cdot)\widehat{O}_X^\dagger$. We write $\mathcal{B}(\mathcal{H}_X)$ for the algebra of bounded operators on $\mathcal{H}_X$. We identify a subsystem with the algebra generated by a specified family of observables. The brackets $\langle\cdot\rangle$ denote the generated unital von Neumann algebra. In particular, using the bounded Weyl operators $\widehat{U}_i(a,b)=\exp[-\frac{i}{\hbar}(a\widehat{p}_i+b\widehat{x}_i)]$, we define $\mathcal{A}_i:=\langle\{\widehat{U}_i(a,b)\vcentcolon a,b\in\mathbb{R}\}\rangle$ and use $\langle\widehat{x}_i,\widehat{p}_i\rangle$ as shorthand for this algebra.

We denote ideal QRFs for the Galilei group in boldface, \emph{e.g.} $\boldsymbol{A}$ is the ideal QRF made up of two particles $A_1$ and $A_2$. The corresponding non-ideal frame for the Galilei group is instead indicated as $A$.

\subsection{Galilei symmetry and invariant observables} 
We consider a system of $N$ massive quantum particles in one spatial dimension \footnote{Restricting to spatial translations and Galilean boosts, there is no obstruction to extending our treatment to higher spatial dimensions. Incorporating rotations, however, requires a non-trivial extension of the model, particularly in three spatial dimensions (see \emph{e.g.} \cite{AharonovKaufherr1984, Vanrietvelde:2018dit}).}, initially described with respect to an external reference frame, whose coordinates form a canonical chart ${(\widehat{x}_i,\widehat{p}_i)}_{i=1}^{N}$ of independent canonical pairs, with $\comm{\widehat{x}_i}{\widehat{p}_j}=i\hbar\delta_{ij}$. Throughout the manuscript, a phase-space chart is a family of real linear combinations of these particle coordinates, and we define a chart to be complete when the original coordinates, or equivalently $N$ independent canonical pairs, can be recovered by an invertible real linear transformation. Operationally, this choice treats the particles as individually accessible subsystems, and the associated mutually commuting algebras $\mathcal{A}_i=\langle\widehat{x}_i,\widehat{p}_i\rangle$ induce the standard tensor product structure \cite{Zanardi2004ObservableInduced, ZanardiVirtual}
\begin{equation}\label{eq:kinematical-description}
\mathcal{H}_{\mathrm{kin}} = \bigotimes_{i=1}^{N}\mathcal{H}_i\;.
\end{equation}

The external frame defines a spatial origin and a state of rest. In a relational approach, the physical description should not rely on this external frame, either because it is not accessible, or because it is considered as an abstract mathematical tool. Formally, this amounts to requiring physical observables to be invariant under global spatial translations and Galilean boosts, which act on the centre-of-mass degree of freedom and are generated by
\begin{equation}
     \widehat{p}_{CM}=\sum_i\widehat{p}_i\;, \;\;\widehat{k}_{CM}(t)=t\,\widehat{p}_{CM}-M\,\widehat{x}_{CM}\;,\;\; \comm{\widehat{p}_{CM}}{\widehat{k}_{CM}(t)} = i\hbar M\,\mathbb{I}_{\mathrm{kin}}\;,
     \label{eq:galilei_global_generators}
\end{equation}
where $M=\sum_i m_i$ is the total mass, $\widehat{x}_{CM}=\sum_i m_i\widehat{x}_i/M$ is the position of the centre of mass, $\widehat{p}_{CM}$ is its momentum. The physical observables are then invariant under such global symmetries. The physical setup we have in mind is a system with a Galilean-covariant Hamiltonian, such that the centre-of-mass dynamics decouples from the internal dynamics. Here, however, we focus on the kinematics, omitting time translations and evaluating boosts at $t=0$. The commutation relations in \cref{eq:galilei_global_generators} identify mass as a central charge, which means that the Galilei group is represented on the phase space of a particle by its central extension. From a group-theoretical point of view, this comes from the fact that it is not possible to set to zero all the neutral elements of the representation when representing the Galilei group in phase space \cite{Sudarshan_Mukunda_book}, and the central extension is required with the mass being the central charge. Therefore, massive quantum particles carry projective unitary representations of the Galilei group, or equivalently true unitary representations of its non-Abelian central extension. We adopt the latter description, in which group elements are specified by three parameters $g=(\theta,x,v)$, with $\theta$ conjugate to the mass $\widehat{m}$. This additional parameter $\theta$ also admits a physical interpretation as a special-relativistic remnant of proper-time differences between boosted frames~\cite{Greenberger_2001}. The group action then decomposes as a sum over all mass sectors and reads
\begin{equation}\label{eq:def-group-action-galilei-central-extension}
    \widehat{U}(\theta,x,v) =\int^{\oplus}\dd{m}\, e^{\frac{i}{\hbar}m\theta}\, \widehat{U}^{(m)}(x,v) =\int^{\oplus}\dd{m}\, e^{\frac{i}{\hbar}m\theta} \exp\bigg\{-\frac{i}{\hbar}\qty(x\widehat{p}^{\,(m)}+v\widehat{k}^{(m)})\bigg\}\;.
\end{equation}
Although we are ultimately interested in physical observables at fixed masses, retaining all mass sectors is essential for constructing the phase space transformations that isolate the centre of mass degrees of freedom (\cref{eq:galilei_global_generators}), as we show in the next sections. We therefore construct these transformations before restricting to individual mass sectors.

A relational description can be achieved through two generally inequivalent approaches: \emph{weak symmetry reduction} \cite{QRF-QI, CastroRuizOreshkov2025, AugustinTotalCharge} and \emph{strong symmetry reduction}, also called the “perspective-neutral approach” \cite{Vanrietvelde2020changeof, PerspectiveNeutral2021}. The former treats the symmetry as a physical symmetry, with generators representing conserved charges whose values are not constrained to vanish. The latter treats it on the same footing as a gauge redundancy, considering the generators of the group as first-class constraints of the theory \cite{Vanrietvelde2020changeof, PerspectiveNeutral2021, AugustinTotalCharge}. Notice that this is usually justified through an action leading to the generator of the global symmetry being a dynamical constraint~\cite{Vanrietvelde2020changeof}. This method selects the trivial representation of the symmetry group, which, applied directly to the Galilei group, would require the total mass of the system to vanish. In our case, imposing a vanishing total mass is problematic because we are dealing with physical particles that have strictly positive masses, meaning that the total mass cannot sum to zero\footnote{This obstruction concerns imposing the global generators directly as constraints. There exist gauge formulations of Galilei symmetry that require enlarging the theory to include spacetime fields, recovering Newton-Cartan gravity \cite{NewtonianGravityBargmannAlgebra, ActionPrincipleforNewtonianGravity}. Such formulations lie beyond the particle model considered here.}.
We therefore adopt the weak symmetry reduction, retaining the full kinematical description while restricting physical observables to those invariant under symmetry group $G$, which are given by
\begin{equation}
    \mathcal{A}_{\mathrm{phys}} = \left\{\widehat{O}\in\mathcal{B}(\mathcal{H}_{\mathrm{kin}}) \vcentcolon        \widehat{U}(g)\widehat{O}\,\widehat{U}^{\,\dagger}(g)=\widehat{O}\;,\;\; \forall g\in G\right\}\;.
    \label{eq:physical-algebra}
\end{equation}
Under Galilean symmetry, the physical algebra consists of the operators that commute with the centre of mass algebra generated by the pair $(\widehat{x}_{CM}, \widehat{p}_{CM})$, together with the mass $\widehat{M})$. Together, these two algebras induce a Hilbert space factorisation adapted to the symmetry, \emph{i.e.} that separates the collective degree of freedom transformed by the symmetry from the invariant, or physical, degrees of freedom
\begin{equation}
    \mathcal{H}^{(M)}_{\mathrm{kin}} \simeq \mathcal{H}^{(M)}_{CM} \otimes \mathcal{H}^{(M)}_{\mathrm{phys}}\;, \;\; \mathcal{H}^{(M)}_{\mathrm{phys}} \simeq \mathcal{L}^2(\mathbb{R}^{N-1})\;.
    \label{eq:cm-relational-decomposition}
\end{equation}
Throughout this section, we consider particles of fixed masses $m_i$ and omit the corresponding mass labels for simplicity.

 \subsection{Relational charts and subsystem structure}\label{sec:rel_charts}
 
In classical mechanics, a relational description in phase space is given by a chart of positions and momenta relative to the chosen reference frame, with a change of reference frame corresponding to a coordinate transformation between such charts. Analogously, we specify a relational chart for a QRF by choosing the degrees of freedom that serve as references for positions and velocities. This yields $N-1$ relational pairs $(\widehat{x}_a^{\,\mathrm{rel}},\widehat{p}_a^{\,\mathrm{rel}})$. The chart is complete if, together with the centre of mass pair, it determines all the original particle coordinates. Each relational pair generates a subsystem algebra $\mathcal{A}_a^{\mathrm{rel}}=\langle\widehat{x}_a^{\,\mathrm{rel}},\widehat{p}_a^{\,\mathrm{rel}}\rangle$ and together they generate the physical algebra, $\mathcal{A}_{\mathrm{phys}}=\bigvee_{a=1}^{N-1}\mathcal{A}^{\mathrm{rel}}_a$. We identify the perspective of the QRF with the subsystem structure induced by the chart.

To define a canonical perspective, positions and velocities must refer to different degrees of freedom. For instance, starting from particle $A$ as a reference for velocities, the chart can be completed canonically using the centre of mass degree of freedom as a reference for positions, or vice-versa. In the former case, relational coordinates are $(\widehat{x}_{i|CM} \coloneq \widehat{x}_i-\widehat{x}_{CM}, \widehat{p}_{i|A} \coloneq\widehat{p}_i-\frac{m_i}{m_A}\widehat{p}_A)$ and define $N-1$ independent subsystems $\mathcal{A}_{i|A,CM}\coloneq\langle\widehat{x}_{i|CM},\widehat{p}_{i|A}\rangle$ acting on a canonical tensor product decomposition
\begin{equation}
\mathcal{A}_{\mathrm{phys}} = \bigvee_{i\neq A}\mathcal{A}_{i|A,CM}\;, \;\;  \mathcal{H}_{\mathrm{phys}}
    \simeq
    \bigotimes_{i\neq A}\mathcal{H}_{i|A,CM}\;.
    \label{eq:particle+CM-subs-structure}
\end{equation}
Choosing $A$ as a reference for velocities leads to an analogous subsystem structure, with opposite roles for positions and momenta. Alternatively, two distinct particles can be considered $\boldsymbol{A}\equiv(A_1,A_2)$, with $A_1$ serving as a reference for positions and $A_2$ for velocities \cite{CastroRuizOreshkov2025}. The remaining particles define $(N-2)$ canonical relational pairs $\{\big(\widehat{x}_{i|A_1} \coloneq \widehat{x}_{i} - \widehat{x}_{A_1}, \widehat{p}_{i|A_2} \coloneq \widehat{p}_{i} - \tfrac{m_i}{m_{A_2}}\widehat{p}_{A_2}\big)\}_{i\neq \boldsymbol{A}}$, which define independent subsystems $\mathcal{A}_{i|\boldsymbol{A}}\coloneq\langle\widehat{x}_{i|A_1},\widehat{p}_{i|A_2}\rangle$. The remaining canonical pair is fixed by canonical completion as the centre of mass relative to the frame, \emph{i.e.} $\big(\widehat{x}_{CM|A_1}\coloneq\widehat{x}_{A_1}-\widehat{x}_{CM}, \widehat{p}_{CM|A_2} \coloneq \widehat{p}_{CM}-\frac{M}{m_{A_2}}\widehat{p}_{A_2}\big)$. These variables define another independent subsystem, $\mathcal{A}_{CM|\boldsymbol{A}}\coloneq\langle\widehat{x}_{CM|A_1},\widehat{p}_{CM|A_2}\rangle$. Together, these subsystems algebras act on independent tensor factors
\begin{equation}
    \mathcal{A}_{\mathrm{phys}} = \mathcal{A}_{CM|\boldsymbol{A}}\bigvee_{i\neq \boldsymbol{A}}\mathcal{A}_{i|\boldsymbol{A}}\;,\;\;\mathcal{H}_{\mathrm{phys}} =  \mathcal{H}_{CM|{\boldsymbol{A}}} \, \otimes_{i\neq \boldsymbol{A}} \, \mathcal{H}_{i|{\boldsymbol{A}}}\;.
    \label{eq:two-particles-subs-structure}
\end{equation}
Notice that the canonical pair $\comm{\widehat{x}_{CM|A_1}}{\widehat{p}_{CM|A_2}} = i\hbar$ involves $\widehat{x}_{A_1}-\widehat{x}_{CM}$ instead of $\widehat{x}_{CM}-\widehat{x}_{A_1}$. Being a relative position, the minus sign does not carry any physical meaning, thus we define it as $\widehat{x}_{CM|A_1}$, highlighting the role of QRF for positions played by $A_1$. We keep this notation for the rest of the manuscript.

Using the same particle $A$ as a reference for both positions and momenta also defines $(N-1)$ relational coordinates $\widehat{x}_{i|A}\coloneq\widehat{x}_i-\widehat{x}_A$ and $\widehat{p}_{i|A}\coloneq\widehat{p}_i-\frac{m_i}{m_A}\widehat{p}_A$, however they are not canonical\footnote{Here we consider $N\geq 3$, in which case rescaling the individual pairs cannot remove the cross-commutators.}
 \begin{equation}
     \comm{\widehat{x}_{i|A}}{\widehat{p}_{j|A}}=i\hbar\qty(\delta_{ij}+\frac{m_j}{m_A})\;.
     \label{eq:non-ideal-commutator}
 \end{equation}
The chart relative to $A$ is still complete. The algebras $\mathcal A_{i|A}$ therefore generate the full physical algebra without defining mutually independent tensor factors
 \begin{equation}
     \mathcal{A}_{\mathrm{phys}}=\bigvee_{i\neq A}\mathcal{A}_{i|A}\;, \;\; \mathcal{H}_{\mathrm{phys}} \coloneq \mathcal{H}_{\mathrm{rel|A}} \simeq \mathcal{L}^2(\mathbb{R}^{N-1})\;.
     \label{eq:single-particle-subs-structure}
 \end{equation}

Therefore, with both canonical and non-canonical coordinates, the relational charts determined by the positions and momenta relative to a QRF define its perspective through the subsystem structures they induce within $\mathcal A_{\mathrm{phys}}$. In the next sections, we construct the perspectives defined above through the weak approach to QRFs \cite{QRF-QI, CastroRuizOreshkov2025}. Before doing that, we pause to discuss the operational meaning of the aforementioned subsystem structures, focusing in particular on the one associated to a single quantum particle.

\subsection{Operational meaning of a quantum reference frame perspective}\label{sec:operational_meaning}
It is well known \cite{Giacomini2019QRF,Vanrietvelde2020changeof,AhmadAli2022Subsystems,CastroRuizOreshkov2025} that the subsystem structure depends on the chosen QRF, and this \emph{subsystem relativity} has implications for fundamental information-theoretic and quantum-mechanical notions~\cite{Cepollaro:2024rss, delaHamette:2026rtv, Luppi:2026qyv, Hoehn:2023ehz, Tuziemski:2020flu, DeVuyst:2024khu}. A QRF perspective is usually understood as the preferred subsystem structure induced by the relational observables relative to the frame. However, the same observables can be combined to define a different subsystem structure without leaving the physical algebra. For the single-particle Galilean QRF considered here, the absence of independent relational subsystems implied by the non-canonical commutators of \cref{eq:non-ideal-commutator} might therefore seem merely a poor choice of coordinates on phase space. For instance, a canonical subsystem structure can be recovered by keeping the relative momenta $\widehat{p}_{i|A}$ and taking the positions relative to the centre of mass, which are simply linear combinations of the positions relative to $A$,
\begin{equation}
    \widehat{x}_{i|CM} = \widehat{x}_{i|A} - \frac{1}{M} \sum_{j\neq A}m_j\widehat{x}_{j|A}\;,\;\; i\neq A\;.
    \label{eq:canonical-positions-reconstruction}
\end{equation}
What then singles out the non-canonical subsystem structure of ~\cref{eq:single-particle-subs-structure} as the perspective of a single particle? What is the physical meaning of the \emph{loss of a tensor product structure}? In what follows, we argue that a natural answer to both questions is provided by an operational characterisation of subsystems.
 
Following the operational viewpoint of refs.~\cite{ZanardiVirtual,Zanardi2004ObservableInduced}, we associate subsystems with observables that are \emph{directly} measurable. Adopting the algebraic notion of locality of refs.~\cite{CliftonHalvorson2001,Ozawa2000,OkamuraOzawa2016,FewsterVerch2020}, we say that an observable, generally represented by a POVM $\widehat{\Gamma}^a=\{\widehat{\Gamma}_\Delta^a\}\subseteq\mathcal A_a^{\mathrm{rel}}$, is directly measurable if there exists an available instrument with adjoint maps $\mathcal I_\Delta^{a,\dagger}:\mathcal A_{\mathrm{phys}}\longrightarrow\mathcal A_{\mathrm{phys}}$\footnote{The adjoint of a completely positive, trace-nonincreasing map $\mathcal I_\Delta^a$ is defined through $\Tr[\mathcal I_\Delta^a(\widehat\rho)\widehat{O}]=\Tr[\widehat\rho\,\mathcal I_\Delta^{a,\dagger}(\widehat{O})]$ \cite{HeinosaariZiman2012}.} satisfying
\begin{equation}
    \text{(i)}\quad
    \mathcal{I}_\Delta^{a,\dagger}(\mathbb{I}) = \widehat{\Gamma}_\Delta^a\;, \qquad \text{(ii)}\quad \mathcal{I}_\Delta^{a,\dagger}(\widehat{O}) = \widehat{O}\,\mathcal{I}_\Delta^{a,\dagger}(\mathbb{I})\;, \quad \forall\,\widehat{O}\in(\mathcal{A}_a^{\mathrm{rel}})^\prime\;,
    \label{eq:local-instrument}
\end{equation}
for every measurable subset $\Delta\subseteq\Omega$ of the (possibly continuous) outcome space $\Omega$. Here, $(\mathcal{A}_a^{\mathrm{rel}})^\prime$ is the commutant of $\mathcal{A}_a^{\mathrm{rel}}$. The first condition fixes the outcome statistics -- what is measured -- whilst the second specifies the locality of the instrument in the corresponding subsystem algebra. The latter ensures that, when the outcome is discarded, the measurement leaves the statistics of every observable in the commutant of $\mathcal{A}_a^{\mathrm{rel}}$ unchanged. Conditioning on a measurement outcome may nevertheless change the statistics, but condition (ii) ensures that such changes arise solely from correlations with the measurement effect $\widehat{\Gamma}_\Delta^a$ already present in the initial state. The locality condition admits a natural interpretation in terms of von Neumann measurement schemes \cite{vonNeumann1955}, where the system couples to a measurement probe. Consider a probe $\mathrm P_a$ prepared in a state $\widehat{\sigma}_{\mathrm P_a}$, which interacts with the system through a unitary $\widehat{U}$ and is subsequently measured according to a POVM $\{\widehat{F}_\Delta^a\}_{\Delta\subseteq \Omega}$. The corresponding instrument is given by
\begin{equation}
    \mathcal{I}_\Delta^{a,\dagger}(\widehat{O}) = \Tr_{\mathrm{P}_a}\left[(\mathbb{I}\otimes\widehat{\sigma}_{\mathrm P_a})\widehat{U}^\dagger(\widehat{O}\otimes \widehat{F}_\Delta^a) \widehat{U}\right]\;.
    \label{eq:instruments-probes}
\end{equation}
Condition (ii) is satisfied whenever $\widehat{U}$ commutes with $\widehat{O}\otimes\mathbb{I}_{\mathrm{P}_a}$ for every $\widehat{O}\in(\mathcal{A}_a^{\mathrm{rel}})^\prime$. In this case, the probe couples only to the degrees of freedom of the subsystem $\mathcal{A}_a^{\mathrm{rel}}$, leaving its commutant undisturbed ~\cite{Ozawa2000}.

A subsystem algebra $\mathcal{A}_a^{\mathrm{rel}}$ is typically specified by a generating set of \emph{elementary observables}, such as relative position and momentum in our model. Interpreting these observables as directly measurable, and hence $\widehat{\Gamma}^a$ in \cref{eq:local-instrument} as a generating set of elementary observables, suggests an equivalent characterisation of the subsystem in terms of the \emph{elementary instruments} that implement their measurements locally in the sense of~\cref{eq:local-instrument}. Indeed, condition (ii) is equivalent to requiring that all the Kraus operators of the corresponding instruments belong to $\mathcal{A}_a^{\mathrm{rel}}$ \cite{vanLuijk2025Entanglement}, whilst condition (i) ensures that the algebra they generate contains all the measurement effects of the elementary observables. The two sets of operators thus generate precisely the same algebra. For this reason, we propose the following definition.

\begin{greenbox}
\begin{definition}[\textbf{QRF perspective}]
    A QRF perspective is the subsystem structure induced by the available elementary instruments, which single out the observables relative to the QRF as those that are directly measurable in the sense of~\cref{eq:local-instrument}.
\end{definition}
\end{greenbox}

\noindent In light of~\cref{eq:instruments-probes}, the relational subsystems can be understood as the degrees of freedom to which the available measurement probes couple individually. Notice that this definition does not presuppose the independence of the subsystems. For mutually independent subsystems, condition (ii) of~\cref{eq:local-instrument} ensures that measurements of the elementary observables of one subsystem leave all other subsystems undisturbed when the outcome is discarded, since their algebras are contained in its commutant. For non-independent subsystems, however, even a local measurement of an elementary observable of one subsystem may disturb the statistics of observables of another subsystem. This is precisely the case for a single-particle QRF, where the commutation relations in~\cref{eq:non-ideal-commutator} acquire a clear operational meaning in terms of \emph{measurement back-reaction}. Since the same particle $A$ defines both relative positions and momenta, measuring the momentum $\widehat{p}_{i|A}$ of one particle relative to $A$ can disturb subsequent measurements of the relative positions $\widehat{x}_{j|A}$ of all other particles, $j\neq i,A$.
This operational viewpoint is compatible with different interpretations of QRFs. One possibility is to imagine an external agent, with its classical laboratory, which uses the QRF to perform measurements on another system ~\cite{QRF-QI,Bartlett2009BoundedQRF}. The perspective is then induced by the instruments available to the agent to measure relational quantities. In the perspectival approach, the QRF itself can be viewed as a laboratory whose quantum properties cannot be neglected~\cite{Giacomini2019QRF,Vanrietvelde2026Operational}. In our setup, such a laboratory could use a clock and exchange light signals to measure relative distances, in the spirit of the Salecker-Wigner thought experiment~\cite{Salecker-Wigner}, and infer relative velocities from repeated measurements.

\subsection{The perspective of a single particle and measurement back-reaction}\label{sec:back_reaction}

We now apply the operational definition of a QRF perspective to the case of a single particle $A$. We assume that the available elementary instruments give direct access to the positions and momenta of individual particles relative to $A$, or, equivalently, that the available measurement probes couple individually to these observables. This singles out the non-canonical subsystem structure of~\cref{eq:single-particle-subs-structure} as the perspective of $A$. As a concrete example of elementary instruments, we consider Gaussian L\"uders measurements of the individual relative positions and momenta\footnote{We use Gaussian measurements as a simple model of finite resolution, with well-defined conditional states allowing successive measurements of the same system. This unsharpness is not directly related to the non-ideality of the frame, as we discuss in \cref{sec:bounded-frames-relative-effects}.}, represented by Kraus operators of the form $\widehat{K}_{x_i}=\sqrt{g_{\sigma_i}\big(x_i-\widehat{x}_{i|A}\big)}$, and similarly for relative momenta. For each particle $i\neq A$, the Kraus operators of the corresponding elementary instruments generate precisely the relational subalgebra $\mathcal A_{i|A}=\langle\widehat{x}_{i|A},\widehat{p}_{i|A}\rangle$ (see appendix~\ref{app:gaussian-measurements}). Although elementary measurements can be combined to reproduce the statistics of measurements of canonical observables, such as $\widehat{x}_{i|CM}$ in \cref{eq:canonical-positions-reconstruction}, the resulting instruments need not act locally in the canonical subsystem algebras. As we show below, it is precisely this difference in locality that gives the loss of a canonical tensor product structure an operational meaning.

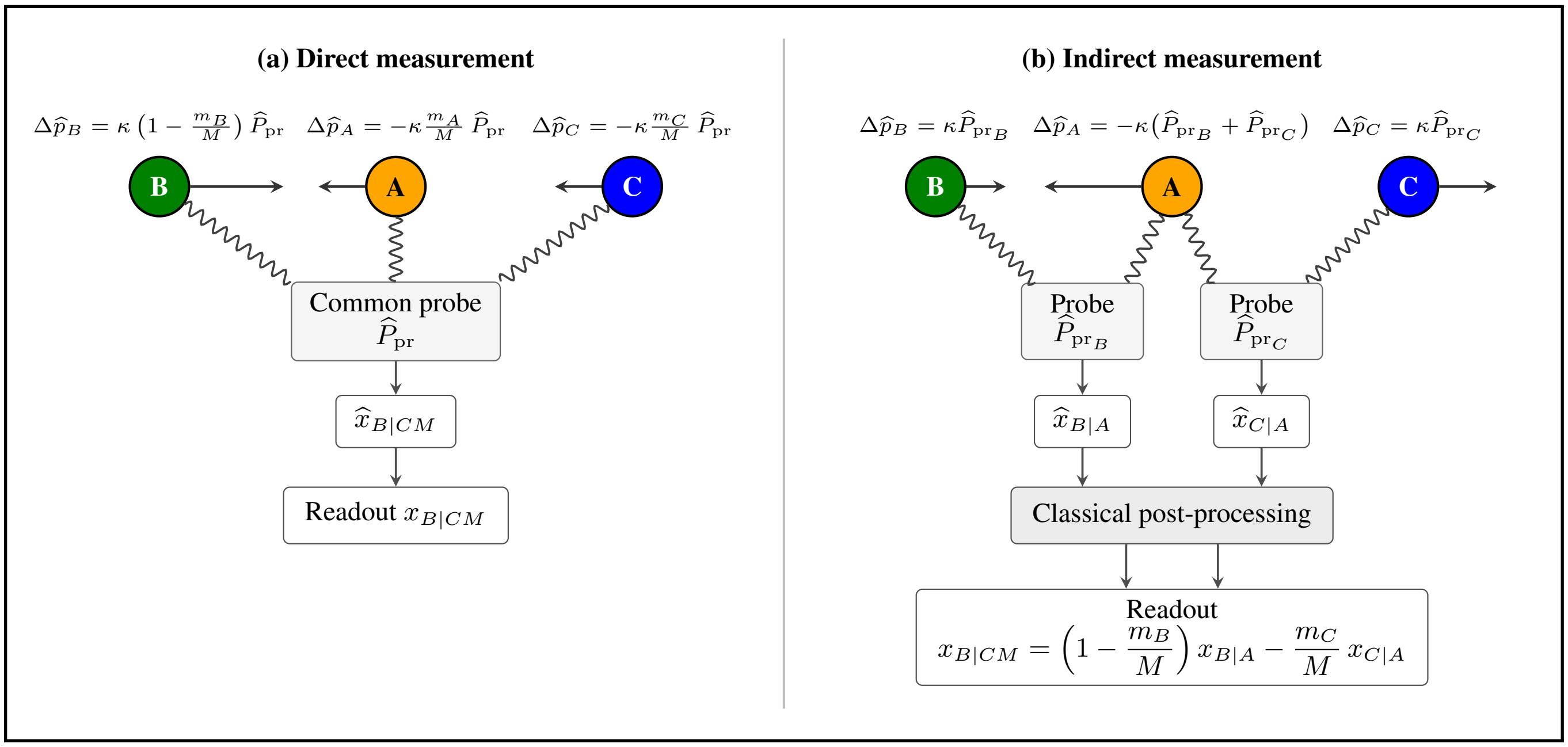
\begin{figure*}[t]
\centering
\setlength{\fboxsep}{10pt}
\setlength{\fboxrule}{1pt}
\captionsetup[subfigure]{position=top,font={small,bf},skip=6pt}

\definecolor{qrfB}{RGB}{0,128,0}
\definecolor{qrfA}{RGB}{255,165,0}
\definecolor{qrfC}{RGB}{0,0,255}

\tikzset{
  scheme/.style={x=\linewidth, y=1cm, font=\small, >=stealth},
  particle/.style={circle, draw=black, thick, minimum size=6.8mm,
                   inner sep=0pt, font=\small\bfseries},
  probe/.style={draw=black!60, fill=black!4, rounded corners=2pt,
                align=center, minimum height=8mm, inner xsep=6pt},
  pair probe/.style={probe, minimum width=14mm},
  signal/.style={->, draw=black!70, line width=.7pt},
  disp arrow/.style={->, draw=black!80, line width=.85pt},
  reading/.style={draw=black!70, rounded corners=2pt, fill=white,
                  align=center, minimum height=6.5mm, inner xsep=7pt},
  obs box/.style={reading, minimum height=6mm, inner xsep=6pt},
  processing/.style={reading, fill=black!8}
}

\newcommand{\qrfSpring}[2]{
  \path #1 -- #2 coordinate[pos=0] (springStart) coordinate[pos=1] (springEnd);
  \pgfpointdiff{\pgfpointanchor{springStart}{center}}
               {\pgfpointanchor{springEnd}{center}}
  \pgfgetlastxy{\springDX}{\springDY}
  \pgfmathsetlengthmacro{\springLength}{veclen(\springDX,\springDY)}
  \pgfmathsetmacro{\springAngle}{atan2(\springDY,\springDX)}
  \pgfmathtruncatemacro{\springTurns}{max(1,round(\springLength/4.55pt))}
  \pgfmathtruncatemacro{\springSamples}{8*\springTurns+1}
  \begin{scope}[shift={(springStart)},rotate=\springAngle,x=\springLength,y=2.1pt]
    \draw[black!75,line width=.7pt,line join=round]
      plot[domain=0:1,samples=\springSamples,variable=\t]
      (\t,{sin(360*\springTurns*\t)});
  \end{scope}
}

\newcommand{\qrfProbeY}{-1.55}
\newcommand{\qrfObsY}{-2.70}
\newcommand{\qrfFirstResultY}{-3.78}

\newcommand{\qrfParticles}{
  \path[use as bounding box] (0,-6.00) rectangle (1,1.05);
  \node[particle, fill=qrfB, text=white] (B) at (.17,0) {B};
  \node[particle, fill=qrfA, text=black] (A) at (.50,0) {A};
  \node[particle, fill=qrfC, text=white] (C) at (.83,0) {C};
}

\newcommand{\qrfDisp}[3]{%
  \pgfmathparse{(#2) >= 0 ? 1 : 0}%
  \ifnum\pgfmathresult=1\relax
    \draw[disp arrow] (#1.east) -- ++(#2,0);
  \else
    \draw[disp arrow] (#1.west) -- ++(#2,0);
  \fi
  \node[above=4pt, font=\scriptsize, inner sep=1pt] at (#1.north)
    {$\vphantom{\left(\frac{m_B}{M}\right)}#3$};
}

\fbox{\begin{minipage}{\dimexpr\linewidth-2\fboxsep-2\fboxrule\relax}
\noindent\hbox to \linewidth{\begin{subfigure}[t]{.48\linewidth}
  \centering
  \caption{Direct measurement}\label{fig:panel_a}

  \begin{tikzpicture}[scheme]
    \qrfParticles

    \qrfDisp{B}{ .130}{\Delta\widehat{p}_B = \kappa\left(1-\frac{m_B}{M}\right)\widehat{P}_{\mathrm{pr}}}
    \qrfDisp{A}{-.065}{\quad\Delta\widehat{p}_A = -\kappa\frac{m_A}{M}\,\widehat{P}_{\mathrm{pr}}}
    \qrfDisp{C}{-.065}{\Delta\widehat{p}_C = -\kappa\frac{m_C}{M}\,\widehat{P}_{\mathrm{pr}}}

    \node[probe] (P) at (.50,\qrfProbeY)
      {Common probe\\[-1pt]$\widehat{P}_{\mathrm{pr}}$};

    \qrfSpring{(B)}{(P.north west)}
    \qrfSpring{(A)}{(P.north)}
    \qrfSpring{(C)}{(P.north east)}

    \node[obs box] (O) at (.50,\qrfObsY)
      {$\widehat{x}_{B|CM}$};

    \node[reading] (R) at (.50,\qrfFirstResultY)
      {Readout $x_{B|CM}$};

    \draw[signal] (P.south) -- (O.north);
    \draw[signal] (O.south) -- (R.north);
  \end{tikzpicture}

\end{subfigure}\hfil{\color{gray!50}\vrule width .8pt}\hfil
\begin{subfigure}[t]{.48\linewidth}
  \centering
  \caption{Indirect measurement}\label{fig:panel_b}

  \begin{tikzpicture}[scheme]
    \qrfParticles

    \qrfDisp{B}{ .055}{\Delta\widehat{p}_B = \kappa\widehat{P}_{\mathrm{pr}_B}}
    \qrfDisp{A}{-.135}{\Delta\widehat{p}_A = -\kappa\bigl(\widehat{P}_{\mathrm{pr}_B}+\widehat{P}_{\mathrm{pr}_C}\bigr)}
    \qrfDisp{C}{ .080}{\Delta\widehat{p}_C = \kappa\widehat{P}_{\mathrm{pr}_C}}

    \node[pair probe] (PB) at (.375,\qrfProbeY)
      {Probe\\[-1pt]$\widehat{P}_{\mathrm{pr}_B}$};

    \node[pair probe] (PC) at (.625,\qrfProbeY)
      {Probe\\[-1pt]$\widehat{P}_{\mathrm{pr}_C}$};

    \qrfSpring{(B)}{([xshift=-5.4mm]PB.north)}
    \qrfSpring{(A)}{([xshift= 5.4mm]PB.north)}
    \qrfSpring{(A)}{([xshift=-5.4mm]PC.north)}
    \qrfSpring{(C)}{([xshift= 5.4mm]PC.north)}

    \node[obs box] (OB) at (.375,\qrfObsY)
      {$\widehat{x}_{B|A}$};

    \node[obs box] (OC) at (.625,\qrfObsY)
      {$\widehat{x}_{C|A}$};

    \node[processing] (K) at (.50,\qrfFirstResultY)
      {Classical post-processing};

    \node[reading] (R) at (.50,-5.18)
      {Readout\\[2pt]
      $\displaystyle x_{B|CM} =
      \left(1-\frac{m_B}{M}\right)x_{B| A}
      - \frac{m_C}{M}\,x_{C| A}$};

    \draw[signal] (PB.south) -- (OB.north);
    \draw[signal] (PC.south) -- (OC.north);
    \draw[signal] (OB.south) -- (OB.south |- K.north);
    \draw[signal] (OC.south) -- (OC.south |- K.north);
    \draw[signal] ([xshift=-15pt]K.south) -- ([xshift=-15pt]R.north);
    \draw[signal] ([xshift=15pt]K.south) -- ([xshift=15pt]R.north);
  \end{tikzpicture}

\end{subfigure}}
\end{minipage}}

\caption{Direct and indirect von Neumann measurements, of $\widehat{x}_{B| CM}$, the canonical position of $B$ relative to the centre of mass. For illustrative purposes we show a specific case with $N=3$ particles. (a) A single probe couples coherently to $A$, $B$ and $C$ and yields the readout $x_{B|CM}$ directly. (b) Two independent probes measure the positions of $B$ and $C$ relative to the reference particle $A$. Classical post-processing reconstructs $x_{B|CM}$ from their readings $x_{B|A}$ and $x_{C| A}$ using the weights shown, with $M=m_A+m_B+m_C$. The two schemes can yield the same outcome distribution $P(x_{B|CM})$, although the post-measurement states can differ. The momentum shifts shown above the particles give $\Delta\widehat{p}_{C|A}=0$ in (a) and, in general, $\Delta\widehat{p}_{C| A}\neq 0$ in (b).}
\label{fig:von_Neumann_scheme}
\end{figure*}

To illustrate this distinction, we compare two measurement procedures for the canonical position $\widehat{x}_{i|CM}$, as depicted in \cref{fig:von_Neumann_scheme} for a system of $N=3$ particles. Consider first a direct Gaussian measurement, described by a L\"uders instrument with Kraus density $\widehat{K}_x^{\mathrm{dir}}=\sqrt{g_{\sigma_x}\big(x-\widehat{x}_{i|CM}\big)}$, where $g_\sigma$ is a centred Gaussian density of variance $\sigma^2$. The instrument acts locally in the canonical subsystem $\mathcal{A}_{i|A,CM}=\langle\widehat{x}_{i|CM},\widehat{p}_{i|A}\rangle$ and, by \cref{eq:local-instrument}, leaves the statistics of all other canonical subsystems unchanged when the outcome is discarded. In a von Neumann measurement scheme, this corresponds to coupling a single probe directly with $\widehat{x}_{i|CM}$. From \cref{eq:canonical-positions-reconstruction}, the corresponding interaction Hamiltonian is of the form $  \widehat{H}_{\mathrm{int}}^{\mathrm{dir}}\propto\widehat{x}_{i|CM}\otimes\widehat{p}_{\mathrm{pr}}=\sum_{k\neq A}c_{ik}\widehat{x}_{k|A}\otimes\widehat{p}_{\mathrm{pr}}$, where $c_{ik}=\delta_{ik}-m_k/M$ and $\widehat{P}_{\mathrm{pr}}$ is a Galilei-invariant probe momentum, \emph{e.g.} the relative momentum of two probe particles, commuting with all other relational coordinates. In terms of the subsystems relative to $A$, this amounts to coupling all relational subsystems coherently to a common probe, a coupling that is not among the elementary ones defining the perspective of $A$. Let us now consider a measurement of the same observable by means of the elementary instruments defining the perspective of $A$. We can do so by measuring the individual positions relative to $A$ and combining the outcomes. In a von Neumann measurement scheme, this corresponds to coupling independent probes to each particle relative to $A$, through the interactions $\widehat{H}_{\mathrm{int}}^{k}\propto\widehat{x}_{k|A}\otimes\widehat{P}_{\mathrm{pr}_k}$. Since the relative positions commute, their Gaussian L\"uders instruments compose into a joint instrument $\mathcal J$ with Kraus density $\widehat{K}_{\boldsymbol{x}}=\prod_{k\neq A}\sqrt{g_{\sigma_k}\big(x_k-\widehat{x}_{k|A}\big)}$. Combining the individual readings as $f_i(\boldsymbol{x})=\sum_{k\neq A}c_{ik}x_k$, the resulting instrument $\mathcal I^{\mathrm{ind}}_\Delta=\mathcal J_{f_i^{-1}(\Delta)}$ implements a Gaussian measurement of $\widehat{x}_{i|CM}$, namely
\begin{equation}
    \mathcal{I}^{\mathrm{ind},\dagger}_\Delta(\mathbb{I}) = \int_{f_i^{-1}(\Delta)} \dd{\boldsymbol{x}}\, \prod_{k\neq A}g_{\sigma_k}(x_k-\widehat{x}_{k|A}) = \int_\Delta \dd{x}\,g_{\sigma_x}(x-\widehat{x}_{i|CM})\;,
    \label{eq:canonical-position-indirect-POVM}
\end{equation}
where $\sigma_x^2=\sum_{k\neq A}c_{ik}^2\sigma_k^2$. The direct and indirect procedures thus yield identical measurement statistics but differ in the disturbance they induce on the system. To see this, consider a subsequent measurement of the momentum of another particle relative to $A$, $\widehat{p}_{j|A}$, with $j\neq i,A$. While the direct measurement leaves its statistics unchanged, the indirect measurement does not, since $\widehat{p}_{j|A}$ does not commute with the individual relative positions. Indeed, discarding the measurement outcome gives $\mathcal{I}^{\mathrm{ind},\dagger}_\Omega(\widehat{p}_{j|A}^{\,2})=\widehat{p}_{j|A}^{\,2}+\eta_j^2\mathbb{I}$, where $\eta_j^2=\frac{\hbar^2}{4}\sum_{k\neq A}(\delta_{jk}+m_j/m_A)^2/\sigma_k^2>0$. Since $\widehat{p}_{j|A}$ belongs to the commutant of the canonical subsystem algebra $\mathcal{A}_{i|A,CM}$, the indirect instrument violates the locality condition (ii) of \cref{eq:local-instrument}. This difference in back-reaction can be understood in terms of the system-probe couplings. In the direct measurement, the coherent coupling to a common probe induces the same change in velocity of the frame and every particle $j\neq i,A$, leaving their relative momenta unchanged. In the indirect measurement, instead, the recoils induced by the independent probes do not cancel in the relative momenta. Classical post-processing of the individual measurement records can thus reproduce the statistics of a direct measurement, but cannot eliminate the frame's back-reaction. The loss of a canonical tensor product structure reflects precisely this operational restriction on the available elementary instruments. A parallel argument applies to measurements of $\widehat{p}_{i|CM}$ and, more generally, to any linear canonical refactorisation of the relational Hilbert space, since the completeness of the non-canonical relational chart ensures that all such canonical coordinates can be expressed as linear combinations of positions and momenta relative to $A$.

\section{Canonical perspectives for Galilei symmetry}\label{sec:ideal_QRF_galilei}

In the previous section, we characterised QRF perspectives through relational charts in phase space and gave them an operational interpretation in terms of the available instruments. We now seek an explicit construction of these charts and of the transformations relating them, and this requires three maps. We first need to map the kinematical chart ${(\widehat{x}_i,\widehat{p}_i)}_{i=1}^{N}$ to the complete relational chart $\{(\widehat{x}_{CM}, \widehat{p}_{CM}), \,(\widehat{x}^{\,\mathrm{rel}}_a, \widehat{p}^{\,\mathrm{rel}}_a)\big\}_{a=1}^{N-1}$ which defines the QRF's perspective. This chart induces a canonical Hilbert space factorisation where the centre of mass and relational coordinates act on independent tensor factors (see \cref{eq:cm-relational-decomposition}). We then look for an isomorphism from the kinematical factorisation, $\mathcal{H}_{\mathrm{kin}} = \bigotimes_{i=1}^{N}\mathcal{H}_i$, to this induced one. Finally, different QRF perspectives are related by a canonical transformation realising a change of quantum coordinates, \emph{i.e.} a QRFT. 

In this section, we realise this construction for the canonical perspectives discussed in \cref{sec:general_construction}, associated to \emph{ideal} QRFs. First, we recover the perspectives defined in \cref{eq:particle+CM-subs-structure} by using a single particle $A$ and the global centre of mass separately as ideal QRFs for translations and boosts, in particular applying successively the same maps to the two abelian subgroups of the centrally extended Galilei group. By doing so, we recover, within weak symmetry reduction, the ``perspectival'' QRFTs introduced in ref.~\cite{Giacomini2019QRF}, usually associated to the perspective-neutral approach, which instead follows from a strong symmetry reduction. We then recover the perspective of two distinct particles as a frame for Galilei as defined in \cref{eq:two-particles-subs-structure}. In ref.~\cite{CastroRuizOreshkov2025}, the framework is applied to the centrally extended Galilei group, showing that, in a fixed mass sector, an ideal QRF corresponds precisely to a two-particle system. We apply the same construction to our system of $N$ particles and express it in terms of a relational canonical chart in phase space. This makes the physical meaning of the extra-particle degree of freedom and its role in the unitarity of QRFTs particularly transparent. This example will also serve as a basis for the single-particle Galilean frame in \cref{sec:bounded-frames}.

To perform our construction, we make use of some terminology and mathematical tools developed in the QRF literature, such as the ``jump'' and ``relativisation'' maps \cite{Miyadera2016AccuracySize, Loveridge:2016tnh, QRF-Loveridge, EstebanBoundedQRF, SahdoCastroRuiz2026, CastroRuizOreshkov2025, CastroRuizGalleyLoveridge2025InterpretingQRF, Carette2025OperationalQRFT, Vanrietvelde2020changeof}. We provide a review of these and other tools in \cref{app:weak-approach}, adopting the formalism presented in refs. \cite{CastroRuizOreshkov2025, EstebanBoundedQRF}. In what follows, the relational charts contain both the relative coordinates and the unphysical (\emph{i.e.} non-Galilean invariant) degrees of freedom, which we highlight in \unphysical{red}.

\subsection{Ideal quantum reference frames for translations and Galilean boosts}\label{sec:ideal-subgroup-qrfs}

A single particle $A$ can be used as a reference for positions or velocities, the centre of mass being the complementary reference to define a complete relational chart of Galilean invariant coordinates. Both cases can be treated at the same time by introducing the canonical pairs
\begin{equation}
    (\widehat{q}_i,\widehat{\pi}_i) \coloneq
    \begin{cases}
        (\widehat{x}_i,\widehat{p}_i)\,, & \text{translations first},\\
        (\widehat{v}_i,\widehat{k}_i)=(\widehat{p}_i/m_i,-m_i\widehat{x}_i)\,, & \text{boosts first},
    \end{cases}
    \qquad \comm{\,\widehat{q}_i}{\widehat{\pi}_j}=i\hbar\delta_{ij}\;,
    \label{eq:iiia-canonical-pairs}
\end{equation}
with the corresponding centre-of-mass pair being $\widehat{q}_{CM}=\sum_i(m_i/M)\widehat{q}_i$, $\widehat{\pi}_{CM}=\sum_i\widehat{\pi}_i$, namely $(\widehat{x}_{CM},\widehat{p}_{CM})$ in the first case and $(\widehat{v}_{CM},\widehat{k}_{CM})$ in the second, where $\widehat{v}_{CM}=\widehat{p}_{CM}/M$, $\widehat{k}_{CM}=\sum_i\widehat{k}_i$, and $M=\sum_i m_i$. Applying the same construction successively to translations and boosts corresponds to using particle $A$ as an ideal QRF for one subgroup and the centre of mass, a collective degree of freedom in the initial kinematical description, for the other. In each step, we include the centre of the Galilei group and write $(\theta,q)$ for $(\theta,q,0)$ in the case of translations and $(\theta,0,q)$ in the case of boosts, so that from \cref{eq:def-group-action-galilei-central-extension} we write $\widehat{U}^{(m)}(\theta,q)=e^{\frac{i}{\hbar}m\theta}e^{-\frac{i}{\hbar}q\widehat{\pi}^{(m)}}$. For simplicity, we present all results at a fixed mass sector, leaving direct integrals implicit, and this is also done in the next section. Explicit calculations can be found in \cref{app:Jump_maps_subgroups}.

\subsubsection{Relativisation and QRF perspective}

We first seek a map that realises the complete relational chart defined by the choice of QRF. This is achieved by applying two successive canonical transformations, the first mapping the kinematical coordinates $\widehat{q}_i$ to those relative to $A$, while the second maps the complementary coordinates $\widehat{\pi}_i$ to those relative to the centre of mass. The first transformation reads
\begin{equation}
    \widehat{R}_A^{\,q,(M)} \vcentcolon\;
    \begin{pmatrix}
        \unphysical{\{\widehat{q}_i\}_{i\neq A}}\\
        \unphysical{\{\widehat{\pi}_i\}_{i\neq A}}\\
        \unphysical{\widehat{q}_A}\\
        \unphysical{\widehat{\pi}_{\boldsymbol{A}}}\\
         m_A
    \end{pmatrix}
    \longmapsto
    \begin{pmatrix}
        \{\widehat{q}_i-\widehat{q}_A\}_{i\neq A}\\
        \unphysical{\{\widehat{\pi}_i\}_{i\neq A}}\\
        \unphysical{\widehat{q}_A}\\
        \unphysical{\sum_i\widehat{\pi}_i}\\
         m_A+\sum_{i\neq A}m_i
    \end{pmatrix}
    \simeq
    \begin{pmatrix}
        \{\widehat{q}_{i|A}\}_{i\neq A}\\
        \unphysical{\{\widehat{\pi}_i\}_{i\neq A}}\\
        \unphysical{\widehat{q}_A}\\
        \unphysical{\widehat{\pi}_{CM}}\\
         M
    \end{pmatrix}\;.
    \label{eq:iiia-first-chart}
\end{equation}
where the superscript $q$ denotes the coordinate being relativised, and the superscript $(M)$ denotes the corresponding fixed mass sector. This is achieved through the so-called relativisation map \cite{QRF-QI, Vanrietvelde2020changeof,CastroRuizOreshkov2025}. Indeed, a quantum particle constitutes an ideal QRF for either Abelian subgroup, admitting a covariant orientation PVM with elements $\ketbra{\theta,q}{\theta,q}_A$. The configuration states are defined as
\begin{equation}\label{eq:configuration_states_1D_subgroup}
    \ket{\theta,q}_A =\frac{1}{\sqrt{2\pi\hbar}}\int^{\oplus}_{\mathbb{R}}\dd{m_A}\, e^{\frac{i}{\hbar}m_A\theta}\ket{m_A;q}_A\;.
\end{equation}
where $\ket{m_A;q}_A$ denotes the eigenstate of $\widehat{q}_A$ in the mass sector $m_A$ \footnote{For boosts, $\ket{m_A;v}_A=\sqrt{\abs{m_A}}\,\ket{m_A;p=m_Av}_A$, so that the velocity kets are delta-normalised in $v$.}. This allows to define a unitary relativisation map
\begin{equation}
    \widehat{R}^{\,q}_A
    \coloneq \int \dd{\theta}\dd{q}\,\ketbra{\theta,q}{\theta,q}_A\, \bigotimes_{i\neq A}\widehat{U}_i^{(m_i)}(\theta,q) =    \bigotimes_{i\neq A}\exp\!\left[\frac{i}{\hbar} \bigg( \widehat{\theta}_A m_i -\widehat{q}_A \otimes\widehat\pi_i \bigg)\right]\;.
    \label{eq:iiia-first-map}
\end{equation}
In each mass sector, this implements the canonical transformation of \cref{eq:iiia-first-chart} and, in particular, it maps the generators of local transformations on the QRF $(\widehat{\pi}_A,\widehat{m}_A)$ to those of global transformations $(\widehat{\pi}_{CM},\widehat{M})$. Since different masses correspond to inequivalent projective representations of the Galilei group, this is where its central extension is needed. Indeed, mapping the QRF mass $m_A$ to the total mass $M$ as part of a unitary map requires the operator $\widehat{\theta}_A$, which is exactly what the configuration states in \cref{eq:configuration_states_1D_subgroup} provide. The isomorphism in the last step of \cref{eq:iiia-first-chart} is obtained by applying the jump map 
\begin{equation}
    \widehat{V}_A\coloneq \widehat{F}_A\widehat{R}_A^{\,q\dagger} \implies \mathcal{H}_{A,CM}^{(M)}\bigotimes_{i\neq A}\mathcal{H}_{i|A}
    \label{eq:jump-intermediate-step}
\end{equation}
where $\widehat{F}_A$ is a unitary isomorphism that identifies the kinematical factors with those of the new factorisation, such that the canonical pairs in the chart defined by $\widehat{R}^{\,q}_A$ act on independent tensor factors (see \cref{app:weak-approach} for details). 

For the second relativisation, we use $\widehat{\pi}_{CM}$ as a reference, which now carries the total mass of the system $\widehat{M}$, for the complementary subgroup. This implements a further canonical transformation
\begin{equation}
    \widehat{R}_{{CM}|A}^{\,\pi,(M)}\;\vcentcolon\;
    \begin{pmatrix}
        \{\widehat{q}_{i|A}\}_{i\neq A}\\
        \unphysical{\{\widehat{\pi}_i\}_{i\neq A}}\\
        \unphysical{\widehat{q}_A}\\
        \unphysical{\widehat{\pi}_{CM}}\\
        M
    \end{pmatrix}
    \longmapsto
    \begin{pmatrix}
        \{\widehat{q}_{i|A}\}_{i\neq A}\\
        \{\widehat\pi_i-\frac{m_i}{M}\widehat\pi_{CM}\}_{i\neq A}\\
        \unphysical{\widehat{q}_A+\sum_{i\neq A}\frac{m_i}{ M}\widehat{q}_{i|A}}\\
        \unphysical{\widehat{\pi}_{CM}}\\
        M
    \end{pmatrix}
    \simeq
    \begin{pmatrix}
        \{\widehat{q}_{i|A}\}_{i\neq A}\\
        \{\widehat\pi_{i|{CM}}\}_{i\neq A}\\
        \unphysical{\widehat{q}_{CM}}\\
        \unphysical{\widehat{\pi}_{CM}}\\
        M
    \end{pmatrix},
    \label{eq:iiia-second-chart}
\end{equation} 
where the superscripts carry the same meaning as in \cref{eq:iiia-first-chart}, with $\pi$ in place of $q$. This transformation can again be realised through a relativisation map. Indeed, the centre of mass constitutes an ideal QRF for either Abelian subgroup with associated orientation PVM $\widehat{\Pi}_{CM}(\theta,s)$, where $(\theta,s)$ corresponds to $(\theta,0,s)$ for boosts and $(\theta,s,0)$ for translations. In the factorisation defined in \cref{eq:jump-intermediate-step}, the central action reads
\begin{equation}
     \widehat{V}_A \qty(\bigotimes_i\widehat{U}_i(\theta,0,0)) \widehat{V}_A^\dagger = \int_{\mathbb{R}}^{\oplus}\dd{M}\, \qty(e^{\frac{i}{\hbar}M\theta}\mathbb{I}_{CM}^{(M)})\otimes\bigotimes_{i\neq A}\mathbb{I}_{i|A}\;.
\end{equation}
Thus, the centre acts non trivially only on the frame factor, while $\widehat{U}_{i|A}(\theta,s)\equiv\widehat{U}_{i|A}(0,s)$. Integration over $\theta$ therefore gives the marginal PVM for $s$. At fixed $M$, this is the spectral PVM of $\widehat{p}_{CM}/M$ for boosts and $-\widehat{k}_{CM}/M$ for translations. Expressing it in terms of the eigenvalue $\pi$ of $\widehat{\pi}_{CM}$, we obtain the relativisation map
\begin{equation}
        \widehat{R}_{{CM}|A}^{\,\pi} \coloneq \int \dd{\theta}\dd{s}\,\widehat{\Pi}_{CM}(\theta,s)\bigotimes_{i\neq A}\,\widehat{U}_{i|A}(\theta,s) = \exp\!\left[\frac{i}{\hbar}\frac{\widehat{\pi}_{CM}}{\widehat{M}}\otimes\sum_{i\neq A}m_i\widehat{q}_{i|A}\right]\;.
    \label{eq:iiia-second-map}
\end{equation}
Then, the isomorphism in the last step of \cref{eq:iiia-second-chart} is again implemented by the jump map $\widehat{V}_{{CM}|A}=\widehat{F}_{{CM}|A}\widehat{R}_{{CM}|A}^{\,\pi\dagger}$. The composition of the two transformations realises the Hilbert space decomposition induced by the final chart of \cref{eq:iiia-second-chart}, \emph{i.e.} the perspective of the composite QRF $(A,CM)$ defined in \cref{eq:two-particles-subs-structure}
\begin{equation}
    \widehat{V}_{A,CM} \coloneq \widehat{V}_{CM|A}\circ\widehat{V}_A \implies \mathcal{H}_{\rm kin}^{(M)} \simeq\mathcal{H}_{CM}^{(M)}\bigotimes_{i\neq A}\mathcal{H}_{i|A,CM}\;.
    \label{eq:iiia-jump}
\end{equation}
Imposing Galilean invariance amounts to treating the canonical pair $(\widehat{q}_{CM},\widehat{\pi}_{CM})$ as unphysical, while the physical algebra is generated by the relational positions and velocities, $\mathcal{A}_{\rm phys}^{(M)}=\langle\{\widehat{q}_{i|A},\widehat{\pi}_{i|{CM}}\}_{i\neq A}\rangle$. When using $A$ as a frame for positions, these pairs are $(\widehat{x}_{i|A},\widehat{p}_{i|CM})$, while using $A$ as a frame for velocities gives $(\widehat{v}_{i|A},\widehat{k}_{i|CM})=(\widehat{p}_{i|A}/m_i,-m_i\widehat{x}_{i|CM})$, which is equivalently described by the canonical pairs $(\widehat{x}_{i|CM},\widehat{p}_{i|A})$. The two-step relativisation outlined above is depicted in \cref{fig:canonical_panel_a}.

\subsubsection{Quantum reference frame transformations}

Any other particle $B$ can be used instead of $A$ as a reference, and we can ask how the two perspectives $(\widehat{q}_{i|A},\widehat{\pi}_{i|{CM}})_{i\neq A}$ and $(\widehat{q}_{i|B},\widehat{\pi}_{i|{CM}})_{i\neq B}$ are related. A QRFT is a passive canonical \cite{Anderson1994Canonical} transformation between the two relational charts
\begin{equation}
    \widehat{S}_{A,{CM}\to B,{CM}}\,\vcentcolon\;
    \begin{pmatrix}
        \{\widehat{q}_{i|A}\}_{i\neq A,B}\\
        \{\widehat{\pi}_{i|{CM}}\}_{i\neq A,B}\\
        \widehat{q}_{B|A}\\
        \widehat{\pi}_{B|{CM}}
    \end{pmatrix}
    \longmapsto
    \begin{pmatrix}
        \{\widehat{q}_{i|B}-\widehat{q}_{A|B}\}_{i\neq A,B}\\
        \{\widehat{\pi}_{i|{CM}}\}_{i\neq A,B}\\
        -\widehat{q}_{A|B}\\
        -\sum_{i\neq B}\widehat{\pi}_{i|{CM}}
    \end{pmatrix}\;.
    \label{eq:iiia-qrft-chart}
\end{equation}
Here, passive means that the same physical observables relative to $A$ are described by means of the relational coordinates relative to $B$. As we show in \cref{app:Jump_maps_subgroups}, this transformation is realised by the composition of two jump maps as defined in \cref{eq:iiia-jump}
\begin{equation}
    \widehat{S}_{A,CM\to B,CM} = \widehat{V}_{B,CM}\circ\widehat{V}_{A,{CM}}^\dagger=\widehat{P}^{(q)}_{A\to B}\exp\!\left[\frac{i}{\hbar}\widehat{q}_{B|A}\otimes\sum_{i\neq A,B}\widehat{\pi}_{i|CM}\right]\;,
    \label{eq:iiia-qrft}
\end{equation}
where $\widehat{P}^{(q)}_{A\to B}$ is the parity-swap operator in the $q$ basis, mapping $\ket{q}_{B|A}$ to $\ket{-q}_{A|B}$ and relabelling $A \leftrightarrow B$ the remaining factors. Specifically, for translations this reads $\widehat{P}^{(x)}_{A\to B} \ket{x}_{B|A} = \ket{-x}_{A|B}$, while for boosts $\widehat{P}^{(v)}_{A\to B} \ket{v}_{B|A} = \ket{-v}_{A|B}$. When acting on the momentum basis, the latter becomes $\widehat{P}^{(v)}_{A\to B}\ket{p}_{B|A}=\sqrt{m_A/m_B}\,\ket{-(m_A/m_B)p}_{A|B}$, therefore it can be written as $\widehat{P}^{(v)}_{A\to B}=\widehat{D}_{A|B}\widehat{P}^{(x)}_{A\to B}$, where $\widehat{D}_{A|B}=\exp[\frac{i}{2\hbar}\log(m_A/m_B)(\widehat{x}_{A|CM}\widehat{p}_{A|B}+\widehat{p}_{A|B}\widehat{x}_{A|CM})]$ is the dilation operator that rescales $\widehat{x}_{A|CM}\mapsto(m_A/m_B)\widehat{x}_{A|CM}$ and $\widehat{p}_{A|B}\mapsto(m_B/m_A)\widehat{p}_{A|B}$. \Cref{eq:iiia-qrft} coincides with the perspectival QRFTs for translations and boosts (at $t=0$) of ref.~\cite{Giacomini2019QRF}, here derived within weak symmetry reduction.

\subsubsection{Perspectival and perspective-neutral QRFTs}

The QRFT in \cref{eq:iiia-qrft} involves only relational observables and is therefore invariant under both translations and boosts. Consider for a moment a theory with symmetry under only one of the two subgroups. In this case, we could stop at the first relativisation procedure and use the relational chart in \cref{eq:iiia-first-chart}. The QRFT would then be
\begin{equation}
    \widehat{S}_{A\to B} =\widehat{P}^{(q)}_{A\to B}\exp\!\left[ \frac{i}{\hbar}\widehat{q}_{B|A}\otimes \left(\sum_{i\neq A,B}\widehat{\pi}_i-\widehat{\pi}_{CM}\right)\right]\;.
    \label{eq:iiia-one-subgroup-qrft}
\end{equation}
For instance, under translation invariance alone, we would have $\widehat{\pi}_i=\widehat{p}_i$ and $\widehat{\pi}_{CM}=\widehat{p}_{CM}$, since absolute momenta are physical observables. The generator of global transformations is needed to reconstruct the frame's generator from the others, $\widehat{\pi}_A=\widehat{\pi}_{CM}-\sum_{i\neq A}\widehat{\pi}_i$, which illustrates the role of retaining the total charge in the invertibility of QRFTs, as discussed in ref.~\cite{CastroRuizGalleyLoveridge2025InterpretingQRF}. At fixed $M$, the algebra generated by $\widehat\pi_{CM}$ is the ``extra-particle'' algebra of ref.~\cite{CastroRuizOreshkov2025}, and imposing the constraint $\widehat{\pi}_{CM}=0$ (or any other fixed value~\cite{delaHamette:2025hpd}) recovers the perspective-neutral transformation of refs.~\cite{PerspectiveNeutral2021,Vanrietvelde2020changeof}. In the perspectival QRFT of \cref{eq:iiia-qrft}, the conjugate variables are also relational and satisfy $\sum_i\widehat{\pi}_{i|CM}=0$ identically. This allows the QRFT to close on the relational variables without involving $\widehat\pi_{CM}$ and, in particular, the frame's generator can be reconstructed as $\widehat{\pi}_{A|CM}=-\sum_{i\neq A}\widehat{\pi}_{i|CM}$. The absence of the total charge in the transformation therefore follows from the choice of relational coordinates, without imposing a strong constraint, showing that the perspectival and perspective-neutral approaches are physically inequivalent in this model.

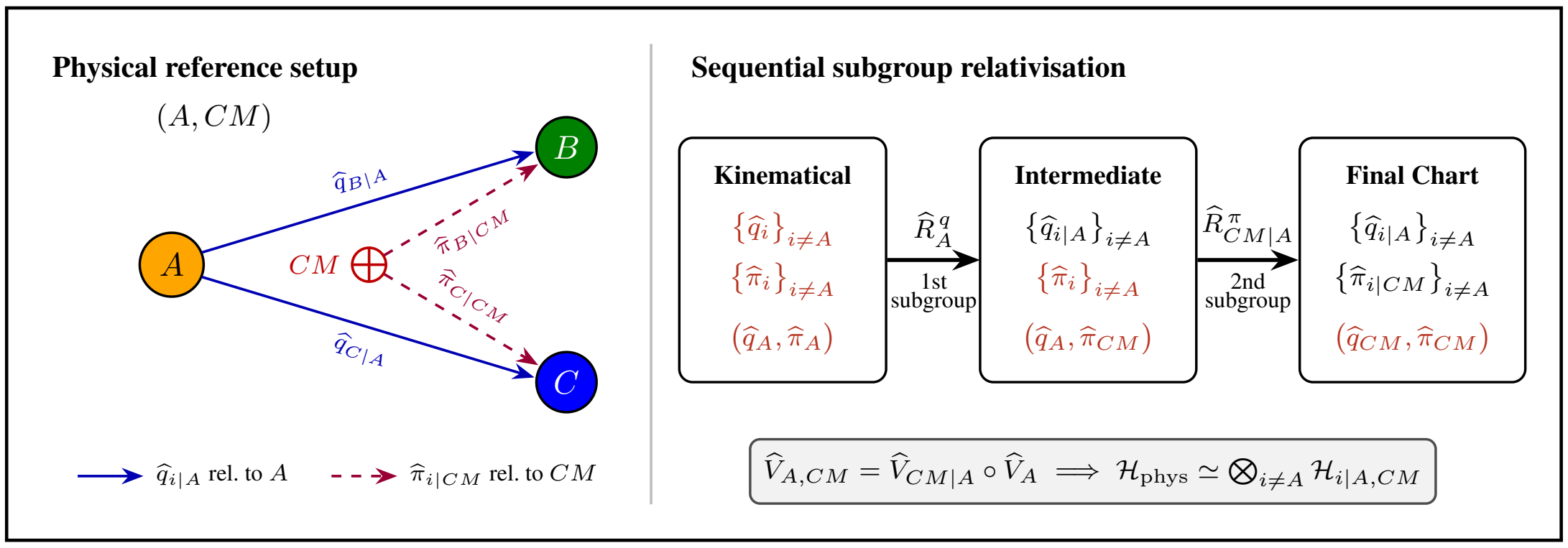
\begin{figure}[t]
    \centering
    \tikzset{every picture/.style={line width=0.75pt}}
    \setlength{\fboxsep}{10pt}
    \setlength{\fboxrule}{1pt}

    \begin{subfigure}[b]{\textwidth}
        \centering
        \resizebox{0.8\textwidth}{!}{%
            \fbox{%
                \begin{tikzpicture}[>=Stealth, scale=1]
                \node[anchor=north west, font=\small\bfseries] at (-0.3, 4.3) {Physical reference setup};
                \node[anchor=north west, yshift=-0.5cm, xshift=1.1cm,  font=\small\bfseries] at (-0.3, 4.3) {$(A,CM)$};

                \filldraw[fill={rgb,255:red,255;green,165;blue,0}, draw=black] (1.1, 1.95) circle (0.34) node {\textbf{$A$}};

                \coordinate (CM2) at (3.2, 1.95);
                \draw[thick, red!75!black] (CM2) circle (0.18);
                \draw[thick, red!75!black] ($(CM2)+(-0.18,0)$) -- ($(CM2)+(0.18,0)$);
                \draw[thick, red!75!black] ($(CM2)+(0,-0.18)$) -- ($(CM2)+(0,0.18)$);
                \node[left=5pt of CM2, font=\footnotesize, text=red!75!black] {$CM$};

                \filldraw[fill={rgb,255:red,0;green,128;blue,0}, draw=black] (5.3, 3.2) circle (0.32) node[text=white] {\textbf{$B$}};
                \filldraw[fill={rgb,255:red,0;green,0;blue,255}, draw=black] (5.3, 0.7) circle (0.32) node[text=white] {\textbf{$C$}};

                \draw[->, thick, blue!70!black] (1.42, 2.08) -- node[above, sloped, font=\scriptsize] {$\widehat{q}_{B|A}$} (4.96, 3.15);
                \draw[->, thick, blue!70!black] (1.42, 1.82) -- node[below, sloped, font=\scriptsize] {$\widehat{q}_{C|A}$} (4.96, 0.75);

                \draw[->, thick, dashed, purple!80!black] (3.36, 2.05) -- node[below, sloped, font=\scriptsize] {$\widehat{\pi}_{B|CM}$} (5.00, 3.02);
                \draw[->, thick, dashed, purple!80!black] (3.36, 1.85) -- node[above, sloped, font=\scriptsize] {$\widehat{\pi}_{C|CM}$} (5.00, 0.88);

                \draw[->, thick, blue!70!black] (0.1, -0.3) -- (0.8, -0.3) node[right, font=\scriptsize, text=black] {$\widehat{q}_{i|A}$ rel.\ to $A$};
                \draw[->, thick, dashed, purple!80!black] (2.8, -0.3) -- (3.5, -0.3) node[right, font=\scriptsize, text=black] {$\widehat{\pi}_{i|CM}$ rel.\ to $CM$};

                \draw[gray!50, thick] (6.2, -0.6) -- (6.2, 4.3);

                \node[anchor=north west, font=\small\bfseries] at (6.5, 4.3) {Sequential subgroup relativisation};

                \node[draw, rounded corners=4pt, fill=white, minimum width=2.2cm, minimum height=2.6cm, align=center, font=\footnotesize] (S0) at (7.6, 2.0) {
                    \textbf{Kinematical}\\[6pt]
                    $\unphysical{\big\{\widehat{q}_i\big\}_{i\neq A}}$\\[3pt]
                    $\unphysical{\big\{\widehat{\pi}_i\big\}_{i\neq A}}$\\[6pt]
                    $\unphysical{\big(\widehat{q}_A, \widehat{\pi}_A\big)}$
                };

                \draw[->, very thick] (S0.east) -- node[above, font=\footnotesize] {$\widehat{R}^{\,q}_A$} node[below, font=\scriptsize] {1st}  node[below, yshift=-0.2cm, font=\scriptsize] {subgroup}(9.7, 2.0);

                \node[draw, rounded corners=4pt, fill=white, minimum width=2.3cm, minimum height=2.6cm, align=center, font=\footnotesize] (S1) at (10.85, 2.0) {
                    \textbf{Intermediate}\\[6pt]
                    $\big\{\widehat{q}_{i|A}\big\}_{i\neq A}$\\[3pt]
                    $\unphysical{\big\{\widehat{\pi}_i\big\}_{i\neq A}}$\\[6pt]
                    $\unphysical{\big(\widehat{q}_A, \widehat{\pi}_{CM}\big)}$
                };

                \node[xshift=0.1cm, draw, rounded corners=4pt, fill=white, minimum width=2.4cm, minimum height=2.6cm, align=center, font=\footnotesize] (S2) at (14.2, 2.0) {
                    \textbf{Final Chart}\\[6pt]
                    $\big\{\widehat{q}_{i|A}\big\}_{i\neq A}$\\[3pt]
                    $\big\{\widehat{\pi}_{i|CM}\big\}_{i\neq A}$\\[6pt]
                    $\unphysical{\big(\widehat{q}_{CM}, \widehat{\pi}_{CM}\big)}$
                };

                \draw[->, very thick] (S1.east) -- node[above, font=\footnotesize] {$\widehat{R}^{\,\pi}_{CM|A}$}
                node[below, font=\scriptsize] {2nd}  node[below, yshift=-0.2cm, font=\scriptsize] {subgroup}(S2.west);

                \node[draw=black!70, fill=gray!10, rounded corners=3pt, font=\footnotesize, inner sep=4pt] at (10.9, -0.25) {
                    $ \widehat{V}_{A,CM} = \widehat{V}_{CM|A} \circ \widehat{V}_{A}\implies \mathcal{H}_{\mathrm{phys}} \simeq \bigotimes_{i\neq A} \mathcal{H}_{i|A,CM}$
                };
                \end{tikzpicture}%
            }%
        }
        \caption{Single-particle QRF $A$ combined sequentially with the centre of mass $CM$ for the two $1D$ subgroups.}
        \label{fig:canonical_panel_a}
    \end{subfigure}

    
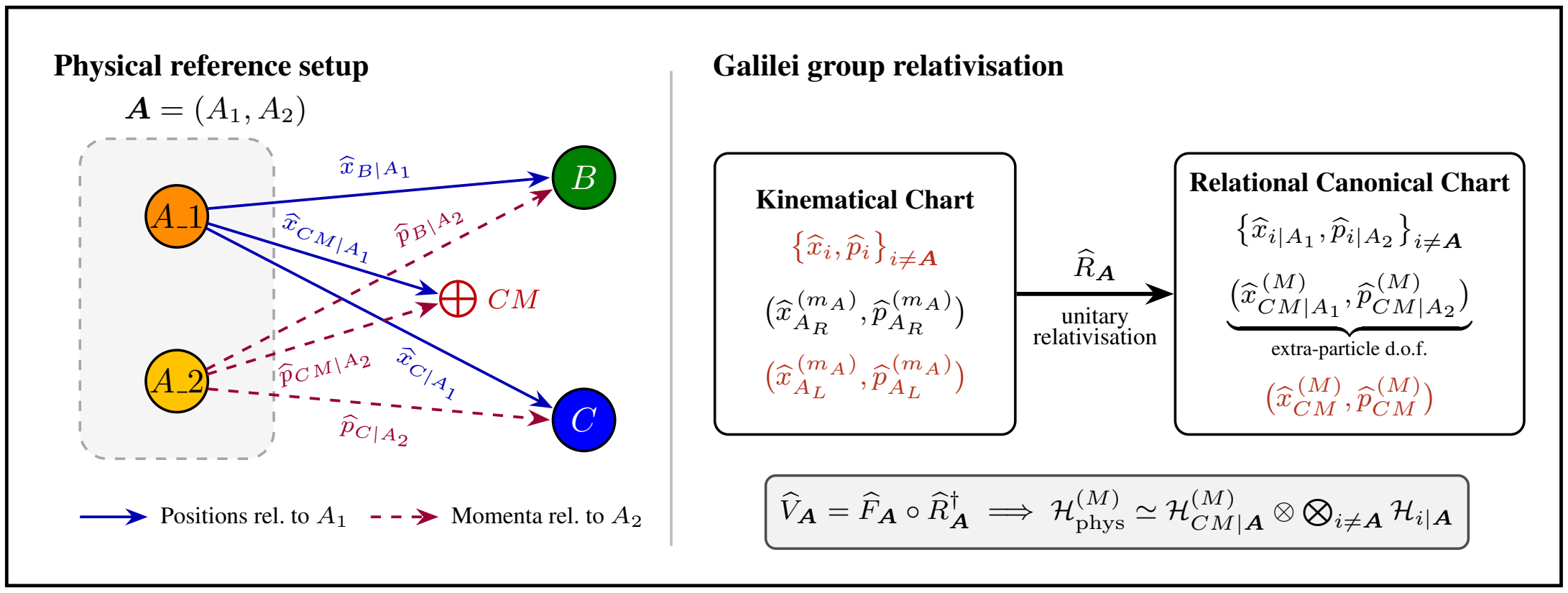
\vspace{0.6cm}

    \begin{subfigure}[b]{\textwidth}
        \centering
        \resizebox{0.8\textwidth}{!}{%
            \fbox{%
                \begin{tikzpicture}[>=Stealth, scale=1]
                \node[anchor=north west, yshift=0.3cm, font=\small\bfseries] at (-0.3, 4.3) {Physical reference setup};
                
                \draw[dashed, rounded corners=8pt, fill=gray!8, draw=gray!70] (0.1, 0.3) rectangle (2.1, 3.6);
                \node[anchor=south, xshift=0.4cm, font=\small] at (1.1, 3.6) {$\boldsymbol{A} = (A_1, A_2)$};

                \filldraw[fill={rgb,255:red,255;green,140;blue,0}, draw=black] (1.1, 2.8) circle (0.32) node {\textbf{$A\_1$}};
                \filldraw[fill={rgb,255:red,255;green,195;blue,0}, draw=black] (1.1, 1.1) circle (0.32) node {\textbf{$A\_2$}};

                \coordinate (CM) at (4.0, 1.95);
                \draw[thick, red!75!black] (CM) circle (0.18);
                \draw[thick, red!75!black] ($(CM)+(-0.18,0)$) -- ($(CM)+(0.18,0)$);
                \draw[thick, red!75!black] ($(CM)+(0,-0.18)$) -- ($(CM)+(0,0.18)$);
                \node[right=5pt of CM, font=\footnotesize, text=red!75!black] {$CM$};

                \filldraw[fill={rgb,255:red,0;green,128;blue,0}, draw=black] (5.3, 3.2) circle (0.32) node[text=white] {\textbf{$B$}};
                \filldraw[fill={rgb,255:red,0;green,0;blue,255}, draw=black] (5.3, 0.7) circle (0.32) node[text=white] {\textbf{$C$}};

                \draw[->, thick, blue!70!black] (1.42, 2.88) -- node[above, sloped, font=\scriptsize] {$\widehat{x}_{B|A_1}$} (4.95, 3.2);
                \draw[->, thick, blue!70!black] (1.40, 2.68) -- node[below, sloped, pos=0.68, font=\scriptsize] {$\widehat{x}_{C|A_1}$} (4.98, 0.82);
                \draw[->, thick, blue!70!black] (1.41, 2.73) -- node[above, sloped, pos=0.48, font=\scriptsize, xshift=0.05cm, yshift=-0.05cm] {$\widehat{x}_{CM|A_1}$} ($(CM)+(-0.20, 0.05)$);

                \draw[->, thick, dashed, purple!80!black] (1.40, 1.22) -- node[above, sloped, pos=0.68, font=\scriptsize] {$\widehat{p}_{B|A_2}$} (4.98, 3.08);
                \draw[->, thick, dashed, purple!80!black] (1.42, 1.02) -- node[below, sloped, font=\scriptsize] {$\widehat{p}_{C|A_2}$} (4.95, 0.7);
                \draw[->, thick, dashed, purple!80!black] (1.41, 1.17) -- node[below, sloped, pos=0.48, font=\scriptsize] {$\widehat{p}_{CM|A_2}$} ($(CM)+(-0.20, -0.05)$);

                \draw[->, thick, blue!70!black] (0.1, -0.3) -- (0.8, -0.3) node[right, font=\scriptsize, text=black] {Positions rel.\ to $A_1$};
                \draw[->, thick, dashed, purple!80!black] (3.1, -0.3) -- (3.8, -0.3) node[right, font=\scriptsize, text=black] {Momenta rel.\ to $A_2$};

                \draw[gray!50, thick] (6.2, -0.6) -- (6.2, 4.3);

                \node[anchor=north west, yshift=0.3cm, font=\small\bfseries] at (6.5, 4.3) {Galilei group relativisation};

                \node[draw, rounded corners=4pt, fill=white, minimum width=3.1cm, minimum height=2.9cm, align=center, font=\footnotesize] (kinA) at (8.2, 2.0) {
                    \textbf{Kinematical Chart}\\[4pt]
                    $\unphysical{\big\{\widehat{x}_i, \widehat{p}_i\big\}_{i\neq \boldsymbol{A}}}$\\[5pt]
                    $\big(\widehat{x}_{A_R}^{\,(m_A)}, \widehat{p}_{A_R}^{\,(m_A)}\big)$\\[5pt]
                    $\unphysical{\big(\widehat{x}_{A_L}^{\,(m_A)}, \widehat{p}_{A_L}^{\,(m_A)}\big)}$
                };

                \node[draw, rounded corners=4pt, fill=white, minimum width=3.6cm, minimum height=2.9cm, align=center, font=\footnotesize] (relA) at (13.2, 2.0) {
                    \textbf{Relational Canonical Chart}\\[4pt]
                    $\big\{\widehat{x}_{i|A_1}, \widehat{p}_{i|A_2}\big\}_{i\neq \boldsymbol{A}}$\\[5pt]
                    $\underbrace{\big(\widehat{x}_{CM|A_1}^{\,(M)}, \widehat{p}_{CM|A_2}^{\,(M)}\big)}_{\text{extra-particle d.o.f.}}$\\[3pt]
                    $\unphysical{\big(\widehat{x}_{CM}^{\,(M)}, \widehat{p}_{CM}^{\,(M)}\big)}$
                };

                \draw[->, very thick] (kinA.east) -- node[above, font=\footnotesize] {$\widehat{R}_{\boldsymbol{A}}$} node[below, font=\scriptsize, align=center] {unitary\\[-2pt]relativisation} (relA.west);

                \node[draw=black!70, fill=gray!10, rounded corners=3pt, font=\footnotesize, inner sep=4pt] at (10.8, -0.25) {
                    $\widehat{V}_{\boldsymbol{A}} = \widehat{F}_{\boldsymbol{A}} \circ \widehat{R}_{\boldsymbol{A}}^\dagger \implies \mathcal{H}_{\mathrm{phys}}^{(M)} \simeq \mathcal{H}_{CM|\boldsymbol{A}}^{(M)} \otimes \bigotimes_{i\neq \boldsymbol{A}} \mathcal{H}_{i|\boldsymbol{A}}$
                };
                \end{tikzpicture}%
            }%
        }
        \caption{Ideal two-particle QRF $\boldsymbol{A}=(A_1,A_2)$ for the centrally extended Galilei group.}
        \label{fig:canonical_panel_b}
    \end{subfigure}

    \caption{Comparison between the two canonical relational perspectives for Galilean symmetry. Non-invariant quantities under the Galilei group are highlighted in red. (a) Applying the subgroup relativisation maps $\widehat{R}_A$ and $\widehat{R}_{CM|A}$ sequentially defines $(N-1)$ positions relative to $A$ and momenta relative to $CM$, or viceversa; (b) Using a two-particle ideal frame $\boldsymbol{A}=(A_1,A_2)$, the relational coordinates are the $(N-2)$ positions and momenta relative to $\boldsymbol{A}$, together with the extra-particle pair $\big(\widehat{x}_{CM|A_1}^{(M)},\widehat{p}_{CM|A_2}^{(M)}\big)$, that is the image under the relativisation map $\widehat{R}_{\boldsymbol{A}}$ of the frame's internal relative coordinates $\big(\widehat{x}_{A_R}^{(m_A)},\widehat{p}_{A_R}^{(m_A)}\big)$}
    \label{fig:canonical_perspectives_comparison}
\end{figure}

\subsection{Ideal quantum reference frame for the centrally extended Galilei group}\label{sec:Galilei-ideal-frame}

An ideal QRF for the Galilei group needs two distinct d.o.f. to act as a simultaneous reference for positions and velocities. Therefore, this QRF can be a system of two particles $\boldsymbol{A} = (A_1,A_2)$ with masses $m_{A_1}+m_{A_2}=m_{A}$, choosing $A_1$ as a reference for positions and $A_2$ as a reference for velocities, such that the corresponding relational chart induces the subsystem structure of \cref{eq:two-particles-subs-structure}. As shown in ref. \cite{CastroRuizOreshkov2025}, such a two particle system constitutes an ideal QRF for the centrally extended Galilei group. To see this, we define the centre of mass coordinates via a canonical transformation
\begin{equation}\label{eq:ideal-frame-gal-2-particles}
\begin{pmatrix}
\unphysical{\widehat{x}_{A_1}}\\
\unphysical{\widehat{p}_{A_1}}\\
\unphysical{\widehat{x}_{A_2}}\\
\unphysical{\widehat{p}_{A_2}}
\end{pmatrix}
\mapsto
\begin{pmatrix}
\unphysical{\widehat{x}_{A_L}^{(m_A)} \coloneq \frac{m_{A_1} \widehat{x}_{A_1}+m_{A_2}\widehat{x}_{A_2}}{m_A}}\\
\unphysical{\widehat{p}_{A_L}^{(m_A)}\coloneq \widehat{p}_{A_1}+\widehat{p}_{A_2}} \\
\widehat{x}_{A_R}^{(m_A)}\coloneq \frac{m_{A_2}}{m_A}(\widehat{x}_{A_1}-\widehat{x}_{A_2})\\
\widehat{p}_{A_R}^{(m_A)}=\widehat{p}_{A_1}-\frac{m_{A_1}}{m_{A_2}}\widehat{p}_{A_2}
\end{pmatrix}
\implies 
    \mathcal{H}_{\boldsymbol A}^{(m_A)}  \simeq  \mathcal{H}_{A_L}^{(m_A)} \otimes\mathcal{H}_{A_R}^{(m_A)}\;.
\end{equation}
Considering the direct sum over all mass sectors gives the Hilbert space structure of a regular representation of the group, that is an ideal QRF (see \cref{app:weak-approach}). A global group action as in \cref{eq:def-group-action-galilei-central-extension}, conventionally identified with a left-action, only acts on the centre-of-mass degree of freedom, which is therefore defined as left-regular (or gauge) subsystem. The complementary right-action affects instead the relative degree of freedom, which is therefore called right-regular (or colour) subsystem and physically represents an internal re-orientation of the frame's degrees of freedom. This allows us to define an orthonormal basis of configuration states labelled by group elements, here denoted by $(\theta,x,v)$
\begin{equation}\label{eq:def-configuration-state-regular-rep-Galilei}
    \ket{(\theta,x,v)}_{\boldsymbol A} \coloneq \widehat{U}_{A_L}(\theta,x,v) \ket{(0,0,0)}_{\boldsymbol A} =\int_{\mathbb{R}}^{\oplus} \dd{m_A} \,\sqrt{|m_A|}\, \int_{\mathbb{R}}   \dd{p}  \, \Big(\widehat{U}_{A_L}^{(m_A)}(\theta,x,v) \ket{m_A;p}_{A_L}\Big) \otimes \ket{m_A;p}_{A_R}\;,
\end{equation}
where $\widehat{U}_{A_L}^{(m_A)}(\theta,x,v) = \widehat{U}^{(m_{A_1})}_{A_1}(\theta,x,v)\otimes \widehat{U}^{(m_{A_2})}_{A_2}(\theta,x,v)$ is the action defined in \cref{eq:def-group-action-galilei-central-extension}. This basis defines covariant sharp PVM elements $\widehat{\Pi}_A(\theta,x,v) =\ketbra{(\theta,x,v)}{(\theta,x,v)}_A$ and, in each mass sector $m_A$, the equivalence $\ketbra{(\theta,x,v)}{(\theta,x,v)}_{{\boldsymbol{A}}}^{(m_A)} \cong m_{A_2}\, \ketbra{x}{x}_{A_1} \otimes \ketbra{m_{A_2}v}{m_{A_2}v}_{A_2}$ holds, so the position and velocity parameters $x$ and $v$ are physically encoded in particles $A_1$ and $A_2$, respectively.

\subsubsection{Relativisation and QRF perspective}

Similarly to what we have previously done, we seek a canonical transformation that realises the complete relational chart defined by the choice of QRF $\boldsymbol{A}$, which reads
\begin{equation}
\widehat{R}^{(M)}_{\boldsymbol{A}}\,\vcentcolon\,
\begin{pmatrix}
\unphysical{\{\widehat{x}_{i}\}_{i\neq A}}\\
\unphysical{\{\widehat{p}_{i}\}_{i\neq A}} \\
\widehat{x}_{A_R}^{\,(m_A)}\\
\widehat{p}_{A_R}^{\,(m_A)}\\
\unphysical{\widehat{x}_{A_L}^{\,(m_A)}}\\
\unphysical{\widehat{p}_{A_L}^{\,(m_A)}}\\
m_A
\end{pmatrix} 
\mapsto
\begin{pmatrix}
\{\widehat{x}_i -\widehat{x}_{A_1}\}_{i\neq A}\\
\{\widehat{p}_i - \frac{m_i}{m_{A_2}}\widehat{p}_{A_2}\}_{i\neq A}\\
 \widehat{x}_{A_1}-\sum_i m_i \widehat{x}_i/M\\
\sum_i \widehat{p}_i-\frac{M}{m_{A_2}}\widehat{p}_{A_2}\\
\unphysical{\sum_i m_i \widehat{x}_i/M}\\
\unphysical{\sum_i \widehat{p}_i}\\
m_A+\sum_{i\neq A}m_i
\end{pmatrix}
\simeq
\begin{pmatrix}
{\{\widehat{x}_{i|A_1}\}_{i\neq {\boldsymbol{A}}}}\\
\{\widehat{p}_{i|A_2}\}_{i\neq {\boldsymbol{A}}} \\
\widehat{x}^{\,(M)}_{CM|A_1}\\
\widehat{p}^{\,(M)}_{CM|A_2}\\
\unphysical{\widehat{x}^{(M)}_{CM}}\\
\unphysical{\widehat{p}^{(M)}_{T}}\\
M
\end{pmatrix}.
\label{eq:relativization-map-galilei-ideal-explicit}
\end{equation}
This is again achieved through a unitary relativisation map, defined by the $G$-covariant PVM with elements $\ketbra{(\theta,x,v)}{(\theta,x,v)}_{\boldsymbol{A}}$ corresponding to the configuration states of \cref{eq:def-configuration-state-regular-rep-Galilei}, that is given by
\begin{equation}\label{eq:relativization-map-galilei-ideal}
    \widehat{R}_{\boldsymbol{A}} \coloneq \int \dd{\mu(\theta,x,v)} \, \ketbra{(\theta,x,v)}{(\theta,x,v)}_{\boldsymbol{A}} \bigotimes_{i\neq {\boldsymbol A}} \widehat{U}^{\,(m_i)}_i(\theta,x,v) \;,
\end{equation}
where $i\neq {\boldsymbol{A}}$ stands for $i\notin\{A_1,A_2\}$ and $\dd{\mu(\theta,x,v)}=\dd{\theta}\,\dd{x}\,\dd{v}/(2\pi\hbar)^2$ is the Haar measure \footnote{With this convention, the central parameter $\theta$ has dimensions of an action times an inverse mass.}. In each mass sector $m_A=m_{A_1}+m_{A_2}$, this map implements the canonical transformation of \cref{eq:relativization-map-galilei-ideal-explicit} (explicit computations can be found in \cref{app:reg-rep}). The $(N-2)$ absolute position and momentum pairs $\big\{(\widehat{x}_{i},\widehat{p}_i)\big\}_{i\neq {\boldsymbol{A}}}$ are mapped to the relative positions and velocities $\big\{(\widehat{x}_{i|A_1},\widehat{p}_{i|A_2})\big\}_{i\neq {\boldsymbol{A}}}$, and the generators of the local left-action on $\boldsymbol{A}$, corresponding to the centre of mass position and momentum of the two particles $(A_1,A_2)$, are mapped to the generators of the global group action, namely the centre of mass $(\widehat{x}_{CM},\widehat{p}_{CM}, \widehat{M})$. Finally, the generators of the right-action on $\boldsymbol{A}$, corresponding to the relative position and momentum of the two particles $(A_1,A_2)$, are mapped to the so called extra-particle subsystem $(\widehat{x}_{CM|A_1},\widehat{p}_{CM|A_2})$ \cite{CastroRuizOreshkov2025}, which physically encodes the position of $A_1$ and the velocity of $A_2$ relative to the centre of mass. This canonical chart induces the subsystem structure of \cref{eq:two-particles-subs-structure}, \emph{i.e.} the perspective of $\boldsymbol{A}$, with the isomorphism in the last step of \cref{eq:relativization-map-galilei-ideal-explicit} realised by the jump map
\begin{equation}
   \widehat{V}_{\boldsymbol{A}} = \widehat{F}_{\boldsymbol{A}} \circ \widehat{R}^{\,\dagger}_{\boldsymbol{A}} \,\implies  \,   \mathcal{H}^{(M)}_{\mathrm{kin}}
    \simeq 
    \mathcal{H}_{CM}^{(M)}\, \otimes \, \mathcal{H}^{(M)}_{CM|\boldsymbol{A}} \, \bigotimes_{i\neq \boldsymbol{A}} \, \mathcal{H}_{i|\boldsymbol{A}}\;. 
\end{equation}
Imposing the Galilei symmetry amounts to retaining only the Galilean invariant degrees of freedom in this tensor product structure, therefore treating the non-invariant canonical pair $\big(\widehat{x}_{CM}, \widehat{p}_{CM}\big)$ as unphysical. The physical algebra is then generated by the remaining observables in the canonical chart, namely the $N-2$ relational positions and velocities together with the extra-particle, $ \mathcal{A}_{\mathrm{phys}}^{(M)} = \Big \langle \big\{\,(\widehat{x}_{i|A_1}, \widehat{p}_{i|A_2})\big\}_{i\neq {\boldsymbol{A}}}\;, \;\;  (\widehat{x}^{\,(M)}_{CM|A_1},
\widehat{p}^{\,(M)}_{CM|A_2})\Big \rangle$. The relativisation procedure for the centrally extended Galilei group outlined above is depicted in \cref{fig:canonical_panel_b}.

\subsubsection{Quantum reference frame transformations}

Any other pair of particles ${\boldsymbol{B}}=(B_1,B_2)$ can be used as a QRF instead of ${\boldsymbol{A}}$, and the two perspectives are related to each other $\big(\widehat{x}^{\,(M)}_{CM|A_1} ,\widehat{p}^{\,(M)}_{CM|A_2}\big)\,\big(\widehat{x}_{i|A_1},\,\widehat{p}_{i|A_2}\big)_{i\neq {\boldsymbol{A}}}
 \leftrightarrow  \big(\widehat{x}^{\,(M)}_{CM|B_1},\widehat{p}^{\,(M)}_{CM|B_2}\big)\,\big(\widehat{x}_{i|B_1},\,\widehat{p}_{i|B_2}\big)_{i\neq {\boldsymbol{B}}}\;$. A QRFT is a passive transformation between the two relational charts
\begin{equation}\label{Galilei_eq:two_particles_passive_QRFT_action}
\widehat{S}_{A\to B}\,\vcentcolon\,
\begin{pmatrix}
{\big\{\widehat{x}_{i|A_1}\big\}_{i\neq {\boldsymbol{A}},{\boldsymbol{B}}}}\\
\big\{\widehat{p}_{i|A_2}\big\}_{i\neq {\boldsymbol{A}},{\boldsymbol{B}}}\\
\widehat{x}_{B_1|A_1}\\
\widehat{p}_{B_1|A_2}\\
\widehat{x}_{B_2|A_1}\\
\widehat{p}_{B_2|A_2}\\
\widehat{x}^{\,(M)}_{CM|A_1}\\
\widehat{p}^{\,(M)}_{CM|A_2}\\
\end{pmatrix}
\mapsto
\begin{pmatrix}
{\big\{\widehat{x}_{i|B_1}-\widehat{x}_{A_1|B_1}\big\}_{i\neq {\boldsymbol{A}},{\boldsymbol{B}}}}\\
\big\{\widehat{p}_{i|B_2}- \frac{m_i}{m_{A_2}}\widehat{p}_{A_2|B_2}\big\}_{i\neq {\boldsymbol{A}},{\boldsymbol{B}}} \\
-\widehat{x}_{A_1|B_1}\\
\widehat{p}^{\,(M)}_{CM|B_2}
 -\sum_{i\neq A,B}\widehat{p}_{i|B_2}
 -\qty(1+\frac{m_{B_1}}{m_{A_2}})\widehat{p}_{A_2|B_2}
 -\widehat{p}_{A_1|B_2}\\
-\frac{M}{m_{B_2}}\widehat{x}^{\,(M)}_{CM|B_1}
-\sum_{i\neq A,B} \frac{m_i}{m_{B_2}}\widehat{x}_{i|B_1}
-\qty(1+\frac{m_{A_1}}{m_{B_2}}) \widehat{x}_{A_1|B_1}
-\frac{m_{A_2}}{m_{B_2}}\widehat{x}_{A_2|B_1}\\
-\frac{m_{B_2}}{m_{A_2}}\widehat{p}_{A_2|B_2}\\
\widehat{x}^{(M)}_{CM|B_1}+\widehat{x}_{A_1|B_1}\\
\widehat{p}^{\,(M)}_{CM|B_2}- \frac{M}{m_{A_2}}\widehat{p}_{A_2|B_2}\\
\end{pmatrix}\;.
\end{equation}
The unitary map that realises this transformation is the QRFT defined in ref. \cite{CastroRuizOreshkov2025} as a composition of jump maps $ \widehat{S}_{{\boldsymbol A}\to {\boldsymbol B}} = \widehat{V}_{\boldsymbol{B}} \circ \widehat{V}_{\boldsymbol{A}}^{\,\dagger}$ (the explicit computations can be found in \cref{app:reg-rep}). 
This formulation in terms of canonical charts makes explicit the role of the extra particle for the unitarity of QRFTs, as identified in ref. \cite{CastroRuizOreshkov2025}. Indeed, we note that it is not possible to define a canonical transformation with the first $(N-2)$ relational degrees of freedom alone. The extra-particle pair $\big(\widehat{x}^{\,(M)}_{CM|A_1},\widehat{p}^{\,(M)}_{CM|A_2}\big)$ is needed to reconstruct the relational variables between the old and the new frame, in particular the observables $\widehat{p}_{B_1|A_2}$ and $\widehat{x}_{B_2|A_1}$. This is analogous to the role that the total charge plays for an Abelian symmetry group, as previously discussed for \cref{eq:iiia-one-subgroup-qrft}.

\section{The perspective of a quantum particle}\label{sec:bounded-frames}

Until now, we have dealt with ideal QRFs defining canonical phase space charts of relative positions and momenta. As discussed in \cref{sec:rel_charts}, when a single particle is used as a reference for both positions and momenta, the relational coordinates $\widehat{x}_{i|A}\coloneq\widehat{x}_i-\widehat{x}_A$ and $\widehat{p}_{i|A}\coloneq\widehat{p}_i-\frac{m_i}{m_A}\widehat{p}_A$ still provide a complete description of the physical phase space, but they are non-canonical. Consequently, the relational algebras $\mathcal{A}_{i|A}=\langle\widehat{x}_{i|A},\widehat{p}_{i|A}\rangle$, which collectively still generate the full physical algebra, do not commute and therefore cannot act on independent tensor factors, rather they act on a common relational Hilbert space
\begin{equation}
    \mathcal{H}_{\mathrm{kin}} \simeq \mathcal{H}_{CM}\otimes\mathcal{H}_{\mathrm{rel}|A}\;,\;\;\mathcal{H}_{\mathrm{rel}|A}\simeq\mathcal{L}^2(\mathbb{R}^{N-1})\;.
    \label{eq:single-particle-TPS}
\end{equation}
As discussed in \cref{sec:back_reaction}, the loss of a canonical tensor product structure reflects an operational restriction: the available resources single out positions and momenta relative to $A$ as the directly measurable observables, while alternative canonical coordinates must be accessed indirectly, making the frame's back-reaction unavoidable.

In the following, we construct such a single-particle perspective within weak symmetry reduction. Extending the construction of \cref{sec:ideal_QRF_galilei} to this case presents two difficulties. First, since unitary transformations preserve commutation relations, no unitary relativisation map can simultaneously map the kinematical positions and momenta to those relative to $A$. Second, since the algebras $\mathcal A_{i|A}$ do not mutually commute, no jump map can realise a Hilbert space factorisation in which each pair $(\widehat{x}_{i|A},\widehat{p}_{i|A})$ acts on an independent tensor factor. We address both difficulties by identifying $A$ with the centre of mass $A_L$ of an ideal two-particle frame $\boldsymbol A$ whose internal degree of freedom $A_R$ is inaccessible. This allows us to construct, through a Stinespring dilation, a non-unitary relativisation map yielding the complete non-canonical chart, including the global centre-of-mass coordinates. In doing so, we naturally recover the embedding introduced in ref.~\cite{EstebanBoundedQRF} and provide an explicit realisation of this construction for the non-Abelian centrally extended Galilei group. This allows us to realise the perspective of $A$ within a subspace of the ideal-frame perspective and thereby characterise the non-ideality of $A$ in terms of what its perspective lacks compared with that of $\boldsymbol A$. In particular, we show how the absence of the internal degree of freedom $A_R$ translates into a loss of independence among the relational subsystems of the ideal frame. Finally, we explicitly construct invertible QRFTs between the perspectives of different reference particles.

\subsection{A single particle as a non-ideal QRF}\label{sec:bounded-frame-POVM}

A single-particle $A$ is a unitary representation of the centrally extended Galilei group $\mathcal{H}_A=\int^\oplus_{\sigma_A} \dd{m_A}\,\mathcal{H}_A^{(m_A)}$, where $\mathcal{H}_A^{(m_A)}\simeq L^2(\mathbb{R})$ and $\sigma_A\subseteq\mathbb{R}$ is its (possibly bounded)  mass spectrum. In each mass sector, the position and velocity of particle $A$ satisfy
\begin{equation}\label{eqref:x-v-uncertainty-principle}
    \comm{\widehat{x}_A^{\,(m_A)}}{\widehat{v}_A^{\,(m_A)}} = \frac{i\hbar}{m_A}\;,
\end{equation}
where $\widehat{v}_A^{\,(m_A)}:=\widehat{p}_A^{\,(m_A)}/m_A$. Therefore, by the Heisenberg uncertainty principle, it cannot provide a sharp joint orientation observable for translations and boosts, and its orientation can only be described through a covariant POVM. Starting from a seed $\widehat{\Gamma}_A:=\widehat{\Gamma}_A(e)$, with $e=(0,0,0)$, the covariance requirement determines the remaining POVM densities as
\begin{equation}\label{non_ideal_eq:covariant-POVM-general-def}
    \widehat{\Gamma}_A(\theta,x,v)
    =
    \widehat{U}_A(\theta,x,v)\,
    \widehat{\Gamma}_A\,
    \widehat{U}_A^{\,\dagger}(\theta,x,v)\;,
\end{equation}
which must satisfy $\int \dd{\mu(\theta,x,v)}\,\widehat{\Gamma}_A(\theta,x,v)=\mathbb{I}_A$, with $\dd{\mu(\theta,x,v)}=\dd{\theta}\,\dd{x}\,\dd{v}/(2\pi\hbar)^2$. We consider rank-one POVM densities, obtained from
\begin{equation}\label{bounded_frame_eq:POVM_rank1}
    \widehat{\Gamma}_A=\ketbra{\psi}{\psi}_A\;,\;\;\ket{\psi}_A =\int^\oplus_{\sigma_A}\dd{m_A}\,\sqrt{|m_A|} \ket{m_A;\psi}_A = \int^\oplus_{\sigma_A}\dd{m_A}\,\sqrt{|m_A|}
    \int\dd{x}\,
    \psi(m_A;x)\ket{m_A;x}_A\;,
\end{equation}
where $\braket{m_A;\psi}{m_A;\psi}_A = 1$ in $\mathcal{H}_A^{(m_A)}$ and, for simplicity, we take these seed states to have vanishing mean position and velocity\footnote{Importantly, the seed has nothing to do with the quantum state in which the frame is prepared, rather it specifies an observable.}. A natural choice is the state that minimises the uncertainty relation in \cref{eqref:x-v-uncertainty-principle}. As shown in \cref{app:single-particle-dilation}, these are Gaussian states with both position and velocity spread inversely proportional to the mass $\Delta_\psi\widehat{x}_A^{\,(m_A)}=\sqrt{\hbar/2m_A\Omega_A}$, $\Delta_\psi\widehat{v}_A^{\,(m_A)} =\sqrt{\hbar\Omega_A/2m_A}$. In the limit of a very large mass $m_A\to\infty$, these states become mutually orthogonal, and the particle provides an increasingly sharp reference for position and velocity. 
Having specified the orientation POVM of $A$, we can now construct observables relative to it by means of the standard relativisation map~\cite{QRF-Loveridge,Bartlett2009BoundedQRF},
\begin{equation}
    \mathfrak{R}_A\Big[\widehat{O}_i\Big] = \int \dd{\mu(\theta,x,v)}\, \widehat{\Gamma}_A(\theta,x,v) \otimes \widehat{U}_i(\theta,x,v)\, \widehat{O}_i\, \widehat{U}_i^{\,\dagger}(\theta,x,v)\;,
    \label{non_ideal_eq:relativization_map}
\end{equation}
As we show below, for $\widehat O_i\in\{\widehat x_i,\widehat p_i\}$ this yields precisely the positions and momenta relative to $A$ introduced in \cref{sec:rel_charts}. However, \cref{non_ideal_eq:relativization_map} only acts on observables of particles other than $A$, while for ideal frames, the relativisation map also acts on the frame itself, supplying the global centre-of-mass coordinates needed to complete the chart (see \cref{sec:ideal_QRF_galilei}). We therefore seek an extension of \cref{non_ideal_eq:relativization_map} that achieves the same for a single-particle QRF.

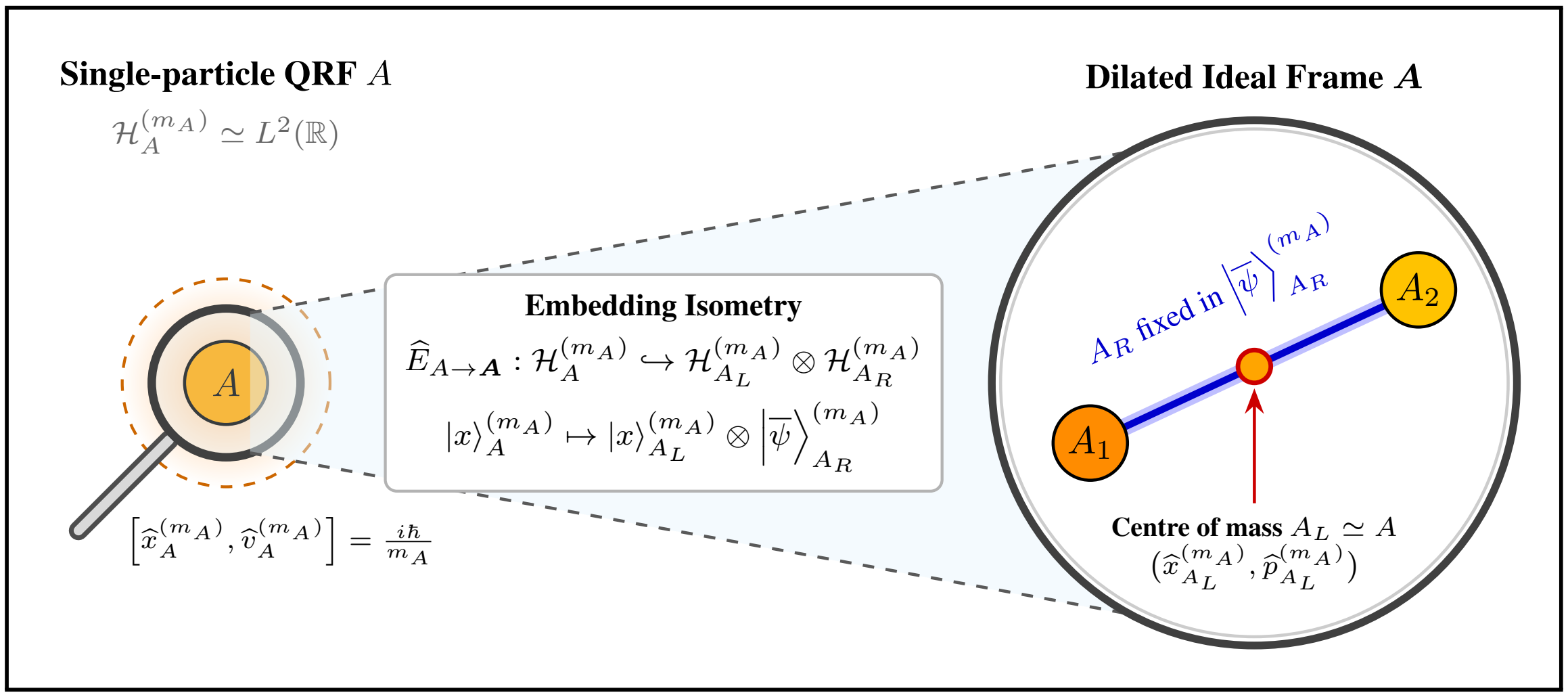
\begin{figure}[t]
    \centering
    \tikzset{every picture/.style={line width=0.75pt}}
    \setlength{\fboxsep}{10pt}
    \setlength{\fboxrule}{1pt}

    \resizebox{0.85\textwidth}{!}{%
        \fbox{%
            \begin{tikzpicture}[>=Stealth, scale=1]
            \node[font=\small\bfseries] at (1.8, 4.8) {Single-particle QRF $A$};
            \node[font=\footnotesize, text=gray!80!black] at (1.8, 4.3) {$\mathcal{H}_A^{(m_A)} \simeq L^2(\mathbb{R})$};

            \shade[inner color=orange!45, outer color=white] (1.8, 2.0) circle (0.95);
            \draw[dashed, orange!80!black] (1.8, 2.0) circle (0.95);
            \node[xshift=0.3cm, font=\scriptsize, text=black] at (2.0, 0.55) {$\comm{\widehat{x}_A^{(m_A)}}{\widehat{v}_A^{(m_A)}} = \frac{i\hbar}{m_A}$};

            \filldraw[fill={rgb,255:red,255;green,165;blue,0}, draw=black, thick] (1.8, 2.0) circle (0.38) node {\textbf{$A$}};

            \draw[line width=5pt, gray!60!black, line cap=round] (1.28, 1.48) -- (0.45, 0.65);
            \draw[line width=2.5pt, gray!30, line cap=round] (1.28, 1.48) -- (0.45, 0.65);
            \draw[line width=2.2pt, gray!50!black, fill=cyan!10, fill opacity=0.25] (1.8, 2.0) circle (0.68);

            \fill[cyan!8, opacity=0.45] (2.02, 2.64) -- (10.5, 4.20) -- (10.5, -0.20) -- (2.02, 1.36) -- cycle;
            \draw[dashed, thick, gray!70!black] (2.02, 2.64) -- (10.1, 4.12);
            \draw[dashed, thick, gray!70!black] (2.02, 1.36) -- (10.1, -0.12);

            \node[fill=white, draw=gray!60, rounded corners=3pt, inner sep=5pt, font=\footnotesize, align=center] at (5.8, 2.0) {
                \textbf{Embedding Isometry}\\[3pt]
                $\widehat{E}_{A\to\boldsymbol{A}} : \mathcal{H}_A^{(m_A)} \hookrightarrow \mathcal{H}_{A_L}^{(m_A)} \otimes \mathcal{H}_{A_R}^{(m_A)}$\\[3pt]
                $\ket{x}_A^{(m_A)} \mapsto \ket{x}_{A_L}^{(m_A)} \otimes \ket{\overline{\psi}}_{A_R}^{(m_A)}$
            };

            \node[font=\small\bfseries] at (11.2, 4.8) {Dilated Ideal Frame $\boldsymbol{A}$};

            \draw[line width=2pt, gray!50!black, fill=white] (11.2, 2.0) circle (2.4);
            \draw[line width=0.8pt, gray!40] (11.2, 2.0) circle (2.32);

            \coordinate (A1) at (9.7, 1.45);
            \coordinate (A2) at (12.7, 2.85);
            \coordinate (AL) at (11.2, 2.15);

            \draw[line width=4.5pt, blue!25, line cap=round] (A1) -- (A2);
            \draw[line width=1.8pt, blue!80!black] (A1) -- (A2)
                node[pos=0.48, above=7pt, sloped, font=\footnotesize, text=blue!80!black] {$A_R$ fixed in $\ket{\overline{\psi}}_{A_R}^{(m_A)}$};

            \filldraw[fill={rgb,255:red,255;green,140;blue,0}, draw=black, thick] (A1) circle (0.34) node {\textbf{$A_1$}};
            \filldraw[fill={rgb,255:red,255;green,195;blue,0}, draw=black, thick] (A2) circle (0.34) node {\textbf{$A_2$}};

            \filldraw[fill={rgb,255:red,255;green,165;blue,0}, draw=red!80!black, line width=1.2pt] (AL) circle (0.15);
            \draw[<-, thick, red!80!black] (11.2, 1.95) -- (11.2, 0.90) node[below, font=\scriptsize, align=center, text=black] {
                \textbf{Centre of mass $A_L \simeq A$}\\
                $\big(\widehat{x}_{A_L}^{(m_A)}, \widehat{p}_{A_L}^{(m_A)}\big)$
            };
            \end{tikzpicture}%
        }%
    }
    \caption{Physical intuition for the isometry $\widehat{E}_{A\to\boldsymbol{A}}$ of a single-particle non-ideal QRF $A$ into an ideal two-particle frame $\boldsymbol{A}=(A_1,A_2)$. The single particle $A$ is identified with the centre of mass subsystem $A_L$, while the internal relative degree of freedom $A_R$ connecting the two constituent particles (solid blue line) acts as an inaccessible environment fixed in the state $\ket{\overline{\psi}}$.}
    \label{fig:magnifying_glass_embedding}
\end{figure}

\subsection{Relativisation to a non-ideal frame by Stinespring dilation}\label{sec:bounded-frames-dilation}

The ideal-frame construction itself suggests how to obtain such an extension. Indeed, recall from \cref{sec:Galilei-ideal-frame} that an ideal Galilean QRF $\boldsymbol A=(A_1,A_2)$ carries the regular representation of the group, with $ \mathcal{H}_{\boldsymbol A} \simeq\int_{\mathbb{R}}^{\oplus}\dd{m_A}\,  \mathcal{H}_{A_L}^{(m_A)} \otimes\mathcal{H}_{A_R}^{(m_A)}\;$. In each mass sector, $A_L$ describes the centre of mass of a two-particle system and carries precisely the same representation of the Galilei group as a single particle of mass $m_A$, while $A_R$ describes their relative motion. We can therefore think of the single particle $A$ as a two-particle system to which we have access only through its centre of mass $A_L$ (see \cref{fig:magnifying_glass_embedding}). Indeed, recall that a two-particle system provides two independent references for positions $\widehat{x}_{A_1}^{\,(m_A)} =\widehat{x}^{\,(m_A)}_{A_L}+\widehat{x}^{\,(m_A)}_{A_R}$ and velocities $\widehat{v}^{\,(m_A)}_{A_2} =\frac{1}{m_A}\bigl(\widehat{p}^{\,(m_A)}_{A_L}-\widehat{p}^{\,(m_A)}_{A_R}\bigr)$, so that $ \comm{\widehat{x}^{\,(m_A)}_{A_1}}{\widehat{v}^{\,(m_A)}_{A_2}}  =\frac{1}{m_A}\left( \comm{\widehat{x}^{\,(m_A)}_{A_L}}{\widehat{p}^{\,(m_A)}_{A_L}}  -\comm{\widehat{x}^{\,(m_A)}_{A_R}}{\widehat{p}^{\,(m_A)}_{A_R}} \right) =\frac{i\hbar}{m_A}-\frac{i\hbar}{m_A}=0$. Identifying $A$ with $A_L$, we recognise in the first term precisely the commutator of \cref{eqref:x-v-uncertainty-principle} that prevents a single particle from providing a sharp joint reference for position and velocity. The internal degree of freedom $A_R$ compensates exactly for this non-commutativity, allowing the composite frame to provide a sharp joint orientation. This suggests a simple way of extending the ideal-frame construction to a single particle, namely to supply $A$ with the missing degree of freedom $A_R$, treating it as an inaccessible environment prepared in a fixed state, and ask whether the POVM and relativisation map of \cref{bounded_frame_eq:POVM_rank1,non_ideal_eq:relativization_map} are recovered by discarding this environment. For this, we need an isometry $ \widehat{E}_{A\to\boldsymbol{A}}\vcentcolon \mathcal{H}_A\to\mathcal{H}_{\boldsymbol{A}}$ that realises a Naimark dilation of the orientation POVM of $A$ to the sharp orientation observable of $\boldsymbol A$, that is
\begin{equation}
    \widehat{E}_{A\to\boldsymbol{A}}^{\,\dagger}
    \ketbra{g}{g}_{\boldsymbol{A}}
    \widehat{E}_{A\to\boldsymbol{A}}
    =
    \widehat{U}_A(g)\ketbra{\psi}{\psi}_A
    \widehat{U}_A^{\,\dagger}(g)
    =
    \widehat{\Gamma}_A(g)\;.
\end{equation}
As we show in \cref{app:single-particle-relativisation}, this isometry reads
\begin{equation}\label{eq:isometry/embedding_galilei}
\widehat{E}_{A\to\boldsymbol{A}}=\int^\oplus_{\sigma_A}\dd{m_A}\int\dd{x}\,\ket{x}_{A_L}^{(m_A)}\otimes\ket{\overline{\psi}}_{A_R}^{(m_A)}\bra{x}^{(m_A)}_A\;,
\end{equation}
where $\overline{\psi}$ is the complex conjugate of the POVM seed state $\psi$ of \cref{bounded_frame_eq:POVM_rank1}. In each mass sector $m_A\in\sigma_A$, the isometry identifies the state of $A$ with that of the centre of mass $A_L$ and supplies the internal degree of freedom $A_R$ in the state $\ket{\overline{\psi}}_{A_R}^{(m_A)}$, without introducing any additional independent degree of freedom (see \cref{fig:magnifying_glass_embedding}). The isometry satisfies $\widehat{E}_{A\to\boldsymbol{A}}^{\,\dagger}\widehat{E}_{A\to\boldsymbol{A}}=\mathbb{I}_A$, and its image is defined by the projector
\begin{equation}
    \widehat{\pi}_{A_R}\coloneq \widehat{E}_{A\to\boldsymbol{A}} \widehat{E}_{A\to\boldsymbol{A}}^{\,\dagger} = \int^\oplus_{\sigma_A}\dd{m_A}\, \qty( \mathbb{I}_{A_L}^{(m_A)} \otimes \ketbra{\overline{\psi}}{\overline{\psi}}_{A_R}^{(m_A)}
    )\;.
    \label{eq:isometry-projector}
\end{equation}
Thus, $\widehat{\pi}_{A_R}$ selects the single-particle frame as a subspace of the ideal frame by restricting its masses to $\sigma_A$ and, within each mass sector, fixing its internal degree of freedom in a one-dimensional subspace. This isometry then allows us to construct a Stinespring dilation of \cref{non_ideal_eq:relativization_map} to the unitary relativisation map defined for the ideal frame $\boldsymbol{A}$, explicitly
\begin{equation}\label{bounded_frame_eq:relativization-map-channel}
    \mathfrak{R}_A\qty[\widehat{O}_{AS}] \coloneq \widehat{E}_{A\to\boldsymbol{A}}^{\,\dagger} \qty[\widehat{R}_{\boldsymbol{A}} \qty( \mathbb{I}_{A_R}\otimes\widehat{O}_{A_LS})\widehat{R}_{\boldsymbol{A}}^{\,\dagger}
    ] \,\widehat{E}_{A\to\boldsymbol{A}}\;,
\end{equation}
We immediately see that this extension achieves our goal of completing the relational chart with the global centre-of-mass coordinates. Indeed, as we show in \cref{app:single-particle-relativisation}, it maps the local symmetry action on $A_L\simeq A$ to the global action,
\begin{equation}
    \mathfrak{R}_A\qty[\widehat{U}_{A_L}(g)\otimes\mathbb{I}_S] = \widehat{U}_A(g)\otimes\widehat{U}_S(g)\;.
    \label{eq:non-ideal-rel-map-frame}
\end{equation}
For observables acting on $S$ alone, \cref{bounded_frame_eq:relativization-map-channel} reduces to the standard relativisation map for non-ideal QRFs of \cref{non_ideal_eq:relativization_map}. In \cref{app:single-particle-relativisation} we compute its action on the Weyl operators generating each particle algebra $\mathcal{A}_i=\langle\widehat{x}_i,\widehat{p}_i\rangle$, which reads
\begin{equation}
    \mathfrak{R}_A\Big[\widehat{U}_i(\phi,a,b)\Big] = \int^\oplus_{\sigma_A} \dd{m_A}\, \exp\!\left\{-\frac{i}{\hbar} \qty[-m_i\phi+a\qty(\widehat{p}_i-\frac{m_i}{m_A}\widehat{p}_A^{\,(m_A)})-m_i b\qty(\widehat{x}_i-\widehat{x}_A^{\,(m_A)})]\right\}\chi_{\psi,A}^{(m_A)}\!\qty(\frac{m_i}{m_A}a,\frac{m_i}{m_A}b)\;,
    \label{eq:non-ideal-rel-map-Weyl}
\end{equation}
where $\chi_{\psi,A}^{(m_A)}(x,v)\coloneq\mel{m_A;\psi}{\widehat{U}_A(0,x,v)}{m_A;\psi}_A$ is the characteristic function of the POVM seed state. Notice that the choice of orientation POVM enters \cref{eq:non-ideal-rel-map-Weyl} only through this scalar factor in each mass sector. Importantly, this factor does not affect the generated relational algebras\footnote{Since $\chi_{\psi,A}^{(m_A)}(0,0)=1$, continuity ensures that it is non-zero in a neighbourhood of the origin. \Cref{eq:non-ideal-rel-map-Weyl} therefore gives the relational Weyl operators in that neighbourhood after division by a non-zero scalar. These operators generate the same algebra as the full Weyl family.}, which are precisely those associated with the positions and momenta relative to $A$ ,
\begin{equation}
    \mathcal{A}^{(m_A)}_{i|A} \coloneq \Big\langle\mathfrak{R}_A^{(m_A)}[\mathcal{A}_i]\Big\rangle = \left\langle \big ( \widehat{x}_i-\widehat{x}_A^{\,(m_A)}, \widehat{p}_i-\frac{m_i}{m_A}\widehat{p}_A^{\,(m_A)} \big)\right\rangle\;.
    \label{eq:relational-subsystem-algebras-non-ideal}
\end{equation}
This raises the question of whether the choice of the POVM seed state has any observable consequences. We address this question in \cref{sec:bounded-frames-relative-effects}, where we show that, under a specific measurement prescription, the seed state determines the noise in measurements of relational observables. Now, from \cref{eq:non-ideal-rel-map-Weyl} and \cref{eq:non-ideal-rel-map-frame} we can read out the action of the relativisation map on the kinematical chart
\begin{equation}
\mathfrak{R}^{(m_A)}_A \,\vcentcolon\,
\begin{pmatrix}
    \unphysical{\big\{\widehat{x}_i\big\}_{i\neq A}}\\
    \unphysical{\big\{\widehat{p}_i\big\}_{i\neq A}}\\
    \unphysical{\widehat{x}^{\,(m_A)}_A}\\
    \unphysical{\widehat{p}^{\,(m_A)}_A}\\
    m_A
\end{pmatrix}
\mapsto
\begin{pmatrix}
    \big\{\widehat{x}_{i|A}^{\,(m_A)} \coloneq\widehat{x}_i-\widehat{x}^{\,(m_A)}_A\big\}_{i\neq A}\\
    \big\{\widehat{p}_{i|A}^{\,(m_A)}\coloneq\widehat{p}_i-\frac{m_i}{m_A}\widehat{p}^{\,(m_A)}_A\big\}_{i\neq A}\\
    \unphysical{\frac{1}{M}\sum_i m_i\widehat{x}_i}\\
    \unphysical{\sum_i\widehat{p}_i}\\
    \sum_i m_i
\end{pmatrix}\;.
\label{eq:rel_map_action_non_ideal}
\end{equation}
Thus, the dilation yields a complete chart consisting of the positions and momenta relative to $A$ together with the global centre-of-mass pair. The latter factorises, while the non-commuting relative subsystems of \cref{eq:relational-subsystem-algebras-non-ideal} act on a common relational factor,
\begin{equation}
    \mathcal{A}^{(m_A)}_{\mathrm{phys}} = \bigvee_{i\neq A}\mathcal{A}^{(m_A)}_{i|A}\;,\;\;\mathcal{H}^{(m_A)}_{\mathrm{kin}} = \mathcal{H}^{(m_A)}_{CM} \otimes \mathcal{H}^{(m_A)}_{\mathrm{rel}|A}\;, \;\;\mathcal{H}^{(m_A)}_{\mathrm{rel}|A} \simeq L^2\qty(\mathbb{R}^{N-1})\;.
    \label{eq:non-ideal-relational-algebra}
\end{equation}
Thus, despite the non-unitarity of the relativisation map, we have obtained a complete relational chart and recovered the subsystem structure associated with a single-particle QRF.
By identifying the single particle $A$ with a subspace of the ideal frame $\boldsymbol A$, the isometry of \cref{eq:isometry/embedding_galilei} allows us to characterise its non-ideality in terms of what it lacks compared with an ideal frame. This is precisely the idea underlying the embedding introduced in ref.~\cite{EstebanBoundedQRF} and reviewed in \cref{app:weak-approach}. Indeed, as we show in \cref{app:single-particle-embedding}, the same isometry, expressed in the group-orientation basis, coincides with this embedding. Ref.~\cite{EstebanBoundedQRF} works out explicitly the case of Abelian groups, where non-ideality amounts to the absence of certain values of the charge. For non-Abelian groups, a non-ideal QRF may additionally lack degrees of freedom within each charge sector, as is the case here, where the single particle lacks the internal degree of freedom $A_R$ of the ideal two-particle frame. We now investigate how the absence of this degree of freedom affects the subsystem structure defining the QRF's perspective.

\begin{figure}[t]
    \centering
    \tikzset{every picture/.style={line width=0.75pt}}
    \setlength{\fboxsep}{10pt}
    \setlength{\fboxrule}{1pt}

    \begin{subfigure}[b]{\textwidth}
        \centering
        \resizebox{0.85\textwidth}{!}{%
            \fbox{%
                \begin{tikzpicture}[>=Stealth, scale=1]
                \node[draw, rounded corners=4pt, fill=white, minimum width=2.8cm, minimum height=2.5cm, align=center, font=\footnotesize] (kin) at (1.5, 1.8) {
                    \textbf{Kinematical Chart}\\[4pt]
                    $\unphysical{\big\{\widehat{x}_i, \widehat{p}_i\big\}_{i\neq A}}$\\[5pt]
                    $\unphysical{\big(\widehat{x}_A^{(m_A)}, \widehat{p}_A^{(m_A)}\big)}$
                };

                \draw[->, very thick] (kin.east) -- node[above, font=\footnotesize] {$\mathfrak{R}_A^{(m_A)}$} node[below, font=\scriptsize, align=center] {non-unitary\\[-2pt]relativisation} (4.6, 1.8);

                \node[draw, rounded corners=4pt, fill=white, minimum width=3.1cm, minimum height=2.5cm, align=center, font=\footnotesize] (rel) at (6.3, 1.8) {
                    \textbf{Non-Canonical Chart}\\[4pt]
                    $\big\{\widehat{x}_{i|A}^{(m_A)}, \widehat{p}_{i|A}^{(m_A)}\big\}_{i\neq A}$\\[5pt]
                    $\unphysical{\big(\widehat{x}_{CM}^{(M)}, \widehat{p}_{CM}^{(M)}\big)}$
                };

                \draw[gray!50, thick] (8.3, -0.3) -- (8.3, 3.8);

                \node[font=\small\bfseries] at (12.0, 3.55) {Shared reference $A$ couples relational subsystems};

                \filldraw[fill={rgb,255:red,0;green,128;blue,0}, draw=black] (9.3, 2.0) circle (0.33) node[text=white] {\textbf{$B$}};
                \shade[inner color=orange!40, outer color=white] (12.0, 2.0) circle (0.72);
                \draw[dashed, orange!80!black] (12.0, 2.0) circle (0.72);
                \filldraw[fill={rgb,255:red,255;green,165;blue,0}, draw=black] (12.0, 2.0) circle (0.33) node {\textbf{$A$}};
                \filldraw[fill={rgb,255:red,0;green,0;blue,255}, draw=black] (14.7, 2.0) circle (0.33) node[text=white] {\textbf{$C$}};

                \draw[<->, thick, blue!70!black] (9.65, 2.15) to[bend left=22] node[above,  xshift=-0.3cm, font=\scriptsize] {$\widehat{x}_{B|A} = \widehat{x}_B - \widehat{x}_A$} (11.65, 2.15);
                \draw[<->, thick, dashed, purple!80!black] (9.65, 1.85) to[bend right=22] node[below, font=\scriptsize] {$\widehat{p}_{B|A}$} (11.65, 1.85);

                \draw[<->, thick, blue!70!black] (12.35, 2.15) to[bend left=22] node[above, font=\scriptsize] {$\widehat{x}_{C|A}$} (14.35, 2.15);
                \draw[<->, thick, dashed, purple!80!black] (12.35, 1.85) to[bend right=22] node[below, xshift=0.5cm, font=\scriptsize] {$\widehat{p}_{C|A} = \widehat{p}_C - \frac{m_C}{m_A}\widehat{p}_A$} (14.35, 1.85);

                \node[draw=red!75!black, fill=red!6, rounded corners=3pt, font=\footnotesize, inner sep=4pt] at (12.0, 0.25) {
                    $\comm{\widehat{x}_{B|A}}{\widehat{p}_{C|A}} = \comm{-\widehat{x}_A}{-\frac{m_C}{m_A}\widehat{p}_A} = i\hbar\frac{m_C}{m_A} \neq 0 \implies \comm{\mathcal{A}_{B|A}}{\mathcal{A}_{C|A}} \neq 0$
                };
                \end{tikzpicture}%
            }%
        }
        \caption{The relativisation map $\mathfrak{R}_A$ produces a complete non-canonical relational chart where every particle references both its position and velocity to the same quantum particle $A$, preventing a tensor-product decomposition into independent particle subsystems.}
        \label{fig:non_ideal_panel_a}
    \end{subfigure}

    \vspace{0.6cm}

    \begin{subfigure}[b]{\textwidth}
        \centering
        \resizebox{0.85\textwidth}{!}{%
            \fbox{%
                \begin{tikzpicture}[>=Stealth, scale=1]
                \node[draw, rounded corners=4pt, fill=gray!8, text width=5.6cm, align=left, font=\footnotesize, inner sep=6pt] at (2.7, 2.0) {
                    $\bullet$ \textbf{Isometric Jump:}
                    $$\widehat{\mathcal{V}}_A = \widehat{V}_{\boldsymbol{A}}\big(\widehat{E}_{A\to\boldsymbol{A}}\otimes\mathbb{I}_S\big)$$
                    $\bullet$ \textbf{Collective Mode Projected by  $\widehat{\pi}_{\boldsymbol{A}}$:}
                    $$\widehat{x}_{\pi_{\boldsymbol{A}}} = \frac{m_S}{m_A}\widehat{x}_{S|\boldsymbol{A}} + \frac{M}{m_A}\widehat{x}_{CM|\boldsymbol{A}}$$
                    $$\widehat{p}_{\pi_{\boldsymbol{A}}} = \widehat{p}_{CM|\boldsymbol{A}} - \widehat{p}_{S|\boldsymbol{A}}$$
                    $\bullet$ \textbf{Projected Relational Space:}
                    $$\mathcal{H}_{\mathrm{rel}|\boldsymbol{A}}^{\pi_{\boldsymbol{A}}, (M)} = \operatorname{Im}\big(\widehat{\pi}_{\boldsymbol{A}}\big)_{\mathrm{rel}|\boldsymbol{A}} \simeq L^2\big(\mathbb{R}^{N-1}\big)$$
                };

                \draw[gray!50, thick] (6.1, -0.3) -- (6.1, 4.1);

                \node[font=\small] (cdTL) at (7.4, 3.1) {$\mathcal{H}_A \otimes \mathcal{H}_S$};
                \node[font=\small] (cdTR) at (12.8, 3.1) {$\mathcal{H}_{A_L} \otimes \mathrm{Span}\big\{\ket{\overline{\psi}}_{A_R}\big\} \otimes \mathcal{H}_S$};
                \node[font=\small] (cdBR) at (12.8, 0.7) {$\mathcal{H}_{CM}^{(M)} \otimes \underbrace{\Bigg(\mathcal{H}^{(M)}_{CM|\boldsymbol{A}}\bigotimes_{i\neq \boldsymbol{A}}\mathcal{H}_{i|\boldsymbol{A}}\Bigg)^{\pi_{\boldsymbol{A}}}}_{\simeq\,\mathcal{H}_{\mathrm{rel}|\boldsymbol{A}}^{\pi_{\boldsymbol{A}}, (M)}}$};

                \draw[{Hooks[right]}->, line width=0.5pt] (cdTL.east) -- node[above, font=\scriptsize] {$\widehat{E}_{A\to\boldsymbol{A}}\,\otimes\,\mathbb{I}_S$} (cdTR.west);

                \draw[->, line width=0.5pt] (cdTR.south) -- node[right, font=\scriptsize] {$\widehat{V}_{\boldsymbol{A}} \,=\, \widehat{F}_{\boldsymbol{A}}\widehat{R}_{\boldsymbol{A}}^\dagger$} (cdBR.north);

                \draw[->, line width=0.5pt] (cdTL.south east) -- node[fill=white, inner sep=2pt, font=\scriptsize] {$\widehat{V}_A$} (cdBR.north west);
                \end{tikzpicture}%
            }%
        }
        \caption{Under the jump map $\widehat{\mathcal{V}}_A$, the auxiliary mode $A_R$ becomes a collective mode $\big(\widehat{x}_{\pi_{\boldsymbol{A}}}, \widehat{p}_{\pi_{\boldsymbol{A}}}\big)$ across all canonical factors of $\mathcal{H}_{\mathrm{rel}|\boldsymbol{A}}$, fixed in $\ket{\overline{\psi}}$ by $\widehat{\pi}_{\boldsymbol{A}}$. The diagram summarises the construction of the single-particle perspective via embedding into an ideal two-particle frame $\boldsymbol{A}$.}
        \label{fig:non_ideal_panel_b}
    \end{subfigure}

    \caption{Non-canonicity of the single-particle relational chart and its Hilbert-space realisation via embedding into an ideal QRF.}
    \label{fig:non_ideal_intuition}
\end{figure}

\subsection{Realising the single-particle perspective} 

Having obtained the complete non-canonical chart of \cref{eq:rel_map_action_non_ideal}, we now return to the second difficulty discussed at the beginning of this section, namely how to construct a jump map realising the factorisation of \cref{eq:non-ideal-relational-algebra}, in which all $N-1$ relational pairs act on a common relational Hilbert space. The connection established in the previous subsection allows us to follow the intuition of ref.~\cite{EstebanBoundedQRF} and realise the perspective of the single particle $A$ within that of the ideal frame $\boldsymbol A$. Indeed, since the embedding of \cref{eq:isometry/embedding_galilei} identifies the Hilbert space of $A$ with a subspace of that of $\boldsymbol A$, we can simply apply the ideal jump of \cref{sec:Galilei-ideal-frame} to this subspace. We therefore define:
\begin{equation}
    \widehat{\mathcal{V}}_A \coloneq \widehat{V}_{\boldsymbol{A}} \big(\widehat{E}_{A\to\boldsymbol{A}}\otimes\mathbb{I}_S\big) \;,\;\;
    \widehat{\mathcal{V}}_A^{\,\dagger}\widehat{\mathcal{V}}_A
    =\mathbb{I}_{\mathrm{kin}}
    \;,\;\;
    \widehat{\mathcal{V}}_A\widehat{\mathcal{V}}_A^{\,\dagger}
    =\widehat{\pi}_{\boldsymbol{A}}= \widehat{V}_{\boldsymbol{A}}(\widehat{\pi}_{A_R}\otimes\mathbb{I}_S)\widehat{V}_{\boldsymbol{A}}^{\,\dagger}\;.
    \label{eq:jump_map_non_ideal_galilei}
\end{equation}
where $\widehat\pi_{A_R}$ is defined in \cref{eq:isometry-projector}. Since $\widehat{E}_{A\to\boldsymbol A}$ is an isometry and the ideal jump is unitary, $\widehat{\mathcal{V}}_A$ is itself an isometry and is therefore invertible on its image $\operatorname{Im}\widehat{\pi}_{\boldsymbol{A}}$. Recall that, in the kinematical description, $\widehat\pi_{A_R}$ of \cref{eq:isometry-projector} selects the single-particle frame by fixing the internal degree of freedom $A_R$ in the state $\ket{\overline\psi}_{A_R}^{(m_A)}$. The projector $\widehat\pi_{\boldsymbol A}$ implements the same restriction in the perspective of the ideal QRF $\boldsymbol A$. To understand the physical meaning of this restriction, let us then see what becomes of $A_R$ under the ideal jump (see \cref{app:single-particle-jump-projector}),
\begin{equation}
\widehat{V}_{\boldsymbol{A}}\vcentcolon
\begin{pmatrix}
    \widehat{x}_{A_R}\\
    \widehat{p}_{A_R}
\end{pmatrix}
\mapsto
\begin{pmatrix}
    \displaystyle
    \frac{m_S}{m_A}\widehat{x}_{S|\boldsymbol{A}}
    +\frac{M}{m_A}\widehat{x}_{CM|\boldsymbol{A}}\\[2mm]
    \widehat{p}_{CM|\boldsymbol{A}}
    -\widehat{p}_{S|\boldsymbol{A}}
\end{pmatrix}
\coloneqq
\begin{pmatrix}
    \widehat{x}_{\pi_{\boldsymbol{A}}}\\
    \widehat{p}_{\pi_{\boldsymbol{A}}}
\end{pmatrix}\;.
\label{eq:collective_mode_pi_A}
\end{equation}
where $S|\boldsymbol{A}$ denotes the centre-of-mass degree of freedom of the particles $i\neq A$ relative to $\boldsymbol{A}$, with $\widehat{x}_{S|\boldsymbol{A}}:=\frac{1}{m_S}\sum_{i\neq A}m_i\widehat{x}_{i|\boldsymbol{A}}$, $\widehat{p}_{S|\boldsymbol{A}}:=\sum_{i\neq A}\widehat{p}_{i|\boldsymbol{A}}$, $m_S:=\sum_{i\neq A}m_i$ and $M=m_A+m_S$. Thus, what was originally an internal degree of freedom of the frame becomes, in the perspective of $\boldsymbol A$, a collective mode involving all relational subsystems. Fixing this mode in the state $\ket{\overline\psi}$ ties these subsystems together, so that operations acting independently on the original canonical factors generally take the system outside $\operatorname{Im}\widehat\pi_{\boldsymbol A}$. The original tensor product structure of the ideal-frame perspective therefore does not carry over to the single-particle perspective, as illustrated in \cref{fig:non_ideal_panel_b}. 
Certain combinations of the canonical observables relative to $\boldsymbol A$ do, however, preserve this subspace. This is precisely the case for the positions and momenta relative to $A$ of \cref{eq:rel_map_action_non_ideal}. Indeed, before applying the ideal jump, these observables act only on $A_L\simeq A$ and the remaining particles, and therefore commute with both generators of $A_R$. Since the ideal jump preserves commutation relations, their images commute with both generators of the collective mode of \cref{eq:collective_mode_pi_A}, and hence with $\widehat\pi_{\boldsymbol A}$. Explicitly, as shown in \cref{app:single-particle-jump}, the action of the jump on the complete relational chart reads:
\begin{equation}
\widehat{\mathcal{V}}^{(m_A)}_A \vcentcolon
\begin{pmatrix}
    \big\{\widehat{x}_i-\widehat{x}_A^{\,(m_A)}\big\}_{i\neq A}\\[2mm]
    \big\{\widehat{p}_i-\frac{m_i}{m_A}\widehat{p}^{\,(m_A)}_A\big\}_{i\neq A}\\[2mm]
    \unphysical{\frac{1}{M}\sum_i m_i\widehat{x}_i}\\[2mm]
    \unphysical{\sum_i\widehat{p}_i}\\[1mm]
    \sum_i m_i
\end{pmatrix}
\mapsto
\begin{pmatrix}
    \displaystyle
    \left\{\widehat{x}_{i|\boldsymbol A}
    +\frac{m_S}{m_A}\widehat{x}_{S|\boldsymbol A}
    +\frac{M}{m_A}\widehat{x}_{CM|\boldsymbol A}^{(M)}
    \right\}_{i\neq A}\\[3mm]
    \displaystyle
    \left\{\widehat{p}_{i|\boldsymbol A}
    -\frac{m_i}{m_A}
    \left(\widehat{p}_{CM|\boldsymbol A}^{(M)}
    -\widehat{p}_{S|\boldsymbol A}\right)
    \right\}_{i\neq A}\\[3mm]
    \unphysical{\widehat{x}^{\,(M)}_{CM}}\\[2mm]
    \unphysical{\widehat{p}^{\,(M)}_T}\\[1mm]
    M
\end{pmatrix}
\cdot\widehat{\pi}_{\boldsymbol{A}}^{\,(M)}\;.
\label{eq:jump_map_action_chart_non_ideal}
\end{equation}
The non-canonical positions and momenta relative to $A$ are thus represented as linear combinations of canonical observables relative to $\boldsymbol A$. Intuitively, their form follows directly from the identification $A\simeq A_L$: using \cref{eq:ideal-frame-gal-2-particles}, we have $\widehat x_i-\widehat x_{A_L}=(\widehat x_i-\widehat x_{A_1})+\widehat x_{A_R}$ and $\widehat p_i-\frac{m_i}{m_A}\widehat p_{A_L}=(\widehat p_i-\frac{m_i}{m_{A_2}}\widehat p_{A_2})-\frac{m_i}{m_A}\widehat p_{A_R}$, where the terms in parentheses are precisely the canonical coordinates relative to the ideal frame $\boldsymbol{A}$. Under the ideal jump, these terms become $\widehat x_{i|\boldsymbol A}$ and $\widehat p_{i|\boldsymbol A}$, while the internal coordinates of the frame become the collective pair of \cref{eq:collective_mode_pi_A}, yielding precisely the first two rows of \cref{eq:jump_map_action_chart_non_ideal}.
Since the collective mode involves only relational observables, the projector acts trivially on the global centre of mass, so that $\widehat\pi_{\boldsymbol A}^{(M)}=\mathbb I_{CM}^{(M)}\otimes(\widehat\pi_{\boldsymbol A}^{(M)})_{\mathrm{rel}|\boldsymbol A}$\footnote{Eventually, the collective pair $(\widehat{x}_{\pi_{\boldsymbol{A}}},\widehat{p}_{\pi_{\boldsymbol{A}}})$ can be isolated on an independent tensor factor of $\mathcal H_{\mathrm{rel}|\boldsymbol A}^{(M)}$, as discussed in \cref{app:single-particle-jump}.}. The jump therefore realises the following factorisation (see \cref{app:single-particle-jump-ind-fact}),
\begin{equation}
    \mathcal{H}^{(M)}_{\mathrm{kin}} \simeq \mathcal{H}^{(M)}_{CM} \otimes \mathcal{H}_{\mathrm{rel}|\boldsymbol{A}}^{\pi_{\boldsymbol{A}},(M)} \;,\;\; \mathcal{H}_{\mathrm{rel}|\boldsymbol{A}}^{\pi_{\boldsymbol{A}},(M)} \coloneq \operatorname{Im}\! \big(\widehat{\pi}^{(M)}_{\boldsymbol{A}}\big)_{\mathrm{rel}|\boldsymbol{A}}\
   \simeq L^2\qty(\mathbb{R}^{N-1})\;.
\end{equation}
Fixing the collective mode leaves $N-1$ relational degrees of freedom, with all particle-relative algebras acting on the common relational Hilbert space $\mathcal H_{\mathrm{rel}|\boldsymbol A}^{\pi_{\boldsymbol A},(M)}$. In this way, the jump realises the perspective of a single particle within a subspace of the ideal-frame perspective. We can now see how the non-ideality of $A$ manifests itself in its perspective. In the kinematical description, the single particle lacks the internal degree of freedom $A_R$ of the ideal frame. In the relational description, this same restriction translates into the loss of independence of the original subsystems.

\subsection{Quantum reference frame transformations}

Having realised the perspective of a single particle $A$, we can repeat the same construction for any other reference particle $B$, associated with a covariant POVM with seed $\widehat\Gamma_B=\ketbra{\phi}{\phi}_B$. As for ideal QRFs, a QRFT from $A$ to $B$ is obtained by composing the corresponding jump maps of \cref{eq:jump_map_non_ideal_galilei},
\begin{equation}
    \widehat{S}_{A\to B} =\widehat{\mathcal V}_{B}\widehat{\mathcal V}_{A}^{\,\dagger}\;, \;\; \widehat{S}_{A\to B}\widehat{S}_{A\to B}^{\,\dagger} =\widehat{\pi}_{\boldsymbol{B}}\;, \;\; \widehat{S}_{A\to B}^{\,\dagger}\widehat{S}_{A\to B} =\widehat{\pi}_{\boldsymbol{A}}\;.
\end{equation}
Thus, in each total-mass sector, the QRFT acts trivially on the global centre of mass and defines a unitary transformation between the two projected relational Hilbert spaces,
\begin{equation}
    \widehat{S}^{\,(M)}_{A\to B}\vcentcolon \mathcal{H}_{\mathrm{rel}|\boldsymbol{A}}^{\pi_{\boldsymbol{A}},(M)} \longrightarrow \mathcal{H}_{\mathrm{rel}|\boldsymbol{B}}^{\pi_{\boldsymbol{B}},(M)}\;.
\end{equation}
In \cref{app:single-particle-QRFT}, we compute its action on the relational Weyl operators defining the perspective of $A$. For simplicity, we denote with $S$ all particles other than the reference particle in the corresponding perspective. The transformation of the relational chart of \cref{eq:jump_map_action_chart_non_ideal} reads
\begin{equation}
\widehat{S}^{\,(M)}_{A\to B} \vcentcolon
\begin{pmatrix}
\big\{\widehat{x}_{i|\boldsymbol{A}} +\frac{M-m_A}{m_A}\widehat{x}_{S|\boldsymbol{A}} +\frac{M}{m_A}\widehat{x}^{\,(M)}_{CM|\boldsymbol{A}}\big\}_{i\neq A,B}\\
\{\widehat{p}_{i|\boldsymbol{A}} -\frac{m_i}{m_A}\big( \widehat{p}^{\,(M)}_{CM|\boldsymbol{A}}-\widehat{p}_{S|\boldsymbol{A}} \big)\}_{i\neq A,B}\\
\widehat{x}_{B|\boldsymbol{A}} +\frac{M-m_A}{m_A}\widehat{x}_{S|\boldsymbol{A}} +\frac{M}{m_A}\widehat{x}^{\,(M)}_{CM|\boldsymbol{A}}\\
\widehat{p}_{B|\boldsymbol{A}} -\frac{m_B}{m_A}\big( \widehat{p}^{\,(M)}_{CM|\boldsymbol{A}}-\widehat{p}_{S|\boldsymbol{A}} \big)
\end{pmatrix}
\cdot\widehat{\pi}^{\,(M)}_{\boldsymbol{A}}
\;\longrightarrow\;
\begin{pmatrix}
\big\{\widehat{x}_{i|\boldsymbol{B}}-\widehat{x}_{A|\boldsymbol{B}}\big\}_{i\neq A,B}\\
\big\{\widehat{p}_{i|\boldsymbol B}-\frac{m_i}{m_A}\widehat{p}_{A|\boldsymbol B}\big\}_{i\neq A,B}\\[3pt]
-\widehat{x}_{A|\boldsymbol{B}} -\frac{M-m_B}{m_B}\widehat{x}_{S|\boldsymbol{B}} -\frac{M}{m_B}\widehat{x}^{\,(M)}_{CM|\boldsymbol{B}}\\
-\frac{m_B}{m_A}\widehat{p}_{A|\boldsymbol{B}} +\widehat{p}^{\,(M)}_{CM|\boldsymbol{B}}-\widehat{p}_{S|\boldsymbol{B}}
\end{pmatrix}
\cdot\widehat{\pi}^{\,(M)}_{\boldsymbol{B}}\;.
\label{eq:non-ideal-QRFT-charts}
\end{equation}
As in the ideal case, the QRFT is a passive change of coordinates, expressing the same relational observables in the perspective of $B$. For instance, the position of particle $i$ relative to $A\simeq A_L$ is simply given by the difference between the positions of $i$ and $A$ relative to $\boldsymbol B$, as described in the first row of \cref{eq:non-ideal-QRFT-charts}. Importantly, the loss of subsystem independence is fully compatible with the reversibility of the transformation between perspectives.

\subsection{Relativisation of measurements and frame-induced noise}\label{sec:bounded-frames-relative-effects}

We finally return to the role of the orientation POVM raised in \cref{eq:non-ideal-rel-map-Weyl}. While its choice does not affect the relational subsystem structure, the relativisation map retains its dependence on the POVM seed state in higher moments. For instance,
\begin{equation}
    \mathfrak{R}^{(m_A)}_A\big[\widehat{x}_i^{\,2}\big] = \big(\widehat{x}_i-\widehat{x}^{\,(m_A)}_A\big)^2 + \Delta_\psi^2\widehat{x}^{\,(m_A)}_A\;, \;\; \mathfrak{R}^{(m_A)}_A\big[\widehat{p}_i^{\,2}\big] = \big(\widehat{p}_i-\frac{m_i}{m_A}\widehat{p}^{\,(m_A)}_A\big)^2 + m_i^2\Delta_\psi^2\widehat{v}_A^{\,(m_A)}\;,
\end{equation}
where $\Delta_\psi^2\widehat{O} = \mel{\psi}{\widehat{O}^2}{\psi} - \mel{\psi}{\widehat{O}}{\psi}^2$. This might suggest that measurements of positions and momenta relative to a single particle are necessarily noisy. However, as we now show, these additional terms characterise a specific measurement prescription.
Consider, for instance, a measurement of the position of particle $i$ relative to $A$. Since $\hat{x}_{i|A} \coloneq \widehat{x}_{i}-\hat{x}_A$ is invariant under translations and Galilei boosts, it can in principle be measured sharply through its spectral PVM. A different prescription consists in starting from a sharp measurement of $\widehat{x}_i$ and applying the relativisation map directly to its measurement effects. In each mass sector, this gives
\begin{equation}
    \mathfrak{R}_A\big[\ketbra{x}{x}_i\big] =\int\dd{y}\, \mu_A^{\mathrm{x}}(y)\, \delta\big(\widehat{x}_{i|A}-(x-y)\big)\;, \;\; \mu_A^{\mathrm{x}}(y) = \frac{m_i}{2\pi\hbar} \int\dd{b}\, e^{i m_i b y/\hbar} \chi_{\psi,A}^{(m_A)}(0,-m_i b/m_A)\;,
    \label{eq:char_funct_rel_pos}
\end{equation}
where $\mu_A^{\mathrm{x}}$ is a probability density determined by the POVM seed through its characteristic function. Thus, this prescription gives a smeared measurement of relative position, although its sharp spectral PVM $\delta\big(\widehat{x}_{i|A}-x\big)$ belongs to the same relational algebra. Notice that this noise is independent of the quantum state $\widehat{\rho}$. For finite second moments, \cref{eq:char_funct_rel_pos} gives
\begin{equation}
    \operatorname{Var}_{\widehat{\rho}} \big(\mathfrak{R}_A\big[\ketbra{x}{x}_i\big]\big) = \operatorname{Var}_{\widehat{\rho}}(\widehat{x}_{i|A}) +\operatorname{Var}(\mu_A^{\mathrm{x}})\;,
\end{equation}
where the variance of the noise distribution $\operatorname{Var}(\mu_A^{\mathrm{x}})=\Delta_\psi^2\widehat{x}_A^{\,(m_A)}$ is precisely the additional term appearing in the second moment above. This measurement admits a simple physical implementation~\cite{Bartlett2009BoundedQRF}. An external agent can first measure the orientation of the frame through $\widehat{\Gamma}_A$ and then use the outcome to re-orient the measurement apparatus. In the case of \cref{eq:char_funct_rel_pos}, only the position outcome is needed, while the velocity outcome is discarded. Discarding the latter, however, does not remove the noise associated with the joint measurement of position and velocity. 
More generally, given a measurement on particle $i$ described by a POVM $\widehat{\Gamma}_i$, the above prescription consists in constructing the relative measurement by applying $\mathfrak{R}_A$ to its effects. For a non-ideal frame, relativising the spectral PVM of an observable $\widehat{O}_i$ generally differs from taking the spectral PVM of the corresponding relational observable $\mathfrak{R}_A\big[\widehat{O}_i\big]$. The two measurements have the same first-moment operator, whenever it exists, but need not have the same outcome statistics~\cite{bornprobabilities}. While the operational approach to QRFs~\cite{Carette2025OperationalQRFT} takes the relativisation of measurement effects as fundamental, an algebraic approach, such as that of refs. ~\cite{CastroRuizOreshkov2025,EstebanBoundedQRF}\footnote{The distinction between the image of the relativisation channel and its generated algebra is discussed in ref.~\cite{EstebanBoundedQRF}.} focuses on the algebras generated by the relativised observables. Similarly, in our operational interpretation (see \cref{sec:operational_meaning}), the available elementary instruments single out the directly measurable observables and thereby the preferred subsystem structure, while the resolution of their measurements remains a distinct operational assumption. Thus, the loss of subsystem independence is a feature of the single-particle perspective itself, whereas the additional measurement noise depends on the chosen measurement prescription.

\section{Composition of subsystems in the perspective of a single particle}\label{sec:compositionality}

In the previous section, we have presented the mathematical construction that provides the perspective of a single particle in terms of a non-canonical relational chart in phase space, together with the associated Hilbert space decomposition, which are both expressions of the loss of subsystem independence. This is the main feature of the single particle perspective, whose operational meaning has been discussed in \cref{sec:operational_meaning}. A natural question then arises: how can we compose subsystems or restrict the description to only some of them? For independent subsystems, these tasks are performed with tensor products and partial traces, respectively, but, in the single particle perspective, relational subsystems do not define independent tensor factors. This difficulty also underlies the so-called ``paradox of the third particle''~\cite{Angelo2011}, where tracing out the factor associated with the relative position of an uncorrelated third particle leads to an apparent loss of coherence between the first two particles. This paradox also raises the broader question of how to formulate compositionality consistently across different QRF perspectives, given that the subsystem structure itself depends on the choice of QRF \cite{SahdoCastroRuiz2026,ValenteEtAl2026,PalumboApadula2026,BruknerCastroRuizKrumm2026,Hausmann:2026hmc,Krumm:2020fws}.
Here, we focus on a more specific question that already arises within a fixed QRF perspective, namely how to restrict the description to a collection of relational subsystems when these do not define independent tensor factors. This can be achieved by adopting an algebraic approach to subsystems, where composing them means considering the algebra they jointly generate\footnote{At the level of states, this requires choosing a compatible extension to the enlarged algebra, which is in general not unique~\cite{Murphy1990,FlorigSummers1997}.}, while reducing the description means restricting the state to the retained algebra~\cite{Balachandran2013Algebraic}. Two states thus define the same reduced state if and only if they agree on the expectation values of all observables in the retained algebra. As we show below, in our setup this restriction can be represented by a partial trace after a suitable canonical change of coordinates. For simplicity, we work in the kinematical description since the unitary changes of perspective discussed in~\cref{sec:bounded-frames} preserve this algebraic construction. Moreover, we work in a fixed mass sector and suppress the mass labels.

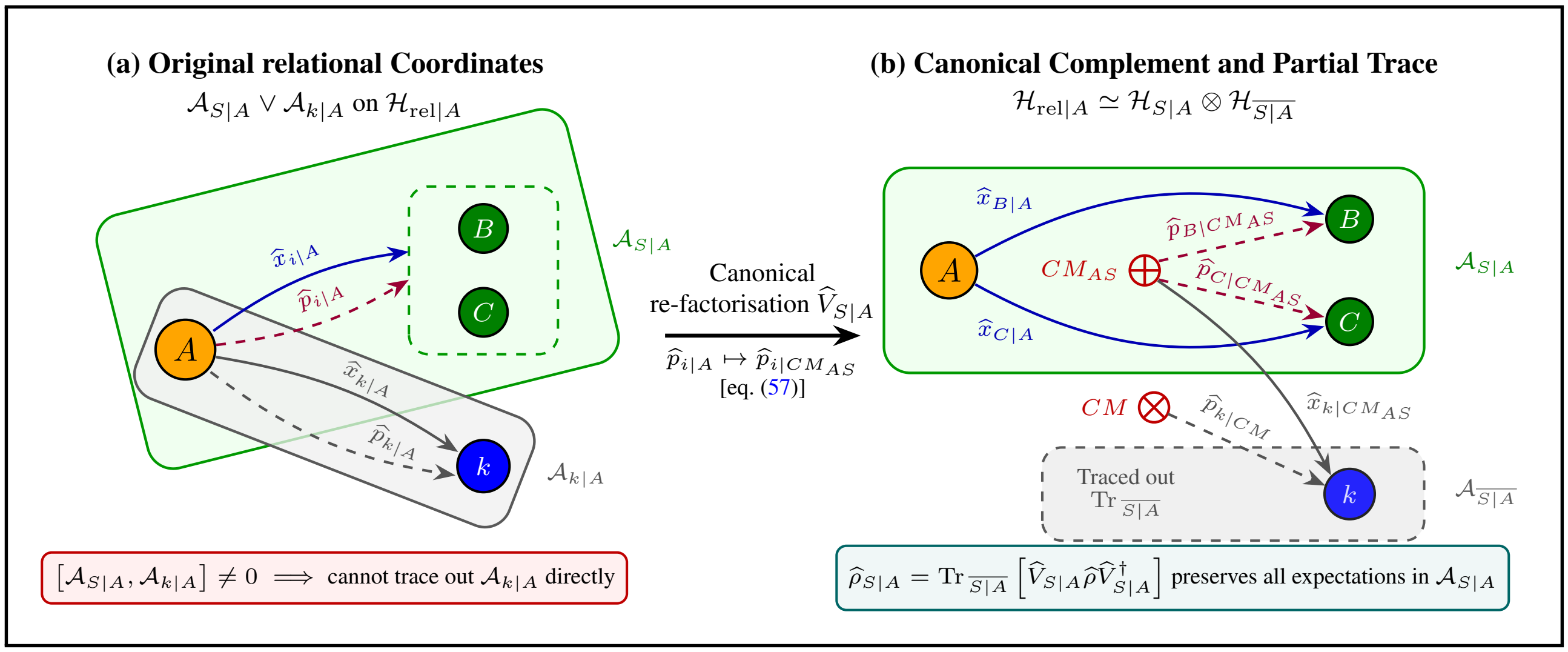
\begin{figure}[t]
    \centering
    \tikzset{every picture/.style={line width=0.75pt}}
    \setlength{\fboxsep}{10pt}
    \setlength{\fboxrule}{1pt}

    \resizebox{0.95\textwidth}{!}{%
        \fbox{%
            \begin{tikzpicture}[>=Stealth, scale=1]
            \node[font=\small\bfseries] at (2.4, 4.65) {(a) Original relational Coordinates};
            \node[font=\footnotesize] at (2.4, 4.20) {$\mathcal{A}_{S|A} \vee \mathcal{A}_{k|A}$ on $\mathcal{H}_{\mathrm{rel}|A}$};

            \draw[thick, rounded corners=8pt, fill=green!6, draw=green!60!black, rotate around={14:(2.75,2.25)}] 
                (0.15, 0.85) rectangle (5.35, 3.65);
            \draw[thick, rounded corners=8pt, fill=gray!12, fill opacity=0.75, draw=gray!70!black, rotate around={-21.3:(2.5,0.975)}] 
                (0.35, 0.35) rectangle (4.65, 1.6);

            \draw[dashed, rounded corners=6pt, fill=green!6, draw=green!60!black] (3.3, 1.55) rectangle (4.9, 3.35);
            \node[right, font=\scriptsize, text=green!50!black] at (5.35, 2.75) {$\mathcal{A}_{S|A}$};
            \filldraw[fill={rgb,255:red,0;green,128;blue,0}, draw=black] (4.1, 2.9) circle (0.26) node[text=white, font=\footnotesize] {\textbf{$B$}};
            \filldraw[fill={rgb,255:red,0;green,128;blue,0}, draw=black] (4.1, 2.0) circle (0.26) node[text=white, font=\footnotesize] {\textbf{$C$}};

            \filldraw[fill={rgb,255:red,255;green,165;blue,0}, draw=black] (0.9, 1.6) circle (0.32) node {\textbf{$A$}};

            \filldraw[fill={rgb,255:red,0;green,0;blue,255}, draw=black] (4.1, 0.35) circle (0.28) node[text=white, font=\footnotesize] {\textbf{$k$}};
            \node[right, font=\scriptsize, text=gray!65!black] at (4.65, 0.25) {$\mathcal{A}_{k|A}$};

            \draw[->, thick, blue!70!black] (1.20, 1.80) to[bend left=14] node[above, sloped, font=\scriptsize] {$\widehat{x}_{i|A}$} (3.3, 2.65);
            \draw[->, thick, dashed, purple!80!black] (1.23, 1.65) to[bend right=12] node[above, sloped, pos=0.58, font=\scriptsize] {$\widehat{p}_{i|A}$} (3.3, 2.35);

            \draw[->, thick, gray!65!black] (1.23, 1.52) to[bend left=12] node[above, sloped, pos=0.58, yshift=-0.07cm, font=\scriptsize] {$\widehat{x}_{k|A}$} (3.83, 0.50);
            \draw[->, thick, dashed, gray!65!black] (1.17, 1.36) to[bend right=14] node[above, sloped, xshift=0.7cm, font=\scriptsize] {$\widehat{p}_{k|A}$} (3.80, 0.25);

            \node[draw=red!75!black, fill=red!6, rounded corners=3pt, font=\scriptsize, inner sep=3.5pt] at (2.5, -0.85) {
                $\comm{\mathcal{A}_{S|A}}{\mathcal{A}_{k|A}} \neq 0 \implies$ cannot trace out $\mathcal{A}_{k|A}$ directly
            };

            \draw[->, very thick] (6.05, 1.75) -- node[above, font=\footnotesize, align=center] {Canonical\\[0pt]re-factorisation $\widehat{V}_{S|A}$} node[below, font=\scriptsize, align=center] {$\widehat{p}_{i|A} \mapsto \widehat{p}_{i|CM_{AS}}$\\[1pt][\cref{eq:retained-canonical-momenta}]} (8.15, 1.75);

            \node[font=\small\bfseries] at (11.3, 4.65) {(b) Canonical Complement and Partial Trace};
            \node[font=\footnotesize] at (11.3, 4.20) {$\mathcal{H}_{\mathrm{rel}|A} \simeq \mathcal{H}_{S|A} \otimes \mathcal{H}_{\overline{S|A}}$};

            \draw[thick, rounded corners=8pt, fill=green!6, draw=green!60!black] (8.4, 1.35) rectangle (14.2, 3.55);
            \node[anchor=south west, font=\scriptsize, text=green!50!black] at (14.4, 2.25) {$\mathcal{A}_{S|A}$};

            \filldraw[fill={rgb,255:red,255;green,165;blue,0}, draw=black] (9.1, 2.45) circle (0.30) node {\textbf{$A$}};

            \coordinate (CMAS) at (11.2, 2.45);
            \draw[thick, red!75!black] (CMAS) circle (0.16);
            \draw[thick, red!75!black] ($(CMAS)+(-0.16,0)$) -- ($(CMAS)+(0.16,0)$);
            \draw[thick, red!75!black] ($(CMAS)+(0,-0.16)$) -- ($(CMAS)+(0,0.16)$);
            \node[left=4pt of CMAS, font=\scriptsize, text=red!75!black] {$CM_{AS}$};

            \filldraw[fill={rgb,255:red,0;green,128;blue,0}, draw=black] (13.4, 3.00) circle (0.25) node[text=white, font=\footnotesize] {\textbf{$B$}};
            \filldraw[fill={rgb,255:red,0;green,128;blue,0}, draw=black] (13.4, 1.90) circle (0.25) node[text=white, font=\footnotesize] {\textbf{$C$}};

            \draw[->, thick, blue!70!black] (9.38, 2.60) to[bend left=22] node[yshift=-0.3cm, xshift=-1.5cm, above, font=\scriptsize] {$\widehat{x}_{B|A}$} (13.13, 3.05);
            \draw[->, thick, blue!70!black] (9.38, 2.30) to[bend right=22] node[yshift=0.35cm, xshift=-1.2cm, below, pos=0.42, font=\scriptsize] {$\widehat{x}_{C|A}$} (13.13, 1.85);

            \draw[->, thick, dashed, purple!80!black] (11.35, 2.55) -- node[xshift=-0.3cm, above, sloped, pos=0.58, font=\scriptsize] {$\widehat{p}_{B|CM_{AS}}$} (13.13, 2.95);
            \draw[->, thick, dashed, purple!80!black] (11.35, 2.35) -- node[above, sloped, pos=0.58, yshift=-0.08cm, xshift=-0.08cm, font=\scriptsize] {$\widehat{p}_{C|CM_{AS}}$} (13.13, 1.95);

            \draw[dashed, rounded corners=6pt, fill=gray!12, draw=gray!70!black] (10.1, -0.45) rectangle (14.2, 0.55);
            \filldraw[fill={rgb,255:red,0;green,0;blue,255}, draw=black, opacity=0.85] (13.4, 0.05) circle (0.27) node[text=white, font=\footnotesize] {\textbf{$k$}};
            \node[font=\scriptsize, text=gray!60!black, align=center] at (11.0, 0.05) {Traced out\\[-1pt]$\Tr_{\,\overline{S|A}}$};
            \node[anchor=west, font=\scriptsize, text=gray!70!black] at (14.4, 0.05) {$\mathcal{A}_{\overline{S|A}}$};

            \coordinate (CM) at (11.3, 0.98);
            \draw[thick, red!75!black] (CM) circle (0.16);
            \draw[thick, red!75!black] ($(CM)+(45:0.16)$) -- ($(CM)+(225:0.16)$);
            \draw[thick, red!75!black] ($(CM)+(135:0.16)$) -- ($(CM)+(315:0.16)$);
            \node[left=4pt of CM, font=\scriptsize, text=red!75!black] {$CM$};

            \draw[->, thick, gray!65!black] (11.34, 2.34) to[bend left=14] node[above, yshift=-0.7cm, xshift=1.1cm, font=\scriptsize] {$\widehat{x}_{k|CM_{AS}}$} (13.20, 0.25);
            \draw[->, thick, dashed, gray!65!black] (11.45, 0.91) -- node[above, sloped, pos=0.38, font=\scriptsize] {$\widehat{p}_{k|CM}$} (13.14, 0.14);

            \node[draw=teal!80!black, fill=teal!6, rounded corners=3pt, font=\scriptsize, inner sep=3.5pt] at (11.5, -0.85) {
                $\widehat{\rho}_{S|A} = \Tr_{\,\overline{S|A}}\Big[\widehat{V}_{S|A}\widehat{\rho}\widehat{V}_{S|A}^\dagger\Big]$ preserves all expectations in $\mathcal{A}_{S|A}$
            };
            \end{tikzpicture}%
        }%
    }
    \caption{Subsystem reduction within the single-particle perspective $\mathcal{H}_{\mathrm{rel}|A}$. (a) Since $\mathcal{A}_{S|A}$ and $\mathcal{A}_{k|A}$ share the reference particle $A$, they do not commute. (b) Redefining the momenta of $S$ relative to the partial centre of mass $CM_{AS}$ leaves the subalgebra $\mathcal{A}_{S|A}$ unchanged while identifying its commuting canonical complement $\mathcal{H}_{\,\overline{S|A}}$, which describes the position of particle $k$ relative to $CM_{AS}$ and its momentum relative to the total centre of mass $CM$, and can be traced out via \cref{eq:retained-relational-state}.}
    \label{fig:subsystem_reduction}
\end{figure}

For independent subsystems in a given canonical tensor product decomposition, the factor corresponding to a relative subsystem, \emph{e.g.} $\mathcal{A}_{k|A}$, can be traced out . This preserves all observables of the form $\widehat{O}_{S|A}\otimes\mathbb{I}_{k|A}$ acting on the remaining factors $S \neq k$. For a single-particle frame, instead, the relational algebras $\mathcal{A}_{i|A}=\langle(\widehat{x}_{i|A},\widehat{p}_{i|A})\rangle$,  $i\neq A$ defined by relative positions and momenta $(\widehat{x}_{i|A} \coloneq \widehat{x}_i-\widehat{x}_A, \widehat{p}_{i|A} \coloneq \widehat{p}_i-\frac{m_i}{m_A}\widehat{p}_A)\;$ are not mutually commuting and therefore do not define independent tensor factors. However, we can reduce the description by restricting the state to a given subalgebra ~\cite{Balachandran2013Algebraic}. Let $S$ denote all particles except $A$ and $k$, and define
\begin{equation}
    \mathcal{A}_{S|A} = \bigvee_{i\in S}\mathcal{A}_{i|A} = \left\langle\{(\widehat{x}_{i|A},\widehat{p}_{i|A})\}_{i\in S}\right\rangle\;.
    \label{eq:retained-relative-algebra}
\end{equation}
As we have discussed in~\cref{sec:operational_meaning}, this algebra can be equivalently generated by canonical coordinates, on which we can represent the restriction explicitly. Denoting $m_S = \sum_{i\neq k,A} m_i$ and $\widehat{p}_S = \sum_{i\neq k,A} \widehat{p}_i$ we define
\begin{equation}
    \widehat{p}_{i|CM_{AS}}
    =
    \widehat{p}_i-\frac{m_i}{m_{A}+ m_S}\big(\widehat{p}_{A} + \widehat{p}_{S}\big)
    =
    \widehat{p}_{i|A}
    -
    \frac{m_i}{m_{A}+m_S}
    \sum_{j\in S}\widehat{p}_{j|A}\;,
    \quad i\in S\;,
    \label{eq:retained-canonical-momenta}
\end{equation}
such that $\comm{\widehat{x}_{i|A}}{\widehat{p}_{j|CM_{AS}}}=i\hbar\delta_{ij}$. Since this linear transformation is invertible, the two sets of coordinates generate the same algebra, $\mathcal{A}_{S|A}=\langle\{(\widehat{x}_{i|A},\widehat{p}_{i|CM_{AS}})\}_{i\in S}\rangle$, but this allows us to easily identify a commuting canonical complement $\mathcal{A}_{\overline{S|A}}$ generated by the pair
\begin{equation}
    \widehat{x}_{\,\overline{S|A}}=\widehat{x}_{k}-\sum_{i\neq k}\frac{m_i}{m_A+m_S}\widehat{x}_{i} =\widehat{x}_{k|A}-\sum_{i\in S}\frac{m_i}{m_A+m_S}\widehat{x}_{i|A} \;,\;\; \widehat{p}_{\,\overline{S|A}}=\widehat{p}_k-\frac{m_k}{M}\widehat{p}_{CM}=\widehat{p}_{k|A}-\frac{m_k}{M}\sum_{j \neq A}\widehat{p}_{j|A}\;,
\end{equation}
Notice that, unlike the original relational subsystem $k|A$, this subsystem describes the position of $k$ relative to the centre of mass of $A\cup S$ and its momentum relative to the total centre of mass. Together, $\mathcal{A}_{S|A}$ and $\mathcal{A}_{\overline{S|A}}$ induce the factorisation
\begin{equation}
    \mathcal{H}_{\mathrm{rel}|A} \simeq \mathcal{H}_{S|A}\otimes\mathcal{H}_{\,\overline{S|A}}\;, \;\; \mathcal{A}_{S|A} \simeq \mathcal{B}(\mathcal{H}_{S|A}) \otimes\mathbb{I}_{\,\overline{S|A}}\;.
    \label{eq:retained-algebra-factorisation}
\end{equation}
The mutually non-commuting algebras $\mathcal{A}_{i|A}$, $i\in S$, now act only on $\mathcal{H}_{S|A}$, allowing us to implement the restriction through a partial trace on the complementary factor. Denoting by $\widehat{V}_{S|A}$ \footnote{This map is analogous to the jump maps introduced in \cref{sec:ideal_QRF_galilei} and \cref{sec:bounded-frames}. For our purposes, its explicit form is not needed, and its existence follows from the canonical structure of the new coordinates.} the unitary map implementing the isomorphism of \cref{eq:retained-algebra-factorisation}, the restriction of a state $\widehat{\rho}$ on $\mathcal{H}_{S|A}$ is represented by
\begin{equation}
    \widehat{\rho}_{S|A} = \Tr_{\,\overline{S|A}} \qty[ \widehat{V}_{S|A}\, \widehat{\rho}\,(\widehat{V}_{S|A})^\dagger ]\;.
    \label{eq:retained-relational-state}
\end{equation}
This procedure is illustrated in \cref{fig:subsystem_reduction}. 

The prescription outlined above provides a constructive resolution of the third-particle paradox in its original formulation~\cite{Angelo2011}. Consider particles $A,B$ in a superposition of the configurations $(-a,b)$ and $(a,-b)$, with relative phase $\phi$ and $m_Aa=m_Bb$ so that their centre of mass is at the origin in both configurations. Writing $L=a+b$ gives $a=\frac{m_B}{m_A+m_B}L$. Consider now an uncorrelated particle $C$ localised at $c$. Since the centre of mass is the same in both branches, the kinematical state factorises into a centre of mass and a relational state:
\begin{equation}
   \ket{\Psi}=  \frac{\ket{-a,b}_{AB}+e^{i\phi}\ket{a,-b}_{AB}}{\sqrt{2}} \otimes\ket{c}_C\; \simeq  \ket{\psi_{CM}} \otimes  \frac{\ket{L,c+a}+e^{i\phi}\ket{-L,c-a}}{\sqrt{2}}\;.
    \label{eq:third-particle-state}
\end{equation}
The ``paradox'' arises if one traces over the tensor factor associated with the canonical pair $(\widehat{x}_{C|A}, \widehat{p}_{C|CM})$, as this would erase the relative phase even though adding the uncorrelated particle $C$ cannot change the available measurements on $A,B$. The apparent loss of coherence arises because this partial trace does not retain the full algebra $\mathcal{A}_{B|A} = \langle \widehat{x}_{B|A}, \widehat{p}_{B|CM_{AB}} \rangle$. Indeed, its momentum satisfies $\comm{\widehat{x}_{C|A}}{\widehat{p}_{B|CM_{AB}}} =i\hbar m_B/M_{AB}$ and therefore acts non-trivially on the discarded tensor factor. As described above, we can take a restriction to the subalgebra $\mathcal{A}_{B|A}$ after having identified its commuting complement $\mathcal{A}_{\overline{B|A}}$, which is generated by the pair  
\begin{equation}
  \widehat{x}_{{\,\overline{B|A}}} = \widehat{x}_{C|A} - \frac{m_B}{m_A + m_B}\widehat{x}_{B|A}\;, \;\;  \widehat{p}_{{\,\overline{B|A}}} = \widehat{p}_{C|A} - \frac{m_C}{M}(\widehat{p}_{B|A}+\widehat{p}_{C|A})\;,
\end{equation}
where $M_{AB}\coloneq m_A+m_B$. Since $a=m_BL/M_{AB}$ we have $ \widehat{x}_{{\,\overline{B|A}}} \,\ket{\Psi}=c\,\ket{\Psi}$ in both branches. Denoting with $\ketbra{\Psi_{\mathrm{rel}}}{\Psi_{\mathrm{rel}}} = \Tr_{CM} \big[ \ketbra{\Psi}{\Psi}\big]$ the physical state and with $\widehat{V}_{B|A}$ the unitary implementing the isomorphism $ \mathcal{H}_{\mathrm{rel}|A}  \simeq \mathcal{H}_{B|A}\otimes\mathcal{H}_{\,\overline{B|A}}\;$, we have 
\begin{equation}
    \begin{gathered}
        \widehat{V}_{B|A}\ket{\Psi_{\mathrm{rel}}} \simeq \ket{\psi_\phi}_{B|A} \otimes \ket{c}_{\overline{B|A}}\;,\;\; \ket{\psi_\phi}_{B|A} = \frac{\ket{L}_{B|A}+e^{i\phi}\ket{-L}_{B|A}}{\sqrt{2}}\;,\\ \widehat{\rho}_{B|A} = \Tr_{\,\overline{B|A}} \qty[ \widehat{V}_{B|A} \ketbra{\Psi_{\mathrm{rel}}}{\Psi_{\mathrm{rel}}} \widehat{V}_{B|A}^{\,\dagger} ] \simeq
    \ketbra{\psi_\phi}{\psi_\phi}_{B|A}\;.
    \end{gathered}
\end{equation}
Thus, the relative phase remains accessible through relative-momentum measurements on $A$ and $B$, exactly as before the introduction of $C$.

\section{Discussion}

A single quantum particle is perhaps the simplest physical system that can be used as a reference frame, yet doing so for Galilean symmetry raises several conceptual and technical challenges. We have here addressed and resolved some crucial ones, such as constructing the explicit map that defines the perspective of a Galilean quantum reference frame associated to a single particle, and clarifying the physical meaning of the loss of an independent subsystem structure . 

We used relational charts in phase space to define the coordinates relative to a single finite-mass quantum particle in a simple model of $N$ particles in one spatial dimension. In the case of ideal quantum reference frames, we see that the relativisation map is always unitary, thus leading to canonical charts. By contrast, in the non-ideal case, the loss of unitarity in the relativisation map leads to non-canonical charts in the perspective of the single particle. In particular, the relational positions and momenta of different particles have non-vanishing commutation relations. This prevents us from having a standard tensor product structure of the physical Hilbert space in which individual relational sub-algebras act on independent factors.

At a purely algebraic level, this loss of subsystem independence can appear puzzling, even avoidable, since linear combinations of the same relational observables readily reconstruct canonical decompositions within $\mathcal{A}_{\mathrm{phys}}$. The central message of this work is that, in particular for non-ideal frames, the subsystem structure defining \emph{the subsystem structure defining a quantum reference frame perspective must be grounded in the available operational resources}. As we showed in \cref{sec:general_construction}, the available elementary instruments single out the directly measurable relational observables, thereby giving physical meaning to non-canonicity. When measurement probes are individually coupled to particles relative to a shared reference $A$, the recoil of $A$ couples the relational subsystems through an unavoidable measurement back-reaction. Individual outcomes can still be combined through classical post-processing to reproduce the statistics of a canonical observable, such as a coordinate relative to the global centre of mass, but doing so cannot undo the disturbance on the remaining particles, which affects subsequent measurements. The absence of independent subsystems is therefore not a poor choice of phase-space coordinates, nor a mathematical pathology: it is the operational signature of non-ideality. This operational viewpoint differs from that recently proposed in ref.~\cite{Ludescher2026QRF}, where covariant instruments describing measurements of the QRF's orientation are used to reconstruct and generalise the perspective-neutral framework. Here, the elementary instruments describe measurements of observables relative to the QRF and thereby determine the subsystem structure defining its perspective.

Viewing QRF perspectives through complete relational charts in phase space also allowed us to clarify some concepts underlying the formalism of weak symmetry reduction, unifying ideal and non-ideal constructions within a single language. In the ideal regime (\cref{sec:ideal_QRF_galilei}), this phase-space perspective sheds light on three subtle structural features of Galilean QRFs. First, it clarifies the exact role of the \emph{central extension} of the Galilei group. Since distinct masses carry inequivalent projective representations of the Galilei group, isolating the unphysical centre of mass d.o.f. with a unitary map requires mapping the frame's mass $m_A$ to the total mass $M$, a shift implemented by the central parameter conjugate to the mass charge. Second, for the two-particle ideal frame $\boldsymbol{A}=(A_1,A_2)$ of ref.~\cite{CastroRuizOreshkov2025}, the relational chart clarifies why the \emph{extra-particle} d.o.f. is indispensable for the invertibility of canonical quantum reference frame transformations, playing a role directly analogous to that of the total charge for Abelian symmetries~\cite{CastroRuizGalleyLoveridge2025InterpretingQRF}. Third, applying subgroup relativisation sequentially to a single particle and the global centre of mass recovers the perspectival QRFTs of ref.~\cite{Giacomini2019QRF} entirely within weak symmetry reduction. Since conjugate relational variables satisfy $\sum_i \widehat{\pi}_{i|CM}=0$ identically, the total charge drops out of the transformation without imposing any strong vanishing-charge constraint, explicitly showing that the perspectival and perspective-neutral frameworks are physically inequivalent, contrary to what has previously been argued.

Applying this phase-space picture in the non-ideal case (\cref{sec:bounded-frames}) we defined, by means of a Stinespring dilation, the single-particle frame $A$ as the centre of mass $A_L$ of a two-particle frame whose relative d.o.f. $A_R$ is not accessible. This internal d.o.f. is frozen in a state fixed by the orientation POVM seed of the non-ideal frame, and under the isometric jump $\widehat{\mathcal{V}}_A$, this frozen internal mode is transformed into a collective mode $(\widehat{x}_{\pi_{\boldsymbol{A}}},\widehat{p}_{\pi_{\boldsymbol{A}}})$ spanning all canonical factors of the dilated space. The jump thus allows us to define unitary, invertible QRFTs between single-particle perspectives, while the canonical tensor factors of the dilated space never survive as independent subsystems of $A$'s perspective because the projector $\widehat{\pi}_{\boldsymbol{A}}$ ties them together. We then showed that this physically-motivated construction is equivalent to the embedding introduced in ref.~\cite{EstebanBoundedQRF}, here realised explicitly for a non-Abelian group. Moreover, the single-particle frame also sharpens the distinction between the generated relational algebra and the image of the relativisation channel (\cref{sec:bounded-frames-relative-effects}), showing that frame-induced measurement smearing stems from a specific relativised measurement prescription rather than from adopting $A$'s perspective per se.

We finally went back to the loss of subsystem independence, which implies that the standard toolkit of tensor products and partial traces can no longer be applied to restrict to or add subsystems. In \cref{sec:compositionality}, we showed that an algebraic approach to compositionality handles this seamlessly: composing relational subsystems means forming the algebra they jointly generate, while discarding degrees of freedom means restricting the state to the retained subalgebra $\mathcal{A}_{S|A}$~\cite{Balachandran2013Algebraic}. By re-expressing $\mathcal{A}_{S|A}$ in terms of canonical generators adapted to the partial centre of mass $CM_{AS}$, we identified its exact commutant $\mathcal{A}_{\,\overline{S|A}}$, describing the discarded particle's position relative to $CM_{AS}$ and its momentum relative to the global centre of mass, allowing state restriction to be implemented as a bona fide partial trace while keeping the retained non-commuting relational algebras inside $\mathcal{H}_{S|A}$. In addition to providing a constructive rule for subsystem reduction, this also yields a natural resolution of the original formulation of the paradox of the third particle~\cite{Angelo2011}: the apparent loss of coherence between $A$ and $B$ arises solely from tracing over the non-commuting algebra $\mathcal{A}_{C|A}$ instead of the commuting complement $\mathcal{A}_{\,\overline{B|A}}$. Tracing out the latter leaves all relational observables and relative phases of the $A$-$B$ pair intact, just as physical intuition demands.

Some interesting avenues remain open for future investigation. First, our construction suggests a possible route towards the explicit characterisation of non-ideal QRF perspectives for other non-Abelian groups. In particular, it would be interesting to investigate whether the physical system associated with the internal degrees of freedom of an ideal frame, \emph{i.e.} the multiplicity spaces, can be identified in other settings, and how restricting access to them affects the independence of the resulting relational subsystems.

Second, our analysis has been purely kinematical: we established what the perspective of a single particle is, how to construct it, and what it means operationally at a fixed time. Extending this framework to \emph{dynamics} is a natural next step. The non-ideal relativisation map is not unitary, hence the relativisation of a unitary time-evolution to a non-ideal frame may result in open quantum systems dynamics. This would connect the discussion on non-ideal frames to recent work on decoherence in ideal quantum reference frames \cite{Luppi:2026qyv}, and suggest extensions of those results to non-ideal frames. Understanding how Galilean-covariant interactions generate time evolution within the projected relational subspace, how measurement back-reaction and frame recoil accumulate dynamically across sequential measurements, and how dynamical quantum reference frame transformations behave when the reference particle itself evolves, or simultaneously acts as a finite-resource quantum clock, will be essential for bringing non-ideal quantum reference frames closer to concrete physical implementations. Similarly, combining our algebraic state-restriction prescription with non-ideal quantum reference frame transformations opens the door to analysing compositionality across different non-ideal perspectives, extending recent progress in the ideal setting~\cite{SahdoCastroRuiz2026}.

Finally, the structural hallmark of the single-particle perspective, the loss of mutually commuting subsystem algebras and of an independent tensor product structure, resonates intriguingly with the loss of subsystem independence in some quantum group models that require a braided tensor product with non-trivial cross-commutators between different physical systems to guarantee covariance \cite{Fabiano:2023xke, Mercati:2023apu, DEsposito:2026ytu}. This connection is also suggested independently by recent progress on the side of non-ideal quantum reference frames~ \cite{bornprobabilities}. Exploring whether the recoil-induced non-commutativity of non-ideal QRFs and the braided subsystem structures of quantum groups are merely formal analogues or share a deeper physical and operational connection is an interesting direction for future work investigating the possible connections between quantum reference frames and quantum groups \cite{Ballesteros:2025ypr}.

Overall, these results suggest that the operational notion of instruments is more fundamental than the algebra. We speculate that improving our understanding of the role of instruments, and more generally the measurement process, in concrete settings such as the one studied in this work may shed new light onto situations in which a local tensor product structure cannot be assumed, such as those at the interface between quantum theory and gravity.

\subsection*{Note added}
While completing this work, we became aware of independent work \cite{Spalvieri2026} which addresses questions that partly overlap with those studied here. This work, which appeared on the arXiv on the same day, presents a unified algebraic framework that reproduces the existing approaches to ideal quantum reference frames for the translation and Galilei groups, and discusses how internal agents can operationally infer which of them applies by comparing their observations.

\acknowledgments{This work was carried out with the support of the Italian Ministry of University and Research (MUR) under the Funding for Research Projects (FIS 2), pursuant to Ministerial Decree No. 23314 of 11/12/2024 (Project Q-GraSp, FIS-2023-02629). This work was made possible through the support of the WOST, WithOut SpaceTime project (https://withoutspacetime.org), led by the Center for Spacetime and the Quantum (CSTQ), and supported by Grant ID\#~63683 from the John Templeton Foundation (JTF). The opinions expressed in this work are those of the author(s) and do not necessarily reflect the views of the John Templeton Foundation or those of the Center for Spacetime and the Quantum. F.G. also acknowledges support from the Swiss National Science Foundation via the Ambizione Grant PZ00P2-208885. This work contributes to the European Union COST Actions CA23130 \textit{Bridging high and low energies in search of quantum gravity} and CA23115 \textit{Relativistic Quantum Information}. GPT-Astra has been used to double check some of the proofs and edit some of the figures.

\bibliography{bibliography}

\newpage

\appendix

\section{Subsystem algebras generated by Gaussian measurements}
\label[appendix]{app:gaussian-measurements}

Here we show that the Gaussian L\"uders measurements considered in \cref{sec:back_reaction} generate the same subsystem algebras as sharp measurements of the corresponding relational positions and momenta, independently of their resolution. Let $\widehat Q$ denote either $\widehat x_{i|A}$ or $\widehat p_{i|A}$, as defined in \ref{sec:rel_charts}. The Gaussian L\"uders instrument has Kraus densities $\widehat K_q^{\widehat Q}=\sqrt{g_\sigma(q-\widehat Q)}$, where $g_\sigma(u)=(2\pi\sigma^2)^{-1/2}\exp[-u^2/(2\sigma^2)]$ and $0<\sigma<\infty$. Since these are bounded functions of $\widehat Q$, we have $\langle\{\widehat K_q^{\widehat Q}\}_q\rangle\subseteq\langle\widehat Q\rangle$. Conversely, taking the Fourier transform of the corresponding POVM gives
\begin{equation}
    \int_{\mathbb R}\dd{q}\,e^{itq} \big(\widehat K_q^{\widehat Q}\big)^\dagger\widehat K_q^{\widehat Q} = \int_{\mathbb R}\dd{q}\,e^{itq}g_\sigma(q-\widehat Q) = e^{-\sigma^2t^2/2}e^{it\widehat Q}\;.
\end{equation}
Since the Gaussian factor never vanishes, the algebra generated by the Kraus densities contains $e^{it\widehat Q}$ for every $t\in\mathbb R$, and hence $\langle\widehat Q\rangle$. It follows that, for any finite positive resolutions $\sigma_x$ and $\sigma_p$,
\begin{equation}
    \Big\langle
        \{\widehat K_x^{\,\widehat x_{i|A}}\}_x, \{\widehat K_p^{\,\widehat p_{i|A}}\}_p \Big\rangle = \big\langle\widehat x_{i|A},\widehat p_{i|A}\big\rangle = \mathcal A_{i|A}\;.
\end{equation}

\section{QRF perspectives in the weak approach}\label[appendix]{app:weak-approach}

In this Appendix, we review the construction of a QRF perspective in the weak approach of refs \cite{CastroRuizOreshkov2025, EstebanBoundedQRF}, giving the general definitions of the maps used in the main text. We consider ordinary (\emph{i.e.}, non-projective) unitary representations of a locally compact, unimodular group $G$~\cite{PerspectiveNeutral2021,CastroRuizOreshkov2025}. A QRF is a quantum system $A$ transforming under a unitary representation $\widehat{U}_A(g)$ of $G$ and equipped with a covariant orientation POVM with density $\widehat{\Gamma}_A(g)$~\cite{QRF-QI,QRF-Loveridge}, which satisfies
\begin{equation}
    \widehat{U}_A(h)\widehat{\Gamma}_A(g) \widehat{U}_A^{\,\dagger}(h) = \widehat{\Gamma}_A(hg)\;, \;\; \int_G \dd{\mu(g)}\, \widehat{\Gamma}_A(g) = \mathbb{I}_A\;, \;\; g,h\in G\;,
    \label{eq:frame-povm}
\end{equation}
where $\dd{\mu}$ is the Haar measure on $G$, and $g$ physically labels the orientation of $A$ with respect to an external frame. This allows us to construct relational observables by means of the relativisation map
\begin{equation}
    \mathcal{R}_A\big[\widehat{O}_S\big] = \int_G \dd{\mu(g)}\, \widehat{\Gamma}_A(g)\otimes \widehat{U}_S(g)\widehat{O}_S \widehat{U}_S^{\,\dagger}(g)\;,
    \label{eq:relativization_map_general}
\end{equation}
where $S$ denotes the system described relative to $A$ and $\widehat{U}_S(g)$ implements the transformation associated with $g$. This map defines relational subsystems as the subalgebras generated by relativised operators,
\begin{equation}
    \mathcal{A}_{S|A} = \left\langle \mathcal{R}_A\big[\mathcal{A}_S\big]\right\rangle\;,
    \label{eq:relational_subsystems}
\end{equation}
with $\mathcal{A}_S$ denoting the observable algebra of $S$. In our setup, they are generated by positions and momenta relative to the chosen QRF. In this framework, the perspective of a QRF is specified by the relational subsystem algebras together with a Hilbert-space decomposition adapted to their action and to the global symmetry ( see Theorem 1 of ~\cite{EstebanBoundedQRF}). In our setup, the latter requires $\mathcal H_{\mathrm{kin}}\simeq\mathcal H_{CM}\otimes\mathcal H_{\mathrm{phys}}$, while the relational subsystem algebras may induce a further factorisation of $\mathcal H_{\mathrm{phys}}$ when they are independent. The isomorphism from the initial factorisation of \cref{eq:kinematical-description}, $\mathcal{H}_{\mathrm{kin}}=\bigotimes_{i=1}^{N}\mathcal{H}_i$, to the perspective of a QRF is then referred to as \emph{jump} into the frame perspective.

\subsection{Ideal QRFs}

An ideal QRF $\boldsymbol A$ carries the regular representation of $G$ on $\mathcal H_{\boldsymbol A}\simeq L^2(G)$. Its configuration states $\{\ket g_{\boldsymbol A}\}_{g\in G}$ form a generalised orthonormal basis and transform under the physical symmetry as $\widehat{U}_{\boldsymbol{A}}(h)\ket{g}_{\boldsymbol{A}}=\ket{hg}_{\boldsymbol{A}}$, defining the left-regular action. The orientation observable is the sharp PVM with density $\widehat{\Gamma}_{\boldsymbol{A}}(g)\equiv\ketbra{g}{g}_{\boldsymbol{A}}$, satisfying $\widehat{\Gamma}_{\boldsymbol{A}}(g)\widehat{\Gamma}_{\boldsymbol{A}}(g^\prime)=\delta(g^{-1}g^\prime)\widehat{\Gamma}_{\boldsymbol{A}}(g)$. The decomposition into irreducible representations, labelled by the charge $q$, reads
\begin{equation}\label{eq:regular-frame-decomposition}
    \mathcal{H}_{\boldsymbol{A}} \simeq\bigoplus_q \mathcal{H}_{A_L}^{(q)}\otimes\mathcal{H}_{A_R}^{(q)}\;,\;\; \mathcal{H}_{A_L}^{(q)}\simeq\mathcal{H}_{A_R}^{(q)}\;,
\end{equation}
where the sum is replaced by a direct integral for continuous charges. In each sector $q$, $A_L$ is the representation space and $A_R$ is the multiplicity space. The right-regular action, defined by $\widehat{U}_{A_R}(h)\ket{g}_{\boldsymbol{A}}=\ket{gh^{-1}}_{\boldsymbol{A}}$, acts on $A_R$ through the representation conjugate to that on $A_L$. The physical symmetry acts only on the left factor, $\widehat{U}_{\boldsymbol{A}}(g)=\bigoplus_q\bigl(\widehat{U}_{A_L}^{(q)}(g)\otimes\mathbb{I}_{A_R}^{(q)}\bigr)$, so the degrees of freedom of $A_R$ are invariant under this symmetry. For Abelian groups, the irreducible representations and their multiplicity spaces are one-dimensional. For instance, for spatial translations $G\simeq\mathbb{R}$, a single particle $A$ realises an ideal frame, with $\mathcal{H}_A\simeq L^2(\mathbb{R})$ and charges given by the eigenvalues of its momentum $\widehat{p}_A$. For the centrally extended Galilei group, the charge is the mass $m_A$. In each positive-mass sector, $\mathcal{H}_{A_L}^{(m_A)}\simeq\mathcal{H}_{A_R}^{(m_A)}\simeq L^2(\mathbb{R})$, and the ideal frame admits a two-particle realisation $\boldsymbol{A}=(A_1,A_2)$ with $m_A=m_{A_1}+m_{A_2}$. The factors $A_L$ and $A_R$ then describe the centre-of-mass and relative degrees of freedom of the two particles, respectively~\cite{CastroRuizOreshkov2025}. A detailed discussion is given in \cref{app:reg-rep}.

\paragraph*{Relativisation map.}
For an ideal QRF, the relativisation map of \cref{eq:relativization_map_general} is implemented by the unitary
\begin{equation}\label{eq:relativization_map_ideal}
    \widehat{R}_{\boldsymbol{A}} =\int_G\dd{\mu(g)}\, \widehat{\Gamma}_{\boldsymbol{A}}(g)\otimes\widehat{U}_S(g)\;,
\end{equation}
which acts on the frame $\boldsymbol{A}$ and the system $S$ and satisfies
\begin{equation}\label{eq:regular-trivialisation}
    \widehat{R}_{\boldsymbol{A}}^{\,\dagger} \bigl(\widehat{U}_{\boldsymbol{A}}(h)\otimes\widehat{U}_S(h)\bigr) \widehat{R}_{\boldsymbol{A}} =\widehat{U}_{\boldsymbol{A}}(h)\otimes\mathbb{I}_S\;.
\end{equation}
Thus $\widehat{R}_{\boldsymbol{A}}^{\,\dagger}$ maps the global symmetry action to an action on the frame alone, analogously to the \emph{trivialisation map} in the perspective-neutral approach~\cite{Vanrietvelde2020changeof,PerspectiveNeutral2021}. This is where working with an ordinary unitary representation of the centrally extended Galilei group becomes relevant. In fact, different values of the charge $q$ can correspond to inequivalent projective representations of the original group. For the Galilei group, this can be seen directly from the commutators: at fixed masses, $\comm{\widehat{p}_{A_L}^{\,(m_A)}}{\widehat{k}_{A_L}^{\,(m_A)}}=i\hbar m_A\mathbb{I}$, while $\comm{\widehat{p}_{CM}^{\,(M)}}{\widehat{k}_{CM}^{\,(M)}}=i\hbar M\mathbb{I}$. Since a unitary change of basis preserves these commutators, the frame $\boldsymbol{A}$ and the global centre of mass carry inequivalent projective representations whenever $m_A\neq M$. Working with the regular representation of the extended group allows us to include all charge sectors and define a unitary transformation that shifts the charge label. For the Galilei group, this charge is the mass and, for a system of mass $m_S$, the phase $e^{im_S\theta/\hbar}$ in $\widehat{U}_S(\theta,x,v)$ implements $\widehat{R}_{\boldsymbol A}\widehat{m}_A\widehat{R}_{\boldsymbol A}^{\dagger}=\widehat{m}_A+m_S\mathbb{I}=\widehat{M}$. Together with the corresponding maps $\widehat{p}_{A_L}\mapsto\widehat{p}_{CM}$ and $\widehat{k}_{A_L}\mapsto\widehat{k}_{CM}$, this identifies the global centre-of-mass pair and gives the decomposition $\mathcal{H}_{\mathrm{kin}}^{(M)}\simeq\mathcal{H}_{CM}^{(M)}\otimes\mathcal{H}_{\mathrm{phys}}^{(M)}$ for each value of the total mass.

\paragraph*{Jump map and QRFTs.}
The jump into the perspective of $\boldsymbol A$ is defined by
\begin{equation}\label{eq:jump_map}
    \widehat{V}_{\boldsymbol{A}}
    =\widehat{F}_{\boldsymbol{A}}\circ\widehat{R}_{\boldsymbol{A}}^{\,\dagger}\;,
\end{equation}
where $\widehat{F}_{\boldsymbol{A}}$ is the unitary isomorphism identifying the kinematical factors with those of the new perspective, in which the canonical relational pairs act on independent subsystems. For two ideal frames $\boldsymbol{A}$ and $\boldsymbol{B}$ in the same total system, the QRFT is the composition
\begin{equation}\label{eq:qrft-composition}
    \widehat{S}_{\boldsymbol{A}\to\boldsymbol{B}} =\widehat{V}_{\boldsymbol{B}}\widehat{V}_{\boldsymbol{A}}^{\dagger}\;.
\end{equation}
This map implements a passive canonical transformation between the two relational charts: it expresses the same observables relative to $\boldsymbol{A}$ in the coordinates defining the perspective of $\boldsymbol{B}$. 

\subsection{Non-ideal QRFs}\vspace{-10pt}
For a non-ideal frame $A$, the relativisation map of \cref{eq:relativization_map_general} is generally non-unitary, so the unitary construction of \cref{eq:jump_map} does not apply directly. The idea of ref.~\cite{EstebanBoundedQRF} is to characterise a non-ideal QRF in terms of what it lacks compared with an ideal one. To this end, one first identifies $\mathcal{H}_A$ with a subspace of an ideal frame $\mathcal{H}_{\boldsymbol{A}}$ and then investigates how the restriction to this subspace affects the perspective of $\boldsymbol{A}$. 

\paragraph*{Embedding into an ideal QRF.}For a frame with a covariant POVM of rank-one density $\widehat{\Gamma}_A(g)=\ketbra{\psi(g)}{\psi(g)}_A$, where $\ket{\psi(g)}_A=\widehat{U}_A(g)\ket{\psi}_A$, this identification is achieved through the embedding
\begin{equation}\label{eq:embedding}
    \widehat{E}_{A\to\boldsymbol{A}}\vcentcolon \mathcal{H}_A\to\mathcal{H}_{\boldsymbol{A}}\;,\;\; \widehat{E}_{A\to\boldsymbol{A}} =\int_G\dd{\mu(g)}\,\ket g_{\boldsymbol A}\,\prescript{}{A}{\bra{\psi(g)}}\;.
\end{equation}
The sharp orientation observable of $\boldsymbol A$ and the orientation POVM of $A$ are then related by$\widehat{E}_{A\to\boldsymbol A}^\dagger\ket{g}_{\boldsymbol A}=\ket{\psi(g)}_A$. Normalisation and covariance of the POVM give
\begin{equation}
    \text{(i)}\quad
    \widehat{E}_{A\to\boldsymbol{A}}^{\dagger}\widehat{E}_{A\to\boldsymbol{A}} =\mathbb{I}_A\;, \qquad \text{(ii)}\quad \widehat{E}_{A\to\boldsymbol{A}}\widehat{E}_{A\to\boldsymbol{A}}^{\dagger} =\widehat{\pi}_{A_R}\;, \qquad \text{(iii)}\quad \mathrm{E}_{A\to\boldsymbol A}\big[\widehat{U}_A(g)\big] =\widehat{U}_{A_L}(g)\widehat{\pi}_{A_R}\;,
\end{equation}
where the projector onto the image of the embedding reads
\begin{equation}
    \widehat{\pi}_{A_R} =\int_G\dd{\mu(g)}\,\mel{\psi}{\widehat{U}_A(g)}{\psi}_A\, \widehat{U}_{A_R}(g)\;.
    \label{app:eq-embedding-projector}
\end{equation}
The projector $\widehat{\pi}_{A_R}$ encodes precisely what the non-ideal frame $A$ lacks compared with $\boldsymbol A$. To see this, recall from \cref{eq:regular-frame-decomposition} that the regular representation decomposes into charge sectors, each carrying a representation space $\mathcal H_{A_L}^{(q)}$ and a multiplicity space $\mathcal H_{A_R}^{(q)}$. Since the left- and right-regular actions commute, \cref{app:eq-embedding-projector} implies that $\comm{\widehat{\pi}_{A_R}}{\widehat U_{A_L}(g)}=0$ for every $g\in G$, hence it acts non-trivially only on the multiplicity spaces
\begin{equation}
    \widehat{\pi}_{A_R} =\int_{\sigma_A}^{\oplus}\dd{\mu(q)}\, \mathbb{I}_{A_L}^{(q)} \otimes\widehat{\pi}_{A_R}^{(q)}\;,
\end{equation}
where $\sigma_A$ is the charge spectrum of $A$ and $\widehat{\pi}_{A_R}^{(q)}$ is an orthogonal projector whose rank equals the multiplicity of the charge $q$ in $A$. We can therefore identify
\begin{equation}
    \mathcal{H}_A \simeq\operatorname{Im}\widehat{\pi}_{A_R} =\int_{\sigma_A}^{\oplus}\dd{\mu(q)}\, \mathcal{H}_{A_L}^{(q)} \otimes\operatorname{Im}\widehat{\pi}_{A_R}^{(q)}\;.
\end{equation}

Comparing this expression with \cref{eq:regular-frame-decomposition}, we see that $A$ may lack entire charge sectors of $\boldsymbol A$ or, within the charge sectors it possesses, part of the corresponding multiplicity spaces. For Abelian groups, both the representation and multiplicity spaces of the regular representation are one-dimensional, so that $\widehat{\pi}_{A_R}^{(q)}=\mathbb I_{A_R}^{(q)}$ for every $q\in\sigma_A$. Non-ideality therefore amounts to the absence of certain charge sectors, as analysed explicitly in ref.~\cite{EstebanBoundedQRF}. For non-Abelian groups, however, the second possibility also arises. As we show in \cref{sec:bounded-frames}, this is precisely the case of a single-particle Galilean QRF, which, even at a given mass $m_A$, lacks the internal degree of freedom $A_R$ of the corresponding ideal two-particle frame (see also \cref{app:single-particle-embedding}).

\paragraph*{Jump map} Having identified what $A$ lacks compared with $\boldsymbol A$, we can now ask how this restriction manifests itself in its perspective. Since $\mathcal H_A$ is identified with a subspace of $\mathcal H_{\boldsymbol A}$, the natural strategy is to investigate how this subspace transforms under the ideal jump. Ref.~\cite{EstebanBoundedQRF} then defines the jump into A by composing the embedding with the trivialisation of the ideal frame,
\begin{equation}\label{eq_app:non-ideal-jump-def-review}
    \widehat{V}_A =\widehat{R}^{\,\dagger}_{\boldsymbol{A}} \bigl(\widehat{E}_{A\to\boldsymbol{A}}\otimes\mathbb{I}_S\bigr)\;.
\end{equation}
Since the embedding is an isometry and the trivialisation is unitary, $\widehat{V}_A$ is itself an isometry, whose image is specified by the orthogonal projector
\begin{equation}
    \widehat{\pi} =\widehat{V}_A\widehat{V}_A^\dagger =\widehat{R}_{\boldsymbol{A}}^{\,\dagger} \bigl(\widehat{\pi}_{A_R}\otimes\mathbb{I}_S\bigr) \widehat{R}_{\boldsymbol{A}} =\int_G\dd{\mu(g)}\,\mel{\psi}{\widehat{U}_A(g)}{\psi}_A\, \widehat{U}_{A_R}(g)\otimes\widehat{U}_S(g)\;.
\end{equation}
Thus, $\widehat{\pi}_{A_R}$ and $\widehat{\pi}$ describe the same restriction in the kinematical description and in the perspective of $\boldsymbol A$, respectively. Importantly, while $\widehat{\pi}_{A_R}$ acts on the frame alone, $\widehat{\pi}$ generally acts jointly on the frame and the system $S$. As shown in ref.~\cite{EstebanBoundedQRF}, the action of the jump on the relativised observables and the global symmetry transformations reads
\begin{equation}
    \mathfrak{R}_A\big[\widehat{O}_S\big] \longmapsto \widehat{\pi}\bigl(\mathbb{I}_{\boldsymbol{A}}\otimes\widehat{O}_S\bigr) \widehat{\pi}\;,\;\; \widehat{U}_A(g)\otimes\widehat{U}_S(g) \longmapsto \widehat{\pi}\bigl(\widehat{U}_{A_L}(g)\otimes\mathbb{I}_S\bigr) \widehat{\pi}\;.
    \label{eq_app:non-ideal-jump-review}
\end{equation}
Thus, the observables relative to $A$ are represented as projections of the corresponding ideal-frame observables to $\operatorname{Im}\widehat{\pi}$, while the global symmetry acts on this subspace through the left-regular action on $\boldsymbol{A}$, since $\comm{\widehat{\pi}}{\widehat{U}_{A_L}(g)\otimes\mathbb{I}_S}=0$. The remaining task is to determine which features of the ideal-frame subsystem structure survive the restriction to $\operatorname{Im}\widehat{\pi}$. This step is carried out explicitly in ref.~\cite{EstebanBoundedQRF} for Abelian groups. In \cref{sec:bounded-frames} we address it for the non-Abelian centrally extended Galilei group, showing that the absence of the internal degree of freedom $A_R$ translates into a restriction on a collective mode of the ideal-frame perspective, resulting in the loss of independence of the original relational subsystems.

\section{Jump maps for translations and boosts QRFs}\label[appendix]{app:Jump_maps_subgroups}

In this appendix, we prove that the QRFT between two ideal QRFs for the one dimensional subgroups of the Galilei group is explicitly given by \cref{eq:iiia-qrft}.

\begin{proposition}[Explicit form of $\widehat{S}_{A,CM\to B,CM}$]
\begin{equation}\label{eq:unified-qrft_app}
 \widehat{S}_{A,CM\to B,CM} =\widehat{\mathcal{P}}^{\,(q)}_{A\to B}\exp\!\left[\frac{i}{\hbar}\widehat{q}_{B|A}\otimes\sum_{i\neq A,B}\widehat{\pi}_{i|CM}\right]\;.
\end{equation}
\begin{proof}
A QRFT from $(A,CM)$ to $(B,CM)$ is a passive transformation between the relational charts relative to the two frames, $\{(q_{i|A},\pi_{i|CM})\}_{i\neq A} \mapsto \{(q_{i|B},\pi_{i|CM})\}_{i\neq B}$. It is defined as the composition of jump maps \cite{CastroRuizOreshkov2025}
\begin{equation*}
    \widehat{S}_{A,CM\to B,CM} =    \widehat{V}_{B,CM} \circ\widehat{V}_{A,CM}^\dagger =     \widehat{V}_{CM|B} \circ \widehat{V}_B \circ     \widehat{V}_{A}^\dagger \circ   \widehat{V}_{CM|A}^\dagger = \widehat{V}_{CM|B} \circ \widehat{S}_{A\to B}  \widehat{V}_{CM|A}^\dagger\;,
\end{equation*}
where 
\begin{equation*}
        \widehat{S}_{A\to B} =\widehat{V}_B \circ     \widehat{V}_{A}^\dagger = \widehat{\mathcal{P}}_{A\to B}\,  e^{\frac{i}{\hbar}\widehat{q}_{B|A}\otimes\Big(\sum_{i\neq A,B} \widehat{\pi}_{i} - \widehat{\Pi}_{CM} \Big)}\;.
\end{equation*}
is the standard QRFT for a $1D$ group and $\widehat{\mathcal{P}}_{A\to B}$ is the parity swap relative to the first subgroup. A proof of the last equality can be found in \cite{CastroRuizOreshkov2025}. We can rewrite $\widehat{S}_{A,CM\to B,CM}$ as
\begin{equation*}
    \widehat{S}_{A,CM\to B,CM} =  \widehat{F}_{CM,B}\circ \widehat{R}^{\,\dagger}_{CM,B} \circ \widehat{S}_{A\to B}  \circ \widehat{R}_{CM,A} \circ\widehat{F}_{CM,A}^{\,\dagger}\;,
\end{equation*}
and we notice that
\begin{equation*}
    \begin{aligned}
        \widehat{S}_{A\to B}\,\widehat{R}_{CM,A}\, \widehat{S}_{A\to B}^{\,\dagger} &= \exp\!\left[\frac{i}{\hbar}\frac{\widehat{\Pi}_{CM}}{M}\otimes \left( \sum_{i\neq A,B}m_i(\widehat{q}_{i|B}- \widehat{q}_{A|B})-m_B\widehat{q}_{A|B}\right)\right] \\
        &=  \exp\!\left[\frac{i}{\hbar}\frac{\widehat{\Pi}_{CM}}{M}\otimes \left( \sum_{i\neq A,B}m_i\widehat{q}_{i|B}- (M-m_A)\widehat{q}_{A|B}\right)\right]\\
        &=\widehat{R}_{CM,B}\, \exp\!\left[-\frac{i}{\hbar}\widehat{\Pi}_{CM}\otimes\widehat{q}_{A|B}\right]\;.
    \end{aligned}
\end{equation*}
Therefore,
\begin{equation*}
     \widehat{S}_{A,CM\to B,CM} =  \widehat{F}_{CM,B}\circ \exp\!\left[-\frac{i}{\hbar}\widehat{\Pi}_{CM}\otimes \widehat{q}_{A|B}\right] \circ \widehat{S}_{A\to B}  \circ\widehat{F}_{CM,A}^{\,\dagger}\;.
\end{equation*}
Then, using $\widehat{q}_{A|B}\widehat{\mathcal{P}}_{A\to B} = \widehat{\mathcal{P}}_{A\to B}(-\widehat{q}_{B|A})$ we see that the leftover term compensates the term involving $\widehat{\Pi}_{CM}$ in $\widehat{S}_{A\to B}$
\begin{equation*}
    \exp\!\left[\frac{i}{\hbar}\widehat{\Pi}_{CM}\otimes \widehat{q}_{A|B}\right] \circ \widehat{S}_{A\to B}   =  \widehat{\mathcal{P}}_{A\to B}\,  e^{\frac{i}{\hbar}\widehat{q}_{B|A}\otimes\sum_{i\neq A,B} \widehat{\pi}_{i}}\;.
\end{equation*}
Finally, the isomorphisms $\widehat{F}_{CM,A}$ and $\widehat{F}_{CM,B}$ simply re-label $\widehat{\pi}_{i} \to \widehat{\pi}_{i|CM}$.
\end{proof}

\end{proposition}

\section{Ideal QRF for the centrally extended Galilei group}\label[appendix]{app:reg-rep}

In this appendix, we review the technical details of the construction of an ideal QRF for Galilean symmetry as a system of two quantum particles, following \cite{CastroRuizOreshkov2025}. We then apply their construction to our system of $N$ particles, explicitly deriving the relativisation maps and QRF transformations in terms of relational phase-space coordinates.

\subsection{Ideal QRF as a system of two particles}\label[appendix]{app:reg-rep_2-particles}
The centrally extended Galilei group \cite{Bargmann1954,Giulini1996, LevyLeblond1963} has group elements $g=(\theta,x,v)$ and composition law
\begin{equation}
    g^\prime\circ g =\left(\theta^\prime+\theta+\frac{v^\prime x-x^\prime v}{2},\,x^\prime +x,\,v^\prime +v\right)\;.
    \label{app_ideal_QRF_galilei_eq:composition_law_left}
\end{equation}
A regular representation decomposes into left- and right-regular subsystem (see \cref{app:weak-approach}) $\mathcal{H}_{\boldsymbol A}\simeq\int_{\mathbb{R}}^{\oplus}\dd{m_A}\, \mathcal{H}_{A_L}^{(m_A)}\otimes\mathcal{H}_{A_R}^{(m_A)}$. At fixed mass $m_A$, they are both single-particle Hilbert spaces $\mathcal{H}^{(m_A)}_{A_L}\simeq\mathcal{H}^{(m_A)}_{A_R} \simeq\mathcal{L}^2(\mathbb{R})$, hence generated by canonical pairs $\qty(\widehat{x}_{A_L},\widehat{p}_{A_L})$ and $(\widehat{x}_{A_R},\widehat{p}_{A_R})$. In this work, we use ordinary canonical pairs on both factors, satisfying 
\begin{equation}
    \comm{\widehat{p}^{\,(m_A)}_{A_{L(R)}}}{ \widehat{k}^{\,(m_A)}_{A_{L(R)}}}= i\hbar m_A\;.
\end{equation}
As we show below, this choice allows us to identify the two canonical pairs with the centre of mass and relative variables of the frame particles by a unitary transformation. Compared to the standard convention for the conjugate representation used in \cite{CastroRuizOreshkov2025}, this amounts to the replacement $\widehat k_{A_R}^{(m_A)}\mapsto-\widehat k_{A_R}^{(m_A)}$ on the right-regular factor, with $\widehat p_{A_R}^{(m_A)}$ unchanged. An orthonormal basis of configuration states can be defined as
\begin{equation}
    \ket g_{\boldsymbol A} =\int_{\mathbb R}^{\oplus}\dd m_A\,\sqrt{|m_A|} \int_{\mathbb R}\dd p\, \Bigl(\widehat U_{A_L}^{(m_A)}(g)\ket{m_A;p}_{A_L}\Bigr) \otimes\ket{m_A;p}_{A_R}\;.
    \label{eq_app:def-configuration-state-regular-rep-Galilei}
\end{equation}
The left- and right-regular actions are defined as
$\widehat U_{A_L}(h)\ket g_{\boldsymbol A}=\ket{h\circ g}_{\boldsymbol A}$ and $\widehat U_{A_R}(h)\ket g_{\boldsymbol A}=\ket{g\circ h^{-1}}_{\boldsymbol A}$, respectively. In our convention, the two actions read
\begin{equation}\label{eq_app:def-right-and-left-regular-action}
    \begin{gathered}
         \widehat U_{A_L}^{(m_A)}(\theta,x,v) =e^{i m_A\theta/\hbar} \exp\!\left[-\frac{i}{\hbar} \bigl(x\widehat p_{A_L}^{(m_A)}+v\widehat k_{A_L}^{(m_A)}\bigr)\right]\;, \\
        \widehat U_{A_R}^{(m_A)}(\theta,x,v) =e^{-i m_A\theta/\hbar} \exp\!\left[-\frac{i}{\hbar} \bigl(-x\widehat p_{A_R}^{(m_A)}+v\widehat k_{A_R}^{(m_A)}\bigr)\right]\;.   
    \end{gathered}
\end{equation}
Thus, $A_R$ carries the conjugate representation, with central charge $-m_A$ in the mass sector labelled by $m_A$. In ref. \cite{CastroRuizOreshkov2025}, it is shown that, on each fixed mass sector $m_A$, the ideal QRF $\boldsymbol{A}$ can be represented as a system of two particles, $A_1$ and $A_2$, with masses $m_{A_1}+m_{A_2}=m_A$. The left-regular subsystem corresponds to the centre-of-mass degree of freedom of the two-particle frame, while the right-regular subsystem corresponds to the relative degree of freedom between the two particles. To make this identification explicit, we transform unitarily from the individual particle coordinates to the centre of mass and relative coordinates of the two-particle QRF,
\begin{equation}
    \left \{
    \begin{array}{l}
\displaystyle
\widehat{x}^{(m_A)}_{A_L} = \frac{m_{A_1}\widehat{x}^{(m_A)}_{A_1}+m_{A_2}\widehat{x}^{(m_A)}_{A_2}}{m_A}
\\[2mm]
\displaystyle
\widehat{x}^{(m_A)}_{A_R} = \frac{m_{A_2}}{m_A} \big( \widehat{x}^{(m_A)}_{A_1}-\widehat{x}^{(m_A)}_{A_2} \big)
\end{array}
\right.\;,
\qquad
    \left \{
    \begin{array}{l}
\displaystyle
\widehat{p}^{(m_A)}_{A_L} = \widehat{p}^{(m_A)}_{A_1}+\widehat{p}^{(m_A)}_{A_2}
\\[2mm]
\displaystyle
\widehat{p}^{(m_A)}_{A_R} = \widehat{p}^{(m_A)}_{A_1} - \frac{m_{A_1}}{m_{A_2}}\widehat{p}^{(m_A)}_{A_2}
\end{array}
\right.\;,
\label{app_ideal_frame_2_particles:L/R_to_2_map}
\end{equation}
from which the left-regular action factorises as
\begin{equation}
    \widehat{U}_{A_L}^{(m_A)}(\theta,x,v) = e^{\frac{i}{\hbar}m_A\theta} e^{-\frac{i}{\hbar}(x\widehat{p}_{A_L}-m_Av\widehat{x}_{A_L})} = \widehat{U}_{A_1}^{\,(m_{A_1})}(\theta,x,v) \otimes \widehat{U}_{A_2}^{\,(m_{A_2})}(\theta,x,v)\;.
\end{equation}
This allows us to prove the following.
\begin{proposition}
In a fixed mass sector $m_A=m_{A_1}+m_{A_2}$, the configuration states can be written as
\begin{equation}\label{eq_app:def-configuration-state-regular-rep-Galilei-two-particles-fixed-mass}
        \begin{aligned}
            \ket{(\theta,x,v)}_{A}^{(m_A)}
            &\cong \sqrt{m_{A_2}}\, \qty( \widehat{U}_{A_1}^{\,(m_{A_1})}(\theta,x,v) \otimes \widehat{U}_{A_2}^{\,(m_{A_2})}(\theta,x,v)) \qty(\ket{x_{A_1}=0}^{(m_A)}_{A_1}\otimes\ket{p_{A_2}=0}_{A_2}^{(m_A)})\\
            &=\sqrt{m_{A_2}}\,e^{\frac{i}{\hbar}m_A\theta}e^{\frac{i}{2\hbar}(m_{A_1}-m_{A_2})vx}\ket{x}^{(m_A)}_{A_1}\otimes\ket{m_{A_2}v}^{(m_A)}_{A_2}\;.
        \end{aligned}
    \end{equation}
\end{proposition}\noindent
Thus, the group-configuration label $x$ is encoded in the position of particle $A_1$, while the velocity label $v$ is encoded in the momentum of particle $A_2$. This realises the ideal Galilei frame as a pair of physical particles, one serving as a position reference and the other as a velocity reference.
\begin{proof}Inverting the transformation of \cref{app_ideal_frame_2_particles:L/R_to_2_map} gives
\begin{equation}
    \widehat{p}^{(m_A)}_{A_1} = \frac{m_{A_1}}{m_A}p^{(m_A)}_{A_L} + \frac{m_{A_2}}{m_A}p^{(m_A)}_{A_R}\;,\;\; \widehat{p}^{(m_A)}_{A_2} = \frac{m_{A_2}}{m_A} \big(\widehat{p}^{(m_A)}_{A_L}-\widehat{p}^{(m_A)}_{A_R}\big)\;,
\end{equation}
thus the constraint $p_{A_L}=p_{A_R}$, which appears in the maximally entangled seed state,
is equivalent to $p_{A_2}=0$. Taking into account the Jacobian of the transformation, we get
\begin{equation}
    \int \dd{p}\,\ket{p}^{(m_A)}_{A_L}\otimes\ket{p}^{(m_A)}_{A_R} \simeq \sqrt{\frac{m_{A_2}}{m_A}}\, \ket{x_{A_1}=0}^{(m_A)}_{A_1} \otimes \ket{p_{A_2}=0}^{(m_A)}_{A_2}\;.
\end{equation}
Substituting this into the regular-representation configuration state and using the factorisation of $\widehat{U}_{A_L}(\theta,x,v)$ gives \cref{eq_app:def-configuration-state-regular-rep-Galilei-two-particles-fixed-mass}.
\end{proof}

\subsection{Relativisation map}\label[appendix]{app:reg-rep_relativization-map}

Here, we derive \cref{eq:relativization-map-galilei-ideal-explicit} of the main text. The configuration states of \cref{eq_app:def-configuration-state-regular-rep-Galilei} define the unitary relativisation map
\begin{equation}\label{app_reg_rep_eq:relativization_map}
    \widehat R_{\boldsymbol A} =\int\dd\mu(g)\,\ketbra{g}{g}_{\boldsymbol A} \otimes\bigotimes_{i\neq\boldsymbol A}\widehat U_i^{(m_i)}(g)\;,\;\; \dd\mu(g)=\frac{\dd\theta\,\dd x\,\dd v}{(2\pi\hbar)^2}\;,
\end{equation}
where $\widehat U_i^{(m_i)}(\theta,x,v) =e^{im_i\theta/\hbar}e^{-i(x\widehat p_i+v\widehat k_i)/\hbar}$. Below, the arrow denotes conjugation by $\widehat R_{\boldsymbol A}$. Writing the image in each mass sector $m_A$, with $M=m_A+\sum_i m_i$, we find

\begin{equation}\label{app_reg_rep_eq:relativization_map_generators}
\widehat R_{\boldsymbol A}\,\vcentcolon
\begin{pmatrix}
    \unphysical{\big\{\widehat k_i\big\}_{i\neq\boldsymbol A}}\\
    \unphysical{\big\{\widehat p_i\big\}_{i\neq\boldsymbol A}}\\
    \widehat k^{\,(m_A)}_{A_R}\\
    \widehat p^{\,(m_A)}_{A_R}\\
    \unphysical{\widehat k^{\,(m_A)}_{A_L}}\\
    \unphysical{\widehat p^{\,(m_A)}_{A_L}}\\
     m_A
\end{pmatrix}
\mapsto
\begin{pmatrix}
    \displaystyle
    \left\{\widehat k_i-\frac{m_i}{m_A}
    \bigl(\widehat k_{A_L}^{\,(m_A)}+\widehat k_{A_R}^{\,(m_A)}\bigr)
    \right\}_{i\neq\boldsymbol A}\\[2mm]
    \displaystyle
    \left\{\widehat p_i-\frac{m_i}{m_A}
    \bigl(\widehat p_{A_L}^{\,(m_A)}-\widehat p_{A_R}^{\,(m_A)}\bigr)
    \right\}_{i\neq\boldsymbol A}\\[2mm]
    \displaystyle
    \widehat k_{A_R}^{(m_A)}
    -\sum_{i\neq\boldsymbol A}\widehat k_{i|\boldsymbol A}\\[1mm]
    \displaystyle
    \widehat p_{A_R}^{(m_A)}
    +\sum_{i\neq\boldsymbol A}\widehat p_{i|\boldsymbol A}\\[1mm]
    \displaystyle
    \unphysical{\widehat k_{A_L}^{(m_A)}
    +\sum_{i\neq\boldsymbol A}\widehat k_i}\\[1mm]
    \displaystyle
    \unphysical{\widehat p_{A_L}^{(m_A)}
    +\sum_{i\neq\boldsymbol A}\widehat p_i}\\[1mm]
    m_A+m_S
\end{pmatrix}
\simeq
\begin{pmatrix}
    \big\{\widehat k_{i|\boldsymbol A}\big\}_{i\neq\boldsymbol A}\\
    \big\{\widehat p_{i|\boldsymbol A}\big\}_{i\neq\boldsymbol A}\\
    \widehat k_{CM|\boldsymbol A}^{(M)}\\
    \widehat p_{CM|\boldsymbol A}^{(M)}\\
    \unphysical{\widehat k_{CM}^{(M)}}\\
    \unphysical{\widehat p_{CM}^{(M)}}\\
    M
\end{pmatrix}.
\end{equation}
In a fixed mass sector $m_A=m_{A_1}+m_{A_2}$, we then use \cref{app_ideal_frame_2_particles:L/R_to_2_map}, with $k_i^{(m_i)} = -m_i \hat{x}_i^{(m_i)}$, to express the same result in terms of positions and momenta of the two frame-particles, which recovers  the chart of \cref{eq:relativization-map-galilei-ideal-explicit}. We now derive \cref{app_reg_rep_eq:relativization_map_generators} explicitly.

\paragraph*{Relational Weyl operators}
\label{app:relativization_map_system}
For $i\neq\boldsymbol A$, let $\widehat U_{i|\boldsymbol A}(\phi,a,b)\coloneq\widehat R_{\boldsymbol A}\widehat U_i^{(m_i)}(\phi,a,b) \widehat R_{\boldsymbol A}^{\dagger}$, with identities on the other factors implicit. Writing $\alpha_i=m_i/m_A$, we obtain
\begin{equation}\label{app_rel_map:weyl_operator_system}
\begin{aligned}
    \widehat U_{i|\boldsymbol A}(\phi,a,b) &=\int_{\mathbb R}^{\oplus}\dd m_A\, \widehat U_{A_L}^{(m_A)\dagger}(0,\alpha_i a,\alpha_i b) \otimes\widehat U_{A_R}^{(m_A)\dagger}(0,\alpha_i a,\alpha_i b) \otimes\widehat U_i^{(m_i)}(\phi,a,b)\\
    &=\int_{\mathbb R}^{\oplus}\dd m_A\, \exp\!\Bigg\{\frac{i}{\hbar}m_i\phi-\frac{i}{\hbar}\Bigg[ a\bigg(\widehat p_i-\frac{m_i}{m_A} \bigl(\widehat p_{A_L}^{\,(m_A)}-\widehat p_{A_R}^{\,(m_A)}\bigr)\bigg) +b\bigg(\widehat k_i-\frac{m_i}{m_A}\bigl(\widehat k_{A_L}^{\,(m_A)}+\widehat k_{A_R}^{\,(m_A)}\bigr)\bigg)
      \Bigg]\Bigg\}\;.
\end{aligned}
\end{equation}
\begin{proof}
Inserting \cref{app_reg_rep_eq:relativization_map} on both sides of $\widehat U_i^{(m_i)}(\phi,a,b)$, orthogonality of the configuration states sets $g^\prime =g$. Thus, for each $j\neq i,\boldsymbol A$, the two actions multiply to $\widehat U_j^{(m_j)}(g)\widehat U_j^{(m_j)\dagger}(g)=\mathbb I_j$, and we are left with
\begin{equation}
    \begin{aligned}
        \widehat U_{i|\boldsymbol A}(\phi,a,b) &=\int\dd\mu(g)\,\ketbra{g}{g}_{\boldsymbol A} \otimes\widehat U_i^{(m_i)}(g)\widehat U_i^{(m_i)}(\phi,a,b)\widehat U_i^{(m_i)\dagger}(g)\\
        &=\int\dd\mu(g)\,e^{\frac{i}{\hbar}m_i(av-bx)}\ketbra{g}{g}_{\boldsymbol A}\otimes\widehat U_i^{(m_i)}(\phi,a,b)\;,
    \end{aligned}
\end{equation}
where the second line follows from the composition law \cref{app_ideal_QRF_galilei_eq:composition_law_left}. We now evaluate the integral. Expanding the configuration ket and bra as in \cref{eq_app:def-configuration-state-regular-rep-Galilei}, the integral $\int\dd\theta\,e^{i(m_A-m_A^\prime )\theta/\hbar}/(2\pi\hbar) =\delta(m_A-m_A^\prime )$ gives
\begin{equation}
    \begin{aligned}
        \int\frac{\dd\theta}{2\pi\hbar}\, \ketbra{(\theta,x,v)}{(\theta,x,v)}_{\boldsymbol A} &=\int_{\mathbb R}^{\oplus}\dd m_A\,|m_A| \int\dd p\,\dd q\,\widehat U_{A_L}^{(m_A)}(0,x,v) \ketbra{m_A;p}{m_A;q}_{A_L} \widehat U_{A_L}^{(m_A)\dagger}(0,x,v)\\
    &\otimes\ketbra{m_A;p}{m_A;q}_{A_R}\;.
    \end{aligned}
\end{equation}
In each sector we use the Weyl expansion of the left-regular pair,
\begin{equation}
    \begin{aligned}
        \ketbra{m_A;p}{m_A;q}_{A_L}
        &=\frac{|m_A|}{2\pi\hbar}\int\dd\alpha\,\dd\beta\,{}_{A_L}\mel{m_A;q}{\widehat{U}_{A_L}^{(m_A)}(0,\alpha,\beta)}{m_A;p}_{A_L}\,\widehat U_{A_L}^{(m_A)\dagger}(0,\alpha,\beta)\\
        &=\frac{|m_A|}{2\pi\hbar}\int\dd\alpha\,\dd\beta\,  e^{-\frac{i}{\hbar}(\alpha p+\frac12m_A\alpha\beta)}\delta(q-p-m_A\beta)\,\widehat U_{A_L}^{(m_A)\dagger}(0,\alpha,\beta)\;.
    \end{aligned}
\end{equation}
The delta function fixes $q=p+m_A\beta$. Conjugating the remaining left-regular Weyl operator by $\widehat U_{A_L}^{(m_A)}(0,x,v)$ contributes the phase $e^{-im_A(\alpha v-x\beta)/\hbar}$. Combining it with the phase from particle $i$, the $x,v$ integrals give
\begin{equation}
    \int\frac{\dd x\,\dd v}{(2\pi\hbar)^2}\, e^{\frac{i}{\hbar}[(m_A\beta-m_i b)x+(m_i a-m_A\alpha)v]} =\delta(m_A\beta-m_i b)\,\delta(m_i a-m_A\alpha)\;.
\end{equation}
Hence $\alpha=\alpha_i a$ and $\beta=\alpha_i b$. The Jacobian $|m_A|^{-2}$ cancels the two factors $|m_A|$ from the configuration states and the Weyl expansion. Substituting these values gives
\begin{equation}
    \begin{aligned}
        \widehat U_{i|\boldsymbol A}(\phi,a,b) &=\int_{\mathbb R}^{\oplus}\dd m_A\, \widehat U_{A_L}^{(m_A)\dagger}(0,\alpha_i a,\alpha_i b)
    \otimes
    \left[
    \int\dd p\,
    e^{-\frac{i}{\hbar}\alpha_i a(p+\frac12m_i b)}
    \ketbra{m_A;p}{m_A;p+m_i b}_{A_R}
    \right]\\
    &\otimes\widehat U_i^{(m_i)}(\phi,a,b)\;.
    \end{aligned}
\end{equation}
By \cref{eq_app:def-right-and-left-regular-action}, the operator in square brackets is $\widehat U_{A_R}^{(m_A)\dagger}(0,\alpha_i a,\alpha_i b)$. This gives \cref{app_rel_map:weyl_operator_system}. Differentiating with respect to $b$ and $a$ at $a=b=0$, respectively, yields the first two rows of \cref{app_reg_rep_eq:relativization_map_generators}.
\end{proof}

\paragraph*{Right-regular subsystem}\label{app:relativization_map_right_regular}

For the right-regular subsystem, let $h=(\phi,a,b)$ and $\widehat U_{CM|\boldsymbol A}(h) \coloneq \widehat R_{\boldsymbol A}\widehat U_{A_R}(h) \widehat R_{\boldsymbol A}^{\dagger}$, with identities on the other factors implicit. Writing $M=m_A+\sum_{i\neq\boldsymbol A}m_i$, we obtain
\begin{equation}\label{app_rel_map:weyl_operator_R}
\begin{aligned}
    \widehat U_{CM|\boldsymbol A}(\phi,a,b) &=\widehat U_{A_R}(\phi,a,b) \bigotimes_{i\neq\boldsymbol A} \widehat U_{i|\boldsymbol A}^{\dagger}(\phi,a,b)\\
    &=\int_{\mathbb R}^{\oplus}\dd m_A\, \exp\!\Bigg\{-\frac{i}{\hbar}M\phi +\frac{i}{\hbar}a\bigg(\widehat p_{A_R}^{(m_A)} +\sum_{i\neq\boldsymbol A}\widehat p_{i|\boldsymbol A}\bigg) -\frac{i}{\hbar}b\bigg(\widehat k_{A_R}^{(m_A)} -\sum_{i\neq\boldsymbol A}\widehat k_{i|\boldsymbol A}\bigg)\Bigg\}\;.
\end{aligned}
\end{equation}
Thus, in each mass sector, the generators of the extra particle of \cite{CastroRuizOreshkov2025} read $ \widehat p_{CM|\boldsymbol A}^{(M)} =\widehat p_{A_R}^{(m_A)} +\sum_{i\neq\boldsymbol A}\widehat p_{i|\boldsymbol A}$ and $\widehat k_{CM|\boldsymbol A}^{(M)}=\widehat k_{A_R}^{(m_A)}-\sum_{i\neq\boldsymbol A}\widehat k_{i|\boldsymbol A}$.
\begin{proof}
Inserting \cref{app_reg_rep_eq:relativization_map} on both sides of $\widehat U_{A_R}(h)$ gives
\begin{equation}
    \widehat R_{\boldsymbol A}\widehat U_{A_R}(h) \widehat R_{\boldsymbol A}^{\dagger} =\int\dd\mu(g)\,\dd\mu(g^\prime )\, \ketbra{g}{g^\prime }_{\boldsymbol A}\,{}_{\boldsymbol A}\!\bra g\widehat U_{A_R}(h) \ket{g^\prime }_{\boldsymbol A} \bigotimes_{i\neq\boldsymbol A} \left[\widehat U_i^{(m_i)}(g)\widehat U_i^{(m_i)\dagger}(g^\prime )\right].
\end{equation}
Since $\widehat U_{A_R}(h)\ket{g^\prime }_{\boldsymbol A}=\ket{g^\prime h^{-1}}_{\boldsymbol A}$, orthogonality fixes $g=g^\prime h^{-1}$. Renaming the remaining integration variable $g$, we obtain
\begin{equation}
    \widehat R_{\boldsymbol A}\widehat U_{A_R}(h) \widehat R_{\boldsymbol A}^{\dagger}=\int\dd\mu(g)\,\ketbra{gh^{-1}}{g}_{\boldsymbol A} \bigotimes_{i\neq\boldsymbol A} \left[\widehat U_i^{(m_i)}(g)\widehat U_i^{(m_i)\dagger}(h)\widehat U_i^{(m_i)\dagger}(g)\right]=\widehat U_{A_R}(h)\prod_{i\neq\boldsymbol A}\widehat U_{i|\boldsymbol A}^{\dagger}(h)\;,
\end{equation}
with identities on the other factors implicit. In the second line we used $\ket{gh^{-1}}_{\boldsymbol A}=\widehat U_{A_R}(h)\ket g_{\boldsymbol A}$. The remaining integral is the relativisation of $\bigotimes_{i\neq\boldsymbol A}\widehat U_i^{(m_i)\dagger}(h)$ and, since $\widehat R_{\boldsymbol A}$ is unitary and preserves products, it equals the product of the individual relativised operators. Combining \cref{app_rel_map:weyl_operator_system} with the right action in \cref{eq_app:def-right-and-left-regular-action} recovers \cref{app_rel_map:weyl_operator_R}.
\end{proof}

\paragraph*{Left-regular subsystem}\label{app:relativization_map_left_regular}
For the left-regular subsystem, let $\widehat U_{CM}(h) \coloneq \widehat R_{\boldsymbol A}\widehat U_{A_L}(h) \widehat R_{\boldsymbol A}^{\dagger}$. We obtain the global Galilei action
\begin{equation}\label{app_rel_map:weyl_operator_L}
\begin{aligned}
    \widehat U_{CM}(\phi,a,b) &=\widehat U_{A_L}(\phi,a,b) \otimes\bigotimes_{i\neq\boldsymbol A} \widehat U_i^{(m_i)}(\phi,a,b)\\
    &=\int_{\mathbb R}^{\oplus}\dd m_A\, \exp\!\Bigg\{\frac{i}{\hbar}M\phi -\frac{i}{\hbar}a\bigg(\widehat p_{A_L}^{(m_A)} +\sum_{i\neq\boldsymbol A}\widehat p_i\bigg) -\frac{i}{\hbar}b\bigg(\widehat k_{A_L}^{(m_A)} +\sum_{i\neq\boldsymbol A}\widehat k_i\bigg)
      \Bigg\}\;.
\end{aligned}
\end{equation}
Its generators are therefore the total momentum $\widehat p_{CM}^{(M)}=\widehat p_{A_L}^{(m_A)} +\sum_{i\neq\boldsymbol A}\widehat p_i$, the global boost $\widehat k_{CM}^{(M)}=\widehat k_{A_L}^{(m_A)} +\sum_{i\neq\boldsymbol A}\widehat k_i$, and the total mass $M$.\vspace{-10pt}
\begin{proof}
We use the same configuration-basis expansion as above. The left action satisfies $\widehat U_{A_L}(h)\ket{g^\prime }_{\boldsymbol A} =\ket{hg^\prime }_{\boldsymbol A}$, so orthogonality now fixes $g=hg^\prime $. This gives
\begin{equation}
    \widehat R_{\boldsymbol A}\widehat U_{A_L}(h) \widehat R_{\boldsymbol A}^{\dagger} =\int\dd\mu(g^\prime )\,\ketbra{hg^\prime }{g^\prime }_{\boldsymbol A} \bigotimes_{i\neq\boldsymbol A}\left[\widehat U_i^{(m_i)}(hg^\prime ) \widehat U_i^{(m_i)\dagger}(g^\prime )\right]=\widehat U_{A_L}(h)\bigotimes_{i\neq\boldsymbol A}\widehat U_i^{(m_i)}(h)\;,
\end{equation}
where we used $\widehat U_i^{(m_i)}(hg^\prime )\widehat U_i^{(m_i)\dagger}(g^\prime ) =\widehat U_i^{(m_i)}(h)$, and the remaining frame integral is $\ketbra{hg^\prime }{g^\prime }_{\boldsymbol A} = \widehat U_{A_L}(h)\ketbra{g^\prime }{g^\prime }_{\boldsymbol A}$.
\end{proof}

\subsection{QRFT}\label[appendix]{app:reg-rep_QRFT}

Let $\boldsymbol B=(B_1,B_2)$ be a second ideal frame. In the perspective of $\boldsymbol A$, its configuration states are denoted by $\ket h_{\boldsymbol B|\boldsymbol A}$, with left and right actions
\begin{equation}
    \widehat U_{B_L|\boldsymbol A}(g)\ket h_{\boldsymbol B|\boldsymbol A} =\ket{g\circ h}_{\boldsymbol B|\boldsymbol A}\;,\;\; \widehat U_{B_R|\boldsymbol A}(g)\ket h_{\boldsymbol B|\boldsymbol A} =\ket{h\circ g^{-1}}_{\boldsymbol B|\boldsymbol A}\;.
\end{equation}
As derived in \cite{CastroRuizOreshkov2025}, the QRFT between the two ideal frames is the composition of jumps $\widehat S_{\boldsymbol A\to\boldsymbol B}=\widehat V_{\boldsymbol B}\widehat V_{\boldsymbol A}^{\dagger}$, that is
\begin{equation}
    \widehat{S}_{{\boldsymbol A}\to {\boldsymbol B}} = \widehat{\mathcal{P}}_{{\boldsymbol A}\to {\boldsymbol B}} \int \dd{\mu(\theta,x,v)} \, \ketbra{(\theta,x,v)}{(\theta,x,v)}_{{\boldsymbol B}|{\boldsymbol A}} \otimes \widehat{U}^{\dagger}_{CM|{\boldsymbol A}}(\theta,x,v) \otimes_{i\neq {\boldsymbol A},{\boldsymbol B}} \widehat{U}_{i|{\boldsymbol A}}^{\dagger}(\theta,x,v)\;.
    \label{eq_app:QRFT-ideal-full}
\end{equation}
To simplify the notation, we write
\begin{equation}\label{eq:app_active_QRFT_general}
    \widehat S_{\boldsymbol A\to\boldsymbol B} =\widehat{\mathcal P}_{\boldsymbol A\to\boldsymbol B} \circ\widehat C_{\boldsymbol A\to\boldsymbol B}\;,\;\;\widehat C_{\boldsymbol A\to\boldsymbol B}\coloneq\int_G\dd\mu(h)\,\ketbra{h}{h}_{\boldsymbol B|\boldsymbol A}\otimes\widehat W^\dagger(h)\;,
\end{equation}
where $\widehat W(h)=\widehat U_{CM|\boldsymbol A}(h) \otimes\bigotimes_{i\neq\boldsymbol A,\boldsymbol B}\widehat U_{i|\boldsymbol A}^{(m_i)}(h)$ is the joint action on the extra particle and all particles outside the two frames and $\widehat{\mathcal P}_{\boldsymbol A\to\boldsymbol B}$, referred to as “parity-swap”, maps $\ket h_{\boldsymbol B|\boldsymbol A}$ to $\ket{h^{-1}}_{\boldsymbol A|\boldsymbol B}$ and exchanges the frame labels on the remaining factors. Writing $m_S=\sum_{i\neq\boldsymbol A,\boldsymbol B}m_i$ and $\widehat M=\widehat m_A+\widehat m_B+m_S$, the generators of the joint action $\widehat W$ follow directly from \cref{app_rel_map:weyl_operator_system,app_rel_map:weyl_operator_R},
\begin{equation}\label{app_QRFT_ideal:W-generators}
        \widehat m_W =m_S-\widehat M=-(\widehat m_A+\widehat m_B)\;,\;\;\widehat p_{W} =\sum_{i\neq\boldsymbol A,\boldsymbol B}\widehat p_{i|\boldsymbol A} -\widehat p_{CM|\boldsymbol A}\;,\;\;\widehat k_{W} =\sum_{i\neq\boldsymbol A,\boldsymbol B}\widehat k_{i|\boldsymbol A}
          +\widehat k_{CM|\boldsymbol A}\;.
\end{equation}
The extra particle contributes to the central charge $-\widehat M$ because it carries the right action. Suppressing mass labels for simplicity,  \cref{app_ideal_frame_2_particles:L/R_to_2_map} gives, in the chart of $\boldsymbol A$ at fixed $m_B=m_{B_1}+m_{B_2}$,
\begin{equation}\label{app_ideal_frame_QRFT:B|A_to_2_map}
\begin{aligned}
    \widehat x_{B_L|\boldsymbol A}
    &=\frac{m_{B_1}\widehat x_{B_1|A_1} +m_{B_2}\widehat x_{B_2|A_1}}{m_B}\;, &\quad \widehat p_{B_L|\boldsymbol A}
    &=\widehat p_{B_1|A_2}+\widehat p_{B_2|A_2}\;,\\ 
    \widehat x_{B_R|\boldsymbol A}
    &=\frac{m_{B_2}}{m_B} \bigl(\widehat x_{B_1|A_1}-\widehat x_{B_2|A_1}\bigr)\;,
    &\widehat p_{B_R|\boldsymbol A} &=\widehat p_{B_1|A_2} -\frac{m_{B_1}}{m_{B_2}}\widehat p_{B_2|A_2}\;.
\end{aligned}
\end{equation}

\paragraph*{System and extra particle.}
We first give the action of the QRFT of \cref{eq_app:QRFT-ideal-full} on each particle $i\neq\boldsymbol A,\boldsymbol B$ and on the extra particle. Writing $m_S=\sum_{i\neq\boldsymbol A,\boldsymbol B}m_i$ and $\widehat M=\widehat m_A+\widehat m_B+m_S$, we obtain

\begin{equation}\label{app_QRFT_ideal:system+extra-particle}
\widehat S_{\boldsymbol A\to\boldsymbol B}\,\vcentcolon
\begin{pmatrix}
    \big\{\widehat p_{i|\boldsymbol A}\big\}_{i\neq\boldsymbol A,\boldsymbol B}\\[1mm]
    \big\{\widehat k_{i|\boldsymbol A}\big\}_{i\neq\boldsymbol A,\boldsymbol B}\\[1mm]
    \widehat p_{CM|\boldsymbol A}\\[1mm]
    \widehat k_{CM|\boldsymbol A}
\end{pmatrix}
\mapsto
\begin{pmatrix}
    \displaystyle
    \left\{\widehat p_{i|\boldsymbol B} -\frac{m_i}{\widehat m_A} \bigl(\widehat p_{A_L|\boldsymbol B} -\widehat p_{A_R|\boldsymbol B}\bigr) \right\}_{i\neq\boldsymbol A,\boldsymbol B}\\[3mm]
    \displaystyle
    \left\{\widehat k_{i|\boldsymbol B} -\frac{m_i}{\widehat m_A} \bigl(\widehat k_{A_L|\boldsymbol B} +\widehat k_{A_R|\boldsymbol B}\bigr) \right\}_{i\neq\boldsymbol A,\boldsymbol B}\\[3mm]
    \displaystyle
    \widehat p_{CM|\boldsymbol B} -\frac{\widehat M}{\widehat m_A} \bigl(\widehat p_{A_L|\boldsymbol B} -\widehat p_{A_R|\boldsymbol B}\bigr)\\[3mm]
    \displaystyle
    \widehat k_{CM|\boldsymbol B} +\frac{\widehat M}{\widehat m_A} \bigl(\widehat k_{A_L|\boldsymbol B}+\widehat k_{A_R|\boldsymbol B}\bigr)
\end{pmatrix}\;.
\end{equation}
The QRFT preserves the particle masses $m_i$ and the total mass $\widehat M$. The sign in the last row follows from the right action on the extra particle, whose central charge is $-\widehat{M}$ in the total-mass sector $M$. At fixed masses, \cref{app_ideal_frame_QRFT:B|A_to_2_map} with $\boldsymbol A$ and $\boldsymbol B$ exchanged gives $\widehat p_{A_L|\boldsymbol B}-\widehat p_{A_R|\boldsymbol B} =(m_A/m_{A_2})\widehat p_{A_2|B_2}$ and $\widehat k_{A_L|\boldsymbol B}+\widehat k_{A_R|\boldsymbol B} =-m_A\widehat x_{A_1|B_1}$. Therefore, \cref{app_QRFT_ideal:system+extra-particle} yields
\begin{equation}
\widehat S_{\boldsymbol A\to\boldsymbol B}^{(M)}\,\vcentcolon
\begin{pmatrix}
    \big\{\widehat x_{i|A_1}\big\}_{i\neq\boldsymbol A,\boldsymbol B}\\[1mm]
    \big\{\widehat p_{i|A_2}\big\}_{i\neq\boldsymbol A,\boldsymbol B}\\[1mm]
    \widehat x_{CM|A_1}^{(M)}\\[1mm]
    \widehat p_{CM|A_2}^{(M)}
\end{pmatrix}
\mapsto
\begin{pmatrix}
    \big\{\widehat x_{i|B_1}-\widehat x_{A_1|B_1}
    \big\}_{i\neq\boldsymbol A,\boldsymbol B}\\[2mm]
    \displaystyle
    \left\{\widehat p_{i|B_2} -\frac{m_i}{m_{A_2}}\widehat p_{A_2|B_2} \right\}_{i\neq\boldsymbol A,\boldsymbol B}\\[3mm]
    \widehat x_{CM|B_1}^{(M)}+\widehat x_{A_1|B_1}\\[2mm]
    \displaystyle
    \widehat p_{CM|B_2}^{(M)} -\frac{M}{m_{A_2}}\widehat p_{A_2|B_2}
\end{pmatrix}.
\end{equation}

\begin{proof}
Let $\widehat O_W$ act on a factor complementary to $\boldsymbol B|\boldsymbol A$. Since it commutes with the configuration projectors of $\boldsymbol B|\boldsymbol A$, orthogonality of the configuration states gives
\begin{equation}
    \widehat C_{\boldsymbol A\to\boldsymbol B}\,\widehat O_W\, \widehat C_{\boldsymbol A\to\boldsymbol B}^{\dagger} =\int_G\dd\mu(h)\,\ketbra{h}{h}_{\boldsymbol B|\boldsymbol A} \otimes\widehat W^\dagger(h)\widehat O\,\widehat W(h)\;.
\end{equation}
The parity swap maps $\ket h_{\boldsymbol B|\boldsymbol A}$ to $\ket{h^{-1}}_{\boldsymbol A|\boldsymbol B}$ and exchanges the frame labels on the remaining factors. For each $i\neq\boldsymbol A,\boldsymbol B$, this yields
\begin{equation}
    \widehat S_{\boldsymbol A\to\boldsymbol B}\, \widehat U_{i|\boldsymbol A}^{(m_i)}(g)\, \widehat S_{\boldsymbol A\to\boldsymbol B}^{\dagger} =\int_G\dd\mu(h)\, \ketbra{h}{h}_{\boldsymbol A|\boldsymbol B} \otimes \widehat U_{i|\boldsymbol B}^{(m_i)}(h) \widehat U_{i|\boldsymbol B}^{(m_i)}(g) \widehat U_{i|\boldsymbol B}^{(m_i)\dagger}(h)\;.
\end{equation}
The action on all factors other than $i$ cancels. The remaining integral is precisely the relativisation computed in \cref{app_rel_map:weyl_operator_system}, now with $\boldsymbol A|\boldsymbol B$ as the reference frame. For $g=(\phi,a,b)$, we therefore obtain
\begin{align}
    &\widehat S_{\boldsymbol A\to\boldsymbol B}\, \widehat U_{i|\boldsymbol A}^{(m_i)}(\phi,a,b)\, \widehat S_{\boldsymbol A\to\boldsymbol B}^{\dagger}
     \nonumber\\
    &\quad=\int_{\mathbb R}^{\oplus}\dd m_A\, \exp\!\Bigg\{\frac{i}{\hbar}m_i\phi -\frac{i}{\hbar}\Bigg[a\bigg(\widehat p_{i|\boldsymbol B} -\frac{m_i}{m_A}\bigl(\widehat p_{A_L|\boldsymbol B}-\widehat p_{A_R|\boldsymbol B}\bigr)\bigg)+b\bigg(\widehat k_{i|\boldsymbol B}-\frac{m_i}{m_A}\bigl(\widehat k_{A_L|\boldsymbol B}+\widehat k_{A_R|\boldsymbol B}\bigr)\bigg)\Bigg]\Bigg\}\;.
\end{align}

For the extra particle, the same integral contains the right action $\widehat U_{CM|\boldsymbol B}^{(M)}$ in place of $\widehat U_{i|\boldsymbol B}^{(m_i)}$. By \cref{app_rel_map:weyl_operator_R}, its central charge is $-M$ and its translation and boost generators are $-\widehat p_{CM|\boldsymbol B}^{(M)}$ and $\widehat k_{CM|\boldsymbol B}^{(M)}$, respectively. Making these substitutions gives
\begin{equation}
    \begin{aligned}
       &\widehat S_{\boldsymbol A\to\boldsymbol B}\,\widehat U_{CM|\boldsymbol A}(\phi,a,b)\,\widehat S_{\boldsymbol A\to\boldsymbol B}^{\dagger}\\
    &\quad=\int_{\mathbb R}^{\oplus}\dd m_A\, \exp\!\Bigg\{-\frac{i}{\hbar}M\phi +\frac{i}{\hbar}a\bigg(\widehat p_{CM|\boldsymbol B}^{(M)}-\frac{M}{m_A}\bigl(\widehat p_{A_L|\boldsymbol B}-\widehat p_{A_R|\boldsymbol B}\bigr)\bigg)-\frac{i}{\hbar}b\bigg(\widehat k_{CM|\boldsymbol B}^{(M)}+\frac{M}{m_A}\bigl(\widehat k_{A_L|\boldsymbol B}+\widehat k_{A_R|\boldsymbol B}\bigr)\bigg)\Bigg\}\;, 
    \end{aligned}
\end{equation}
where $M=m_A+m_B+m_S$ on each joint mass sector, with the remaining mass labels implicit. Reading off the translation and boost generators in the two expressions gives \cref{app_QRFT_ideal:system+extra-particle}.
\end{proof}

\paragraph*{Left- and right-regular subsystems.}
We now compute the action of the QRFT on the generators of $\boldsymbol{B}|\boldsymbol{A}$. Throughout this paragraph, the sums over $i$ run over the particles $i\neq\boldsymbol A,\boldsymbol B$. For the right-regular subsystem, we obtain
\begin{equation}\label{app_QRFT_ideal:right-regular-subsystem}
\widehat S_{\boldsymbol A\to\boldsymbol B}\,\vcentcolon
\begin{pmatrix}
    \widehat m_B\\
    \widehat p_{B_R|\boldsymbol A}\\
    \widehat k_{B_R|\boldsymbol A}
\end{pmatrix}
\mapsto
\begin{pmatrix}
    -\widehat m_A-\widehat m_W=\widehat m_B\\[1mm]
    \displaystyle
    -\widehat p_{A_L|\boldsymbol B} +\widehat p_{CM|\boldsymbol B} -\sum_i\widehat p_{i|\boldsymbol B}\\[2mm]
    \displaystyle
    \widehat k_{A_L|\boldsymbol B} +\widehat k_{CM|\boldsymbol B} +\sum_i\widehat k_{i|\boldsymbol B}
\end{pmatrix},
\end{equation}
while for the left-regular subsystem we find
\begin{equation}\label{app_QRFT_ideal:left-regular-subsystem}
\widehat S_{\boldsymbol A\to\boldsymbol B}\,\vcentcolon
\begin{pmatrix}
    \widehat m_B\\
    \widehat p_{B_L|\boldsymbol A}\\
    \widehat k_{B_L|\boldsymbol A}
\end{pmatrix}
\mapsto
\begin{pmatrix}
    -\widehat m_A-\widehat m_W=\widehat m_B\\[2mm]
    \displaystyle
    -\left(1+\frac{\widehat m_B}{\widehat m_A}\right) \widehat p_{A_L|\boldsymbol B} +\frac{\widehat m_B}{\widehat m_A}\widehat p_{A_R|\boldsymbol B} +\widehat p_{CM|\boldsymbol B} -\sum_i\widehat p_{i|\boldsymbol B}\\[3mm]
    \displaystyle
    -\left(1+\frac{\widehat m_B}{\widehat m_A}\right) \widehat k_{A_L|\boldsymbol B} -\frac{\widehat m_B}{\widehat m_A}\widehat k_{A_R|\boldsymbol B} -\widehat k_{CM|\boldsymbol B} -\sum_i\widehat k_{i|\boldsymbol B}
\end{pmatrix}.
\end{equation}
At fixed masses, these two results give the transformation of the coordinates of $B_1,B_2$ relative to $\boldsymbol A$. Indeed, inverting \cref{app_ideal_frame_QRFT:B|A_to_2_map} gives
\begin{equation}
\begin{aligned}
    \widehat x_{B_1|A_1}
    &=\widehat x_{B_L|\boldsymbol A}+\widehat x_{B_R|\boldsymbol A}\;,
    &\qquad
    \widehat x_{B_2|A_1}
    &=\widehat x_{B_L|\boldsymbol A} -\frac{m_{B_1}}{m_{B_2}}\widehat x_{B_R|\boldsymbol A}\;,\\
    \widehat p_{B_1|A_2}
    &=\frac{m_{B_1}}{m_B}\widehat p_{B_L|\boldsymbol A} +\frac{m_{B_2}}{m_B}\widehat p_{B_R|\boldsymbol A}\;,
    &
    \widehat p_{B_2|A_2}
    &=\frac{m_{B_2}}{m_B} \bigl(\widehat p_{B_L|\boldsymbol A}-\widehat p_{B_R|\boldsymbol A}\bigr)\;.
\end{aligned}
\end{equation}
Using $\widehat x_{B_{L(R)}|\boldsymbol A} =-\widehat k_{B_{L(R)}|\boldsymbol A}/m_B$ in \cref{app_QRFT_ideal:right-regular-subsystem,app_QRFT_ideal:left-regular-subsystem}, the extra-particle and spectator terms cancel in the sum of the two positions and in the difference of the two momenta. Hence $\widehat x_{B_1|A_1}\mapsto-\widehat x_{A_1|B_1}$ and $\widehat p_{B_2|A_2}\mapsto -(m_{B_2}/m_{A_2})\widehat p_{A_2|B_2}$. For the remaining two rows, it is useful to expand the extra-particle coordinates in the $\boldsymbol B$-chart. With $M=m_A+m_B+\sum_i m_i$, their definitions give
\begin{equation}
    \begin{gathered}
         -M\widehat x_{CM|B_1}^{(M)} =m_{B_2}\widehat x_{B_2|B_1} +m_{A_1}\widehat x_{A_1|B_1} +m_{A_2}\widehat x_{A_2|B_1}+\sum_i m_i\widehat x_{i|B_1}\;,\\
    \widehat p_{CM|B_2}^{(M)}=\widehat p_{B_1|B_2}+\widehat p_{A_1|B_2}+\widehat p_{A_2|B_2}+\sum_i\widehat p_{i|B_2}\;.
    \end{gathered}
\end{equation}
Solving the first identity for $\widehat x_{B_2|B_1}$ and subtracting $\widehat x_{A_1|B_1}$ gives the image of $\widehat x_{B_2|A_1}$. Similarly, solving the second for $\widehat p_{B_1|B_2}$ and subtracting $(m_{B_1}/m_{A_2})\widehat p_{A_2|B_2}$ gives the image of $\widehat p_{B_1|A_2}$. Collecting the four rows, we obtain
\begin{equation}\label{app_QRFT_ideal:constituent-chart}
\widehat S_{\boldsymbol A\to\boldsymbol B}^{(M)}\,\vcentcolon
\begin{pmatrix}
    \widehat x_{B_1|A_1}\\[1mm]
    \widehat p_{B_1|A_2}\\[1mm]
    \widehat x_{B_2|A_1}\\[1mm]
    \widehat p_{B_2|A_2}
\end{pmatrix}
\mapsto
\begin{pmatrix}
    -\widehat x_{A_1|B_1}\\[2mm]
    \displaystyle
    \widehat p_{CM|B_2}^{(M)} -\sum_i\widehat p_{i|B_2} -\left(1+\frac{m_{B_1}}{m_{A_2}}\right)\widehat p_{A_2|B_2}
    -\widehat p_{A_1|B_2}\\[3mm]
    \displaystyle
    -\frac{M}{m_{B_2}}\widehat x_{CM|B_1}^{(M)} -\sum_i\frac{m_i}{m_{B_2}}\widehat x_{i|B_1} -\left(1+\frac{m_{A_1}}{m_{B_2}}\right)\widehat x_{A_1|B_1} -\frac{m_{A_2}}{m_{B_2}}\widehat x_{A_2|B_1}\\[3mm]
    \displaystyle
    -\frac{m_{B_2}}{m_{A_2}}\widehat p_{A_2|B_2}
\end{pmatrix}\;.
\end{equation}
Together with the particle and extra-particle rows of \cref{app_QRFT_ideal:system+extra-particle}, this recovers the relational chart of \cref{Galilei_eq:two_particles_passive_QRFT_action}. The QRFT acts trivially on the global centre of mass factor, leaving $\widehat x_{CM}^{(M)}$, $\widehat p_{CM}^{(M)}$ and $M$ invariant.

\begin{proof}[Proof of \cref{app_QRFT_ideal:right-regular-subsystem}]
Let $g=(\phi,a,b)$. Inserting the active part $\widehat C_{\boldsymbol A\to\boldsymbol B}$ of \cref{eq:app_active_QRFT_general} on both sides of $\widehat U_{B_R|\boldsymbol A}(g)$ gives the frame matrix element ${}_{\boldsymbol B|\boldsymbol A}\!\bra h \widehat U_{B_R|\boldsymbol A}(g)\ket{h^\prime }_{\boldsymbol B|\boldsymbol A}$. Since the right action maps $\ket{h^\prime }_{\boldsymbol B|\boldsymbol A}$ to $\ket{h^\prime g^{-1}}_{\boldsymbol B|\boldsymbol A}$, orthogonality fixes $h^\prime =hg$. Thus
\begin{equation}
    \widehat C_{\boldsymbol A\to\boldsymbol B} \widehat U_{B_R|\boldsymbol A}(g) \widehat C_{\boldsymbol A\to\boldsymbol B}^{\dagger} =\int_G\dd\mu(h)\,\ketbra{h}{hg}_{\boldsymbol B|\boldsymbol A}\otimes\widehat W^\dagger(h)\widehat W(hg)\;.
\end{equation}
The parity swap maps $\ketbra{h}{hg}_{\boldsymbol B|\boldsymbol A}$ to $\ketbra{h^{-1}}{g^{-1}h^{-1}}_{\boldsymbol A|\boldsymbol B} =\ketbra{h^{-1}}{h^{-1}}_{\boldsymbol A|\boldsymbol B} \widehat U_{A_L|\boldsymbol B}(g)$. Writing $\widehat W_{\boldsymbol B}(g) =\widehat U_{CM|\boldsymbol B}(g) \otimes\bigotimes_i\widehat U_{i|\boldsymbol B}^{(m_i)}(g)$ yields
\begin{equation}
    \begin{aligned}
        \widehat S_{\boldsymbol A\to\boldsymbol B}\widehat U_{B_R|\boldsymbol A}(g)\widehat S_{\boldsymbol A\to\boldsymbol B}^{\dagger} &=\bigg( \int_G\dd\mu(h)\,\ketbra{h}{h}_{\boldsymbol A|\boldsymbol B} \otimes\widehat W_{\boldsymbol B}(h) W_{\boldsymbol B}(g)\widehat W_{\boldsymbol B}^\dagger(h)\bigg)\widehat U_{A_L|\boldsymbol B}(g)\\
        &=\widehat U_{A_L|\boldsymbol B}(g)\otimes\widehat U_{CM|\boldsymbol B}(g)\bigotimes_i\widehat U_{i|\boldsymbol B}^{(m_i)}(g)\;. 
    \end{aligned}
\end{equation}
where we used the results of \cref{app:reg-rep_relativization-map} for the relativisation. Reading off the generators recovers \cref{app_QRFT_ideal:right-regular-subsystem}.
\end{proof}

\begin{proof}[Proof of \cref{app_QRFT_ideal:left-regular-subsystem}]
Following the same steps leads to
\begin{equation}
    \begin{aligned}
        \widehat S_{\boldsymbol A\to\boldsymbol B} \widehat U_{B_L|\boldsymbol A}(g) \widehat S_{\boldsymbol A\to\boldsymbol B}^{\dagger} &= \left(\int_G\dd\mu(h)\,\ketbra{h}{h}_{\boldsymbol A|\boldsymbol B} \otimes\widehat W_{\boldsymbol B}(h) \widehat W_{\boldsymbol B}^\dagger(g) \widehat W_{\boldsymbol B}^\dagger(h)\right)\widehat U_{A_R|\boldsymbol B}(g)\\
        &= \widehat U_{A_L|\boldsymbol B}^{(m_A)}(0,\lambda d) \otimes\widehat U_{A_R|\boldsymbol B}^{(m_A)} \bigl(\phi,(1+\lambda)d\bigr) \otimes\widehat W_{\boldsymbol B}^{\dagger}(\phi,d)\;.
    \end{aligned}
\end{equation}
where $d=(a,b)$, $\lambda=m_W/m_A$, the central phase is $e^{-i(m_A+m_W)\phi/\hbar}=e^{im_B\phi/\hbar}$, and for the second line we used the results of \cref{app_rel_map:weyl_operator_system}. Expanding the three factors, the translation generator is $\lambda\widehat p_{A_L|\boldsymbol B}  -(1+\lambda)\widehat p_{A_R|\boldsymbol B}-\widehat p_{W_{\boldsymbol B}}$, and the boost generator is $\lambda\widehat k_{A_L|\boldsymbol B} +(1+\lambda)\widehat k_{A_R|\boldsymbol B}-\widehat k_{W_{\boldsymbol B}}$, with $\widehat p_{W_{\boldsymbol B}},\widehat k_{W_{\boldsymbol B}}$. Substituting $\lambda=-(1+m_B/m_A)$ and the generators of \cref{app_QRFT_ideal:W-generators} gives \cref{app_QRFT_ideal:left-regular-subsystem}.
\end{proof}

\section{Single particle QRF}\label[appendix]{app:single-particle}

In this appendix, we give the details of the construction of the single particle perspective in \cref{sec:bounded-frames}.

\subsection{POVM and dilation into an ideal frame}\label[appendix]{app:single-particle-dilation}

In \cref{bounded_frame_eq:POVM_rank1} we give the general form of a rank-one POVM in terms of its seed state at a fixed mass $\ket{m_A;\psi}_A$, namely $\widehat{\Gamma}_A = \ketbra{\psi}{\psi}$ with
\begin{equation}
    \ket{\psi}_A =\int^\oplus_{\sigma_A}\dd{m_A}\,\sqrt{|m_A|} \ket{m_A;\psi}_A = \int^\oplus_{\sigma_A}\dd{m_A}\,\sqrt{|m_A|}
    \int\dd{x}\,
    \psi(m_A;x)\ket{m_A;x}_A\;,
\end{equation}
where $\psi(m_A, x)$ is a function with vanishing position and momentum expectation values. A natural choice is a Gaussian state minimising the uncertainty relations between position and velocity of \cref{eqref:x-v-uncertainty-principle}. Denoting with $ \widehat{U}_A^{(m_A)}(0,x,v) \ket{m_A;\psi}_A \coloneq\ket{m_A;x,v}_A$ a Galilei transformation at fixed mass, they read ~\cite{Zych-MUS-states}
\begin{equation}
    \ket{m_A;x,v}_A =(\pi\hbar m_A\Omega_A)^{-1/4} \int\dd p\, \exp\!\left[ -\frac{(p-m_Av)^2}{2m_A\hbar\Omega_A} -\frac{i}{\hbar}\left(p-\frac{m_Av}{2}\right)x \right]\ket{m_A;p}_A\;,
    \label{non_ideal_eq:MUS_config_space}
\end{equation}
where $\Omega_A>0$ is a free parameter with the dimension of a frequency that sets the initial spread in position and velocity 
\begin{equation}
    \Delta_\psi\widehat x_A^{(m_A)} =\sqrt{\frac{\hbar}{2m_A\Omega_A}}\;, \;\; \Delta_\psi\widehat v_A^{(m_A)} =\sqrt{\frac{\hbar\Omega_A}{2m_A}}\;.
    \label{eq_app:gaussian-seed-variances}
\end{equation}
Their product saturates the bound $\hbar/(2m_A)$. Taking the overlap of two such states gives
\begin{equation}
    \left|\braket{m_A;x,v}{m_A;x^\prime ,v^\prime }_A\right| =\exp\!\left[ -\frac{m_A\Omega_A}{4\hbar}(x-x^\prime )^2 -\frac{m_A}{4\hbar\Omega_A}(v-v^\prime )^2\right]\;.
\end{equation}
For fixed $\Omega_A$, both this overlap and the spreads vanish in the limit of a very large mass $m_A\to\infty$, so the particle provides an increasingly sharp reference for both position and velocity.

The seed state of this POVM enters in the definition of the dilation into an ideal frame. In \cref{sec:bounded-frames} we identify the single particle $A$ with the centre of mass of a two-particle frame $\boldsymbol{A}$ by means of a covariant dilation $\widehat{E}_{A\to\boldsymbol{A}}:\mathcal{H}_A\to\mathcal{H}_{\boldsymbol{A}}$, defined as
\begin{equation}
    \widehat{E}_{A\to\boldsymbol{A}} = \int^\oplus_{\sigma_A}\dd{m_A} \int\dd{x}\, \ket{x}_{A_L}^{(m_A)} \otimes\ket{\overline{\psi}}_{A_R}^{(m_A)} \bra{x}_A\;,
    \label{eq_app:covariant-dilation}
\end{equation}
where $\ket{m_A;\overline\psi}_{A_R}$ is defined by $\overline{\psi}(m_A;p)=\braket{m_A;p}{m_A;\psi}_A$. On each mass-sector, this isometry identifies $A$ with $A_L$ and supplies the relational degrees of freedom $A_R$ in a state fixed by the orientation POVM. Indeed, it is easy to check that $\widehat{E}_{A\to\boldsymbol{A}}^{\,\dagger}\widehat{E}_{A\to\boldsymbol{A}} = \mathbb I$ while its image is defined by the projector
\begin{equation}
     \widehat{\pi}_{A_R} \coloneq \widehat{E}_{A\to\boldsymbol{A}} \widehat{E}_{A\to\boldsymbol{A}}^{\,\dagger} = \int^\oplus_{\sigma_A}\dd{m_A}\, \qty( \mathbb{I}_{A_L}^{(m_A)} \otimes \ketbra{\overline{\psi}}{\overline{\psi}}_{A_R}^{(m_A)})\;.
        \label{eq_app:isometry-projector}
\end{equation}
Denoting with $S$ all other particles, its action on states and observables (those preserving the frame's mass sectors, $\widehat O_{AS} =\int_{\sigma_A}^{\oplus}\dd m_A\,\widehat O_{AS}^{(m_A)}$) reads
\begin{equation}\label{eq:embedding-action-state-galilei}
    \begin{gathered}
             \widehat{E}_{A \to {\boldsymbol A}}\, \ket{\phi}_{A,S} = \int^{\oplus }_{\sigma_A} \dd{m_A} \, \bigg(\ket{\phi}_{A_L,S}^{(m_A)} \otimes \ket{\overline{\psi}}_{A_R}^{(m_A)}\bigg)\;,\\
      \widehat{E}_{A \to {\boldsymbol A}} \big( \widehat{O}_{A,S}\big) = \int^{\oplus }_{\sigma_A} \dd{m_A}\, \bigg( \widehat{O}_{A_LS}^{(m_A)} \, \otimes \,\ketbra{\overline{\psi}}{\overline{\psi}}_{A_R}^{(m_A)} \bigg) = \int^{\oplus }_{\sigma_A} \dd{m_A}  \, \pi_{A_R}^{(m_A)} \, \big( \mathbb{I}_{A_R} \otimes \widehat{O}_{A_LS}^{(m_A)} \big)\;,
    \end{gathered}
\end{equation}
where $\pi_{A_R}^{\psi, m_A}$ is the projector of \cref{eq_app:isometry-projector} at a fixed mass sector. In words, this isometry formally enlarges the Hilbert space by supplying the missing degrees of freedom and, eventually, the missing charges (mass-sectors). Importantly, this does not introduce physical degrees of freedom or mass-eigenvalues since (i) the charges(masses) $m_A \in \sigma_A$ are only those already present in the non-ideal frame (ii) the additional d.o.f. $A_R$, is projected to a one-dimensional subspace $\operatorname{span}\{\ket{m_A;\overline{\psi}}_{A_R}\}\simeq\mathbb C$, $\forall m_A \in \sigma_A$.

\subsection{Relativisation}\label[appendix]{app:single-particle-relativisation}

On each mass sector, $A_L$ and $A_R$ describe the centre-of-mass and internal degrees of freedom of the two-particle frame, respectively (see \cref{app:reg-rep_2-particles}). Writing $g=(\theta,x,v)$ and using ${}_{A_R}\braket{\overline\psi}{m_A;p}_{A_R}=\psi_{m_A}(p)$ within each sector, we obtain
\begin{equation}
    \widehat E_{A\to\boldsymbol A}^{\,\dagger}\ket{g}_{\boldsymbol A} =\int_{\sigma_A}^{\oplus}\dd{m_A}\,\sqrt{|m_A|} \int\dd p\,\psi_{m_A}(p)\, \widehat U_A^{(m_A)}(g)\ket{m_A;p}_A =\widehat U_A(g)\ket{\psi}_A \;,
      \label{eq_app:inverse-isometry-configuration-state}
\end{equation}
where $\ket{\psi}_A =\int^\oplus_{\sigma_A}\dd{m_A}\,\sqrt{|m_A|} \ket{m_A;\psi}_A$ is the mass-weighted seed. Hence the ideal configuration PVM compresses to the covariant orientation POVM of $A$,
\begin{equation}
    \widehat E_{A\to\boldsymbol A}^{\,\dagger} \ketbra{g}{g}_{\boldsymbol A} \widehat E_{A\to\boldsymbol A} =\widehat U_A(g)\ketbra{\psi}{\psi}_A\widehat U_A^\dagger(g) =\widehat\Gamma_A(g)\;.
\end{equation}
This suggests defining a relativisation map for the non-ideal frame $A$ as a Stinespring compression of the unitary relativisation map defined for the ideal case $\boldsymbol{A}$, explicitly
\begin{equation}
    \mathfrak{R}_A\qty[\widehat{O}_{A_LS}] \coloneq \widehat E_{A\to\boldsymbol{A}}^{\,\dagger} \bigg( \widehat{R}_{\boldsymbol{A}} \big( \mathbb{I}_{A_R}\otimes\widehat{O}_{A_LS}\big)\widehat{R}_{\boldsymbol{A}}^{\,\dagger}\bigg)\;\widehat E_{A\to\boldsymbol{A}}\;.
\end{equation}
Using \cref{eq_app:inverse-isometry-configuration-state} and the relativisation map of \cref{app_reg_rep_eq:relativization_map} we find
\begin{equation}
     \mathfrak{R}_A\qty[\widehat{O}_{A_LS}] =\int \dd{g}\, \dd{g^\prime }\,\,\big(\ketbra{\psi(g)}{g}_{\boldsymbol{A}} \otimes \widehat{U}_S(g)  \big)  \big(\mathbb{I}_{A_R}\otimes\widehat{O}_{A_LS}\big)\big(\ketbra{g^\prime }{\psi(g^\prime )}_{A} \otimes \widehat{U}^\dagger_S(g^\prime )\big)\;,
\end{equation}
where $\widehat{U}_S(g) \equiv \otimes_{i\neq A} \widehat{U}_i(g)$. We see immediately that if $\widehat{O}_{A_LS} \equiv \mathbb{I}_{A} \otimes\widehat{O}_S$ then the orthogonality of the configuration states $\braket{g}{g^\prime }_{\boldsymbol{A}} = \delta(g^{-1}g^\prime )$ gives 
\begin{equation}
     \mathfrak{R}_A\qty[\widehat{O}_{S}] =\int \dd{g} \,\ketbra{\psi(g)}{\psi(g)}_{A} \otimes \widehat{U}_S(g)\, \widehat{O}_{S}\,\widehat{U}^\dagger_S(g)\;,  
\label{eq_app:non-ideal-relativisation-S}
\end{equation}
which is the standard relativisation map with a covariant, rank-one POVM $\widehat{\Gamma}_A(g) = \ketbra{\psi(g)}{\psi(g)}_{A}$ \cite{Bartlett2009BoundedQRF, QRF-Loveridge}. However, differently to the standard map, the map we defined also acts non-trivially on the frame's degrees of freedom. In particular, taking $\widehat{O}_{A_LS} \equiv \widehat{U}_A(h) \otimes\mathbb{I}_{S}$ gives
\begin{equation}
    \begin{aligned}
        \mathfrak{R}_A\qty[\widehat{U}_{A_L}(h)] &=\int \dd{g}\, \dd{g^\prime }\,\,\big(\ketbra{\psi(g)}{g}_{\boldsymbol{A}} \otimes \widehat{U}_S(g)  \big)  \big(
        \mathbb{I}_{A_R}\otimes\widehat{U}_{A_L}(h) \otimes \mathbb{I}_S\big)\big(\ketbra{g^\prime }{\psi(g^\prime )}_{A} \otimes \widehat{U}_S(g^\prime )  \big) \\
        &=\int \dd{g} \ketbra{\psi(hg)}{\psi(g)} \,\,\otimes \,\,\widehat{U}_S(hg)\widehat{U}^\dagger_S(g) = \widehat{U}_A(h) \otimes\widehat{U}_S(h)\;.
    \end{aligned}
\end{equation}
Therefore, $\mathfrak{R}_A$ maps the generators of local transformations in A $(\widehat{m}_A, \widehat{p}_A,\widehat{k}_A)$ to the generators of global transformations, \emph{i.e.} total mass, momentum, and boost generators $(\widehat{m}_A+\widehat m_S, \widehat{p}_A+\widehat{p}_S,\widehat{k}_A+\widehat{k}_S)$.

\paragraph*{Relational system observables.}
We compute the action of $\mathfrak R_A$ of \cref{eq_app:non-ideal-relativisation-S} on the Weyl operators of each particle $i\neq A$,
\begin{equation}
   \widehat U_i(\phi,a,b) =e^{i m_i\phi/\hbar} e^{-\frac{i}{\hbar}(a\widehat p_i-m_i b\widehat x_i)}\;, \;\;  \widehat U_i(\theta,x,v)\widehat U_i(\phi,a,b) \widehat U_i^\dagger(\theta,x,v) = e^{\frac{i m_i}{\hbar}(av-bx)} \widehat U_i(\phi,a,b)\;.
\end{equation}
Since the phase here is independent of $\theta$, the only dependence on the central parameter comes from the orientation POVM. Expanding the seed state $\ket{\psi}_A=\int_{\sigma_A}^{\oplus}\dd m_A\,\sqrt{|m_A|}\ket{m_A;\psi}_A$ over mass sectors, we obtain
\begin{align}
    \int\dd\theta\,\ketbra{\psi(g)}{\psi(g)}_A &=\int_{\sigma_A}\dd m_A\,\dd m_A'\, \sqrt{|m_A m_A'|}\, \underbrace{\int\dd\theta\, e^{\frac{i}{\hbar}(m_A-m_A')\theta}}_{\displaystyle 2\pi\hbar\,\delta(m_A-m_A')} \nonumber\\
    &\times \widehat U_A^{(m_A)}(0,x,v) \ket{m_A;\psi}_A\,{}_A\!\bra{m_A';\psi} \widehat U_A^{(m_A')\dagger}(0,x,v) \nonumber\\
    &=2\pi\hbar\int_{\sigma_A}^{\oplus}\dd m_A\,|m_A|\, \widehat U_A^{(m_A)}(0,x,v) \ketbra{m_A;\psi}{m_A;\psi}_A\widehat U_A^{(m_A)\dagger}(0,x,v)\;.
\end{align}
Substituting back into \cref{eq_app:non-ideal-relativisation-S} yields
\begin{equation}
    \mathfrak R_A\qty[\widehat U_i(\phi,a,b)]= \int_{\sigma_A}^{\oplus}\dd m_A\, \Bigg[ \frac{|m_A|}{2\pi\hbar} \int\dd x\,\dd v\, e^{\frac{i m_i}{\hbar}(av-bx)} \widehat U_A^{(m_A)}(0,x,v)\,\ketbra{m_A;\psi}{m_A;\psi}_A\,\widehat U_A^{(m_A)\dagger}(0,x,v)\Bigg]\otimes\widehat U_i(\phi,a,b)\;.
    \label{eq_app:relational-Weyl-integral}
\end{equation}
Here the factor $|m_A|$ comes from the seed $\ket{\psi}_A =\int^\oplus_{\sigma_A}\dd{m_A}\,\sqrt{|m_A|} \ket{m_A;\psi}_A$. To evaluate the remaining integral, we use the Weyl expansion of the seed projector,
\begin{equation}
    \ketbra{m_A;\psi}{m_A;\psi}_A = \frac{|m_A|}{2\pi\hbar} \int\dd a^\prime \,\dd b^\prime \, \chi_{\psi,A}^{(m_A)}(a^\prime ,b^\prime )\, \widehat U_A^{(m_A)\dagger}(0,a^\prime ,b^\prime )\;,\;\;\chi_{\psi,A}^{(m_A)}(a^\prime ,b^\prime )\coloneq\bra{m_A;\psi}\widehat U_A^{(m_A)}(0,a^\prime ,b^\prime )\ket{m_A;\psi}_A\;.
\end{equation}
Conjugation of
$\widehat U_A^{(m_A)\dagger}(0,a^\prime ,b^\prime )$ by $\widehat U_A^{(m_A)}(0,x,v)$ gives the phase $e^{\frac{i m_A}{\hbar}(b^\prime x-a^\prime v)}$. Thus, setting $\alpha_i:=m_i/m_A$, the integrations over $x$ and $v$ in \cref{eq_app:relational-Weyl-integral} reduce to
\begin{equation}
    \left(\frac{|m_A|}{2\pi\hbar}\right)^2 \int\dd x\,\dd v\, \exp\!\qty[\frac{i}{\hbar}\qty((m_A b^\prime -m_i b)x+(m_i a-m_A a^\prime )v)]=\delta(a^\prime -\alpha_i a)\,\delta(b^\prime -\alpha_i b)\;.
\end{equation}
Substituting back gives
\begin{align}
    \mathfrak R_A\qty[\widehat U_i(\phi,a,b)]
    &= \int_{\sigma_A}^{\oplus}\dd m_A\, \chi_{\psi,A}^{(m_A)}(\alpha_i a,\alpha_i b)\, \widehat U_A^{(m_A)\dagger}(0,\alpha_i a,\alpha_i b) \otimes\widehat U_i(\phi,a,b)= \nonumber\\
    &=\int_{\sigma_A}^{\oplus}\dd m_A\,\chi_{\psi,A}^{(m_A)}(\alpha_i a,\alpha_i b)\,\exp\!\qty[\frac{i m_i\phi}{\hbar}-\frac{i}{\hbar}\qty(a\widehat p_{i|A}^{(m_A)}-m_i b\widehat x_{i|A}^{(m_A)})]\;,
    \label{eq_app:relational-system-Weyl}
\end{align}
where
\begin{equation}
    \widehat x_{i|A}^{(m_A)} \coloneq\widehat x_i-\widehat x_A^{(m_A)}\;,\;\; \widehat p_{i|A}^{(m_A)}\coloneq\widehat p_i-\frac{m_i}{m_A}\widehat p_A^{(m_A)}\;.
\end{equation}
This recovers \cref{eq:non-ideal-rel-map-Weyl}. Since $\chi_{\psi,A}^{(m_A)}(0,0)=1$ and the characteristic function is continuous, it is non-zero near the origin. The relativised Weyl operators therefore generate $\langle\mathfrak R_A^{(m_A)}[\mathcal A_i]\rangle =\langle\widehat x_{i|A}^{(m_A)}, \widehat p_{i|A}^{(m_A)}\rangle$, while the characteristic function retains the finite resolution of the orientation POVM. For the centred Gaussian seed of \cref{non_ideal_eq:MUS_config_space}, with $m_A>0$, it reads
\begin{equation}
    \chi_{\psi,A}^{(m_A)}(\alpha_i a,\alpha_i b) = \exp\!\qty[-\frac{m_i^2}{2\hbar^2}\qty(a^2\Delta_\psi^2\widehat v_A^{(m_A)}+b^2\Delta_\psi^2\widehat x_A^{(m_A)})]\;.
\end{equation}
Differentiating \cref{eq_app:relational-system-Weyl} at the origin yields the first moments $\mathfrak R_A^{(m_A)}[\widehat x_i] =\widehat x_{i|A}^{(m_A)}$ and $\mathfrak R_A^{(m_A)}[\widehat p_i] =\widehat p_{i|A}^{(m_A)}$, while the second moments inherit the noise from the seed variances of \cref{eq_app:gaussian-seed-variances}:
\begin{equation}
    \mathfrak{R}_A^{(m_A)}[\widehat{x}_i^{\,2}] = \big(\widehat{x}_{i|A}^{\,(m_A)}\big)^2 +\Delta_\psi^2\widehat{x}_A^{\,(m_A)}\,\mathbb{I}\;,\;\;\mathfrak{R}_A^{(m_A)}[\widehat{p}_i^{\,2}] = \big(\widehat{p}_{i|A}^{\,(m_A)}\big)^2 +m_i^2\Delta_\psi^2\widehat{v}_A^{\,(m_A)}\,\mathbb{I}\;.
\end{equation}

\subsection{Embedding}\label[appendix]{app:single-particle-embedding} 

Here, we establish the equivalence between the dilation defined in \ref{sec:bounded-frames-dilation} and the embedding introduced in ref. \cite{EstebanBoundedQRF}, which is reviewed in \cref{app:weak-approach}. For this purpose, 
we express the dilation of \cref{eq_app:covariant-dilation} in the group basis. \Cref{eq_app:inverse-isometry-configuration-state} gives ${}_{\boldsymbol A}\bra{g}\widehat E_{A\to\boldsymbol A} = {}_A\bra{\psi}\widehat U_A^\dagger(g)$ so that, inserting the resolution of the identity in the group basis, yields
\begin{equation}
    \widehat E_{A\to\boldsymbol A} = \int_G \dd\mu(g)\,\ket{g}_{\boldsymbol A}\,\prescript{}{A}{\bra{\psi}\widehat U_A^\dagger(g)}\;.
    \label{eq_app:embedding-correspondance}
\end{equation}
Similarly, we can express the projector in \cref{eq_app:isometry-projector} in the group basis. For this, we use the representation of density matrix in terms of Weyl operators, that in this case reads
\begin{equation}
    \ketbra{m_A; \overline{\psi}}{m_A; \overline{\psi}}_{A_R} =\int \dd{\mu(m_A;x,v)}\, \bra{m_A; \overline{\psi}} U_{A_R}^{(m_A),\dagger}(0,x,v)\ket{m_A; \overline{\psi}}\, U_{A_R}^{(m_A)}(0,x,v)\;,
\end{equation}
where $\dd{\mu(m_A;x,v)} = (m_A/2\pi\hbar)\, \dd{x}\,\dd{v}$. Then, observing that 
\begin{equation}
    \mel{m_A; \overline{\psi}}{\widehat{U}_{R_A}^{\,(m_A),\dagger}(x,v)}{m_A; \overline{\psi}} = \mel{m_A; \psi}{\widehat{U}_{A}^{\,(m_A)}(0,x,v)}{m_A; \psi} = \chi_{\psi,A}^{(m_A)}\;,
\end{equation}
we get
\begin{equation}
    \widehat{\pi}_{A_R} =  \int \dd{\mu(\theta,x,v)} \, \mel{\psi}{\widehat{U}_A(\theta,x,v)}{\psi}_A\, \widehat{U}_{A_R}(\theta,x,v)\;, 
    \label{eq_app:isometry-projector-group-basis}
\end{equation}
where we used $\widehat{U}_{A_R}(\theta,x,v) = \int^\oplus_{\mathbb{R}} \dd{m_A}\, e^{-\frac{i}{\hbar}\theta m_A}\,\widehat{U}_{A_R}^{(m_A)}(x,v)$ and $\widehat{U}_A(\theta,x,v) = \int_{\sigma_A}^\oplus \dd{m_A} \, e^{\frac{i}{\hbar}\theta m_A}\, \widehat{U}_A(0,x,v)$, so that the integration over $\theta$ identifies the two masses and restricts the direct integral to $\sigma_A$. Starting from the physical identification of the single particle with the centre of mass of an ideal two-particle frame, \cref{eq_app:embedding-correspondance,eq_app:isometry-projector-group-basis} recover the embedding introduced in ref.~\cite{EstebanBoundedQRF} and the projector onto its image (see \cref{app:weak-approach}).

\subsection{Sharp and relativised position measurements}\label[appendix]{app:PVM-vs-POVM}

We now prove \cref{eq:char_funct_rel_pos} of the main text. We work in a fixed mass sector $m_A$ and write $\widehat{x}_{i|A}=\widehat{x}_i-\widehat{x}_A$. We use the Fourier representation of the spectral density, in particular
\begin{equation}
    \ketbra{m_i;x}{m_i;x}_i = \frac{m_i}{2\pi\hbar}\int \dd{v}  \exp\{{-i m_iv(\widehat{x}_i-x)}\} = \frac{m_i}{2\pi\hbar}\int \dd{v}\,  \widehat{U}_i^{(m_i)}(0,v,0)\;.
\end{equation}
Using \cref{eq_app:relational-Weyl-integral}, we find
\begin{equation}
    \mathfrak{R}_A\big[\ketbra{x}{x}_i\big]=\frac{m_i}{2\pi\hbar}\int\dd b\,e^{i m_i b x/\hbar}\, \mathfrak{R}_A\big[e^{-i m_i b\widehat{x}_i/\hbar}\big]=\frac{m_i}{2\pi\hbar}\int\dd b\,e^{i m_i b(x-\widehat{x}_{i|A})/\hbar}\,
      \chi_A^{(m_A)}(0,-m_i b/m_A)\;.
\end{equation}
For a pure boost, the characteristic function of the seed is
\begin{equation}
    \chi_A^{(m_A)}(0,-m_i b/m_A) =\bra{\psi}e^{-i m_i b\widehat{x}_A/\hbar}\ket{\psi} =\int\dd y\,|\psi_{m_A}(y)|^2 e^{-i m_i b y/\hbar}\;,
\end{equation}
where $\psi_{m_A}(y)$ is the position wave-function of the normalised seed. We can then identify the noise density in \cref{eq:char_funct_rel_pos} with the seed's position distribution,
\begin{equation}
    \mu_A^{\mathrm{x}}(y)=\frac{m_i}{2\pi\hbar}\int\dd b\,e^{i m_i b y/\hbar}\chi_A^{(m_A)}(0,-m_i b/m_A)=|\psi_{m_A}(y)|^2\;.
\end{equation}
Substitution gives
\begin{equation}
    \mathfrak{R}_A\big[\ketbra{x}{x}_i\big]=\int\dd y\,\mu_A^{\mathrm{x}}(y)\,\delta\big(\widehat{x}_{i|A}-(x-y)\big)\;, \;\;   \delta\big(\widehat{x}_{i|A}-(x-y)\big)=\frac{m_i}{2\pi\hbar}\int_{\mathbb R}\dd b\,e^{i m_i b(x-y)/\hbar}\,e^{-i m_i b\widehat{x}_{i|A}/\hbar}\;. 
\end{equation}
Here $\delta\big(\widehat{x}_{i|A}-(x-y)\big)$ is the spectral density of $\widehat{x}_{i|A}$ evaluated at $x-y$. Thus, for any state $\widehat{\rho}$, the outcome distribution of the relativised POVM is the convolution of the spectral distribution of $\widehat{x}_{i|A}$ in $\widehat{\rho}$ with the fixed probability density $\mu_A^{\mathrm{x}}$. The variance of the convolution is the sum of the two variances
\begin{equation}
    \operatorname{Var}_{\widehat{\rho}}\big(\mathfrak{R}_A\big[\ketbra{x}{x}_i\big]\big) =\operatorname{Var}_{\widehat{\rho}}(\widehat{x}_{i|A}) +\operatorname{Var}(\mu_A^{\mathrm{x}})\;, \;\;\operatorname{Var}(\mu_A^{\mathrm{x}}) =\Delta_\psi^2\widehat{x}_A\;, 
\end{equation}
where $\operatorname{Var}(\mu_A^{\mathrm{x}})$ is fixed by the seed $\psi$ of the orientation POVM and is independent of the state $\widehat{\rho}$. 

\subsection{Realising the single-particle perspective}
\label[appendix]{app:single-particle-jump}
We can now give the derivations underlying the construction of the single-particle perspective in \cref{sec:bounded-frames}. Let $\boldsymbol A=(A_1,A_2)$ denote the ideal frame into which $A$ is embedded, with $A_L$ its centre of mass and $A_R$ its internal degree of freedom. Composing the embedding with the ideal jump gives
\begin{equation}
    \widehat V_A=\widehat V_{\boldsymbol A}\bigl(\widehat E_{A\to\boldsymbol A}\otimes\mathbb I_S\bigr)\;,\;\;\widehat V_{\boldsymbol A}=\widehat F_{\boldsymbol A}\widehat R_{\boldsymbol A}^{\dagger}\;.
    \label{eq_app:jump-non-ideal-def}
\end{equation}
Since the embedding is isometric and the ideal jump is unitary, $\widehat V_A^\dagger\widehat V_A=\mathbb I_{AS}$, while
\begin{equation}
    \widehat V_A\widehat V_A^\dagger =\widehat V_{\boldsymbol A}\bigl(\widehat\pi_{A_R}\otimes\mathbb I_S\bigr)\widehat V_{\boldsymbol A}^\dagger =\vcentcolon \widehat\pi_{\boldsymbol{A}}\;.
    \label{eq_app:isometry-projector-image}
\end{equation}
Let $\widehat O_{AS} \in \mathcal{B}(\mathcal{H}_A \otimes \mathcal{H}_S)$ be an observable preserving the mass sectors. With the identity on $S$ implicit in $\widehat E_{A\to\boldsymbol A}$, the embedding gives $ \widehat E_{A\to\boldsymbol A}\widehat O_{AS}\widehat E_{A\to\boldsymbol A}^\dagger =\bigl(\mathbb I_{A_R}\otimes\widehat O_{A_LS}\bigr) \bigl(\widehat\pi_{A_R}\otimes\mathbb I_S\bigr)$, where the two factors on the r.h.s. commute. It follows that
\begin{equation}
    \widehat V_A\widehat O_{AS}\widehat V_A^\dagger = \widehat V_{\boldsymbol A} \bigl(\mathbb I_{A_R}\otimes\widehat O_{A_LS}\bigr) \widehat V_{\boldsymbol A}^\dagger\,\widehat\pi_{\boldsymbol A}\;.
    \label{eq_app:single-particle-jump-from-ideal}
\end{equation}
Since the ideal jump $\widehat V_{\boldsymbol{A}}$ is unitary and preserves commutation relations, $\widehat\pi_{\boldsymbol A}$ can equivalently be placed on the left. For observables preserving the mass sectors, \cref{eq_app:single-particle-jump-from-ideal} gives the following expression for the jump:
\begin{equation}
    \mathcal{V}_A =\int_{\sigma_A}^{\oplus}\dd m_A\, \pi_{\boldsymbol A}^{(M)} \circ \mathrm V_{\boldsymbol A} \circ i_{A_R} \circ\mathrm{swap}(A\to A_L) \;,\;\; M=m_A+m_S\;.
    \label{eq_app:jump-as-ideal-jump}
\end{equation}
This expression makes explicit the steps of the jump into $A$'s perspective. First, $\mathrm{swap}(A\to A_L)$ identifies the particle with the centre of mass of the ideal frame, and $i_{A_R}\big[\widehat O\big]=\mathbb I_{A_R}\otimes\widehat O$ extends the observable so that it acts trivially on the frame's internal degree of freedom. Then $\mathrm V_{\boldsymbol A}=\mathrm F_{\boldsymbol A}\circ\mathrm R_{\boldsymbol A}^{\dagger}$ expresses the observable in the perspective of the ideal frame $\boldsymbol A$. Finally, $\pi_{\boldsymbol A}^{(M)}\big[\widehat X\big]=\widehat\pi_{\boldsymbol A}^{(M)}\widehat X\widehat\pi_{\boldsymbol A}^{(M)}$ restricts the observable to the “physical” subspace. We first derive the explicit form of $\widehat\pi_{\boldsymbol A}$, which clarifies what this “physical” subspace is, and then compute the action of $\mathrm V_A$ on the relational chart defining $A$'s perspective.

\subsubsection{Projector}\label[appendix]{app:single-particle-jump-projector}
Here, we compute the explicit form of the projector $\widehat\pi_{\boldsymbol A}$ of \cref{eq_app:isometry-projector-image}. We first show that
\begin{equation}
    \widehat V_{\boldsymbol A} \bigl(\widehat U_{A_R}(h)\otimes\mathbb I_S\bigr) \widehat V_{\boldsymbol A}^{\dagger} = \widehat U_{{CM}|\boldsymbol A}(h) \bigotimes_{j\neq A}\widehat U_{j|\boldsymbol A}(h)\;.
    \label{eq_app:jump-right-regular-action-mass-sector}
\end{equation}
Thus the ideal jump maps a local action on $A_R$ to a joint action on the extra-particle and system factors. We can directly extract what happens to the generators. With our convention for the right-regular action (see \cref{app:reg-rep}), we have
\begin{equation}
    \widehat V_{\boldsymbol A}\widehat k_{A_R}\widehat V_{\boldsymbol A}^{\dagger} =\widehat k_{{CM}|\boldsymbol A}+\widehat k_{S|\boldsymbol A}\;,\;\;\widehat V_{\boldsymbol A}\widehat p_{A_R}\widehat V_{\boldsymbol A}^{\dagger} =\widehat p_{{CM}|\boldsymbol A}-\widehat p_{S|\boldsymbol A}\;.
\end{equation}
In each mass sector, $\widehat k_{A_R}=-m_A\widehat x_{A_R}$, $\widehat k_{{CM}|\boldsymbol A}=-M\widehat x_{{CM}|\boldsymbol A}$ and $\widehat k_{S|\boldsymbol A}=-m_S\widehat x_{S|\boldsymbol A}$. The image of the auxiliary canonical pair is therefore the collective pair of \cref{eq:collective_mode_pi_A},
\begin{equation}
    \widehat x_{\pi_{\boldsymbol A}} =\frac{M}{m_A}\widehat x_{{CM}|\boldsymbol A} +\frac{m_S}{m_A}\widehat x_{S|\boldsymbol A}\;, \;\; \widehat p_{\pi_{\boldsymbol A}} =\widehat p_{{CM}|\boldsymbol A}-\widehat p_{S|\boldsymbol A}\;.
\end{equation}
This clarifies the physical meaning of $\widehat{\pi}_{\boldsymbol{A}}$: if $\widehat{\pi}_{A_R}$ fixes the auxiliary d.o.f. $A_R$ supplied by the embedding in the state $\ket{m_A;\overline{\psi}}_{A_R}$, then $\widehat{\pi}_{\boldsymbol{A}}$ fixes the collective mode $(\widehat x_{\pi_{\boldsymbol A}},\widehat p_{\pi_{\boldsymbol A}})$ in the same state. The mass of the collective mode follows from its generators. Since $\comm{\widehat{p}_{\pi_{\boldsymbol{A}}}}{\widehat{k}_{\pi_{\boldsymbol{A}}}}=i\hbar m_A\mathbb I$, within the total-mass sector $M$ the collective pair carries the mass $m_A=M-m_S$ of the original auxiliary mode. Accordingly, $\widehat\pi_{\boldsymbol A}^{(M)}$ fixes this mode in the seed state $\ket{m_A;\overline\psi}$.
\begin{proof}
First, from $\widehat R_{\boldsymbol A}=\int\dd\mu(g)\,\ketbra{g}{g}_{\boldsymbol A}\otimes\widehat U_S(g)$ we have 
\begin{equation}
    \widehat R_{\boldsymbol A}^{\dagger} \bigl(\widehat U_{A_R}(h)\otimes\mathbb I_S\bigr) \widehat R_{\boldsymbol A} = \int\dd\mu(g)\,\dd\mu(g^\prime )\, \ketbra{g}{g^\prime }_{\boldsymbol A}\, \prescript{}{\boldsymbol{A}}{\bra{g}}\widehat U_{A_R}(h)\ket{g^\prime }_{\boldsymbol A} \otimes\widehat U_S^\dagger(g)\widehat U_S(g^\prime )\;.
\end{equation}
Since $\widehat U_{A_R}(h)\ket{g^\prime }_{\boldsymbol A}=\ket{g^\prime h^{-1}}_{\boldsymbol A}$, the orthogonality of the configuration states fixes $g=g^\prime h^{-1}$. Performing the integral over $g$ and using the group composition law, we obtain
\begin{equation}
    \widehat R_{\boldsymbol A}^{\dagger} \bigl(\widehat U_{A_R}(h)\otimes\mathbb I_S\bigr) \widehat R_{\boldsymbol A}= \int\dd\mu(g^\prime )\,\ketbra{g^\prime h^{-1}}{g^\prime }_{\boldsymbol A} \otimes\widehat U_S^\dagger(g^\prime h^{-1})\widehat U_S(g^\prime )= \widehat U_{A_R}(h)\otimes\widehat U_S(h)\;,
\end{equation}
where we used $\widehat U_S^\dagger(g^\prime h^{-1})\widehat U_S(g^\prime )=\widehat U_S(h)$ and $\ket{g^\prime h^{-1}}_{\boldsymbol A} = U_{A_R}(h) \ket{g}_{\boldsymbol A}$. Applying the isomorphism $\widehat F_{\boldsymbol A}$ yields \cref{eq_app:jump-right-regular-action-mass-sector}.
\end{proof}
We now compute the explicit form of $\widehat{\pi}_{\boldsymbol{A}}$. Using the group-basis expression of the projector in \cref{eq_app:isometry-projector-group-basis},
\begin{equation}
    \widehat\pi_{A_R} =\int\dd\mu(h)\,
    \prescript{}{A}{\bra{\psi}}\widehat U_A(h)\ket{\psi}_A\,\widehat U_{A_R}(h)\;,
\end{equation}
\cref{eq_app:jump-right-regular-action-mass-sector} gives
\begin{equation}
    \widehat\pi_{\boldsymbol A}=\widehat V_{\boldsymbol A} \bigl(\widehat\pi_{A_R}\otimes\mathbb I_S\bigr) \widehat V_{\boldsymbol A}^{\dagger}=\int\dd\mu(h)\,\prescript{}{A}{\bra{\psi}}\widehat U_A(h)\ket{\psi}_A\,\widehat U_{{CM}|\boldsymbol A}(h) \bigotimes_{j\neq A}\widehat U_{j|\boldsymbol A}(h)\;.
    \label{eq_app:projector-after-ideal-jump}
\end{equation}
Now, write $h=(\theta,z)$, with $z=(x,v)$. Expanding the seed in mass sectors gives
\begin{equation}
    \prescript{}{A}{\bra{\psi}}\widehat U_A(\theta,z)\ket{\psi}_A =\int_{\sigma_A}\dd m_A\,|m_A|\,e^{i m_A\theta/\hbar}\, {}_A\bra{m_A;\psi}\widehat U^{(m_A)}_A(z)\ket{m_A;\psi}_A\;.
\end{equation}
The extra particle carries the right-regular action and thus contributes $e^{-iM\theta/\hbar}$, while the remaining particles contribute $e^{im_S\theta/\hbar}$, with $m_S=\sum_{j\neq A}m_j$. Using $\dd\mu(h)=\dd\theta\,\dd x\,\dd v/(2\pi\hbar)^2$, an integral over $\theta$ yields
\begin{equation}
    \int\frac{\dd\theta}{2\pi\hbar}\,e^{\frac{i}{\hbar}(m_A-M+m_S)\theta} =\delta(m_A-M+m_S)\;.
\end{equation}
Integrating over $m_A$ fixes $m_A=M-m_S$. Hence, with $\sigma_{AS}=\sigma_A+\sigma_S$, the projector reads
\begin{equation}
    \widehat\pi_{\boldsymbol A} =\int_{\sigma_{AS}}^\oplus\dd M\, \underbrace{\int \dd\mu(M-m_S;x,v)\,\,\chi_\psi^{(M-m_S)}(x,v)\,\widehat U_{{CM}|\boldsymbol A}^{(M)}(x,v)\bigotimes_{j\neq A}\widehat U_{j|\boldsymbol A}^{(m_j)}(x,v)}_{\displaystyle \widehat\pi_{\boldsymbol A}^{(M-m_S)}}\;.
      \label{eq_app:isometry-projector-jump-mass-sectors}
\end{equation}
where $\dd\mu(M-m_S;x,v)=(|M-m_S|/2\pi\hbar)\dd x\,\dd v$.

\subsubsection{Relational Weyl operators.}\label[appendix]{app:single-particle-jump-rel-Weyl}
Here, we compute the action of the jump on the full chart of \cref{eq:jump_map_action_chart_non_ideal}. Denoting $d\equiv(a,b)$, we show that the jump map applied to relational Weyl operators of \cref{eq_app:relational-system-Weyl} yields
\begin{align}
    \widehat V_A\widehat U_{i|A}(\phi,d)\widehat V_A^\dagger&=\int_{\sigma_A+m_S}^{\oplus}\dd M\,\chi_\psi^{(M-m_S)}\bigl(\alpha_i(M)d\bigr)\,\widehat\pi_{\boldsymbol A}^{(M)}\Bigg[\widehat U_{{CM}|\boldsymbol A}^{(M)}\bigl(0,\alpha_i(M)d\bigr)\nonumber\\
    &\otimes \widehat U_{i|\boldsymbol A}^{(m_i)}\bigl(\phi,(1+\alpha_i(M))d\bigr)\bigotimes_{j\neq i,A}\widehat U_{j|\boldsymbol A}^{(m_j)}\bigl(0,\alpha_i(M)d\bigr)\Bigg]\;.
    \label{eq_app:jump-weyl-full}
\end{align}
where $m_S = \sum_{i\neq A}m_i$ and $\alpha_i(M)=m_i/(M-m_S)$. At fixed total mass $M\in\sigma_A+m_S$, let $\alpha_i(M)=m_i/(M-m_S)$ and define
\begin{equation}
    \widehat x_{S|\boldsymbol A} =\frac{1}{m_S}\sum_{j\neq A}m_j\widehat x_{j|\boldsymbol A}\;,\;\; \widehat p_{S|\boldsymbol A} =\sum_{j\neq A}\widehat p_{j|\boldsymbol A}\;.
\end{equation}
We can now easily extract the image of each generator from the Weyl operators, which yields
\begin{equation}\label{eq_app:non-ideal-jump-generators}
    \begin{aligned}
        \widehat x_{i}- \widehat x^{(m_A)}_{A}
        &\longmapsto\frac{1}{m_i}\left[M\alpha_i(M)\widehat x_{{CM}|\boldsymbol A}^{(M)}+m_i\widehat x_{i|\boldsymbol A}+\alpha_i(M)\sum_{j\neq A}m_j\widehat x_{j|\boldsymbol A}\right]\widehat\pi_{\boldsymbol A}^{(M)} \\
        &\hphantom{\longmapsto}=\left[\widehat x_{i|\boldsymbol A}+\frac{m_S}{M-m_S}\widehat x_{S|\boldsymbol A}+\frac{M}{M-m_S}\widehat x_{{CM}|\boldsymbol A}^{(M)}\right]\widehat\pi_{\boldsymbol A}^{(M)} \coloneq \widehat x_{i|A}^{(M)} \,\cdot \widehat\pi_{\boldsymbol A}^{(M)}\\[3pt]
        \widehat x_{i}- \frac{m_i}{m_A}\widehat p^{(m_A)}_{A}&\longmapsto\left[-\alpha_i(M)\widehat p_{{CM}|\boldsymbol A}^{(M)}+\widehat p_{i|\boldsymbol A}+\alpha_i(M)\sum_{j\neq A}\widehat p_{j|\boldsymbol A}\right]\widehat\pi_{\boldsymbol A}^{(M)}\\
    &\hphantom{\longmapsto}=\left[\widehat p_{i|\boldsymbol A}-\frac{m_i}{M-m_S}\bigl(\widehat p_{{CM}|\boldsymbol A}^{(M)}-\widehat p_{S|\boldsymbol A}\bigr)\right]\widehat\pi_{\boldsymbol A}^{(M)} \coloneq \widehat x_{i|A}^{(M)} \,\cdot \widehat\pi_{\boldsymbol A}^{(M)}\;,
    \end{aligned}
\end{equation}
while $m_i \to m_i$. The minus sign in the momentum contribution of ${CM}|\boldsymbol A$ follows from the right-regular action. Since the ideal jump $\widehat V_{\boldsymbol A}$ maps $\widehat U_{A_L}^{(M-m_S)}(g)\otimes\widehat U_S^{(m_S)}(g)$ to $\widehat U_{CM}^{(M)}(g)$, \cref{eq_app:single-particle-jump-from-ideal} gives $\widehat U_A^{(M-m_S)}(g)\otimes\widehat U_S^{(m_S)}(g)\longmapsto\widehat U_{CM}^{(M)}(g)\widehat\pi_{\boldsymbol A}^{(M)}$. Therefore, the generators of global transformations are mapped to
\begin{equation}
    \frac{1}{M}\left[(M-m_S)\widehat x_A^{(M-m_S)}+\sum_{j\neq A}m_j\widehat x_j\right] \longmapsto \widehat x_{CM}^{(M)}\widehat\pi_{\boldsymbol A}^{(M)}\;,\;\; \widehat p_A^{(M-m_S)}+\sum_{j\neq A}\widehat p_j \longmapsto \widehat p_{CM}^{(M)}\widehat\pi_{\boldsymbol A}^{(M)}\;,\;\; M\mathbb I \longmapsto M\widehat\pi_{\boldsymbol A}^{(M)}\;.
\end{equation}
Together, these relations give the action of the jump on the full chart of \cref{eq:jump_map_action_chart_non_ideal}.

\begin{proof}    
First, \cref{eq_app:single-particle-jump-from-ideal} gives
\begin{equation}
    \widehat V_A\,\widehat U_{i|A}(\phi,d)\,\widehat V_A^\dagger=\widehat V_{\boldsymbol A}\bigl(\mathbb I_{A_R}\otimes\widehat U_{i|A_L}(\phi,d)\bigr)\widehat V_{\boldsymbol A}^\dagger\,\,\cdot\widehat\pi_{\boldsymbol A}\;.
\end{equation}
where $\widehat\pi_{\boldsymbol A}$ commutes with the l.h.s. by construction. It therefore suffices to compute the ideal jump of $\mathbb I_{A_R}\otimes\widehat U_{i|A_L}(\phi,d)$. Let $S$ contain all particles $j\neq A$, with $m_S=\sum_{j\neq A}m_j$. We write $z=(x,v)$, $d=(a,b)$, $\omega(z,d)=va-xb$, and suppress the central argument of a Weyl operator when it is zero. For $i\in S$, let $\alpha_i=m_i/m_A$. Inserting the configuration-state expansion of $\widehat R_{\boldsymbol A}$ on both sides of the relational Weyl operator in \cref{eq_app:relational-system-Weyl}, we obtain
\begin{equation}
    \begin{aligned}
        &\widehat R_{\boldsymbol A}^{\dagger}\bigl(\mathbb I_{A_R}\otimes\widehat U_{i|A_L}(\phi,d)\bigr)\widehat R_{\boldsymbol A}\\
        &=\int\dd\mu(g)\,\dd\mu(g^\prime )\,\ketbra{g}{g}_{\boldsymbol A}\left[\int_{\sigma_A}^{\oplus}\dd m_A\,\chi_\psi^{(m_A)}(\alpha_i d)\,\widehat U_{A_L}^{(m_A)\dagger}(\alpha_i d)\otimes\mathbb I_{A_R}^{(m_A)}\right]\ketbra{g^\prime }{g^\prime }_{\boldsymbol A}\otimes\widehat U_S^\dagger(g)\widehat U_i(\phi,d)\widehat U_S(g^\prime )\;,    
    \end{aligned}
\end{equation}
where $g=(\theta,z)$ and $g^\prime =(\theta^\prime ,z^\prime )$. Expanding the configuration states as in \cref{eq_app:def-configuration-state-regular-rep-Galilei}, the overlap on $A_R$ gives $\braket{p}{p^\prime }_{A_R}=\delta(p-p^\prime )$, leaving a trace on $A_L$. The contribution of the sector $m_A$ to the frame matrix element is therefore
\begin{equation}
    \begin{aligned}
         &|m_A|\,\Tr\!\left[\widehat U_{A_L}^{(m_A)\dagger}(g)\widehat U_{A_L}^{(m_A)\dagger}(\alpha_i d)\widehat U_{A_L}^{(m_A)}(g^\prime )\right]\\
        &=|m_A|\,e^{\frac{i}{\hbar}[m_A(\theta^\prime -\theta)+\frac{m_i}{2}\omega(z,d)]}\Tr\!\left[\widehat U_{A_L}^{(m_A)\dagger}(z+\alpha_i d)\widehat U_{A_L}^{(m_A)}(z^\prime )\right]\\
        &=2\pi\hbar\,e^{\frac{i}{\hbar}[m_A(\theta^\prime -\theta)+\frac{m_i}{2}\omega(z,d)]}\delta^{(2)}(z^\prime -z-\alpha_i d)\;,   
    \end{aligned}
\end{equation}
where the first equality follows from the Weyl composition law and the second from Weyl orthogonality. The factor $|m_A|$ comes from the two configuration kets. Integrating over $z^\prime $ then gives
\begin{equation}
    \int_{\sigma_A}\dd m_A\,\chi_\psi^{(m_A)}(\alpha_i d)\int\dd\mu(\theta,z)\,\frac{\dd\theta^\prime }{2\pi\hbar}\,e^{\frac{i}{\hbar}[m_A(\theta^\prime -\theta)+\frac{m_i}{2}\omega(z,d)]}\ketbra{(\theta,z)}{(\theta^\prime ,z+\alpha_i d)}_{\boldsymbol A}\otimes\widehat U_S^\dagger(\theta,z)\widehat U_i(\phi,d)\widehat U_S(\theta^\prime ,z+\alpha_i d)\;.
\end{equation}
We now expand the outer configuration ket and bra in mass sectors,
\begin{equation}
    \ketbra{(\theta,z)}{(\theta^\prime ,z+\alpha_i d)}_{\boldsymbol A} =\int\dd m\,\dd m^\prime \,\sqrt{|mm^\prime |}\, e^{\frac{i}{\hbar}(m\theta-m^\prime \theta^\prime )} \ket z^{(m)}{}^{(m^\prime )}\!\bra{z+\alpha_i d}\;,
\end{equation}
where $\ket{z}^{(m)}$ denotes the fixed-mass ket with the factor $\sqrt{|m|}$ written outside. Collecting the phases proportional to $\theta$ and $\theta^\prime $, including those from $\widehat U_S^\dagger(\theta,z)$ and $\widehat U_S(\theta^\prime ,z+\alpha_i d)$, gives
\begin{equation}
    \int\dd\theta\,\dd\theta^\prime \,e^{\frac{i}{\hbar}[(m-m_A-m_S)\theta+(m_A+m_S-m^\prime )\theta^\prime ]}=(2\pi\hbar)^2\delta(m-M)\delta(m^\prime -M)\;,\;\; M=m_A+m_S\;.
\end{equation}
After integrating over $m,m^\prime $, the contribution in the output sector $M$ reads
\begin{equation}
    \chi_\psi^{(m_A)}(\alpha_i d) \int\frac{|M|\,\dd x\,\dd v}{2\pi\hbar}\, e^{\frac{i}{2\hbar}m_i\omega(z,d)} \ket z^{(M)}{}^{(M)}\!\bra{z+\alpha_i d} \otimes\widehat U_S^\dagger(z)\widehat U_i(\phi,d) \widehat U_S(z+\alpha_i d)\;.
\end{equation}
Finally, using the Weyl composition law, we have
\begin{equation}
    {}^{(M)}\!\bra{z+\alpha_i d} ={}^{(M)}\!\bra z\, e^{-\frac{i}{2\hbar}M\alpha_i\omega(z,d)} \widehat U_{A_L}^{(M)\dagger}(\alpha_i d)\;,\;\; \widehat U_S(z+\alpha_i d) = \widehat U_S(\alpha_i d)\widehat U_S(z)\,e^{\frac{i}{2\hbar}m_S\alpha_i\omega(z,d)}\;.
\end{equation}
The three phases cancel since $m_i-M\alpha_i+m_S\alpha_i=0$. We denote
\begin{equation}
   \widehat T_i \coloneq \widehat U_i(\phi,d)\widehat U_S(\alpha_i d) =\widehat U_i\bigl(\phi,(1+\alpha_i)d\bigr) \bigotimes_{j\neq i,A}\widehat U_j(\alpha_i d)\;,
\end{equation}
so we are left with
\begin{equation}
    \chi_\psi^{(m_A)}(\alpha_i d) \left(\int\frac{|M|\,\dd[2]{z}}{2\pi\hbar}\, \ketbra{z}{z}^{(M)}_{\boldsymbol A} \otimes\widehat U_S^\dagger(z)\widehat T_i\widehat U_S(z)\right) \widehat U_{A_L}^{(M)\dagger}(\alpha_i d)\;.
\end{equation}
Now, using composition laws it is easy to see that $\widehat{T}_i$ contributes the phase
\begin{equation}
   \widehat{U}_S^{,\dagger}(z)\widehat T_i\widehat U_S(z) = \widehat T_i \exp\!\left[-\frac{i}{\hbar} \left(m_i(1+\alpha_i)+\sum_{j\neq i,A}m_j\alpha_i\right) \omega(z,d)\right] =\widehat T_ie^{-\frac{i}{\hbar}M\alpha_i\omega(z,d)}\;.
\end{equation}
We are then left with the integral in parentheses. Recall from \cref{app:reg-rep_2-particles} that, in the mass sector $M$, $\ket{x,v}_{\boldsymbol A}^{(M)}$ is a joint eigenstate of $\widehat x_{A_1}^{(M)}$ and $\widehat v_{A_2}$ with eigenvalues $x$ and $v$. Since these observables commute, their joint spectral decomposition gives
\begin{equation}
    \int\frac{|M|\,\dd[2]{z}}{2\pi\hbar}\, \ketbra{z}{z}^{(M)}_{\boldsymbol A}\, e^{-\frac{i}{\hbar}M\alpha_i\omega(z,d)} = \exp\!\left[-\frac{i}{\hbar}M\alpha_i \bigl(a\widehat v_{A_2}^{(M)}-b\widehat x_{A_1}^{(M)}\bigr)\right]\;.
\end{equation}
Using $M\widehat v_{A_2}^{(M)}=\widehat p_{A_L}^{(M)}-\widehat p_{A_R}^{(M)}$ and $\widehat x_{A_1}^{(M)}=\widehat x_{A_L}^{(M)}+\widehat x_{A_R}^{(M)}$, the exponential factorises into the left and right actions,
\begin{equation}
    \exp\!\left[-\frac{i\alpha_i}{\hbar}\bigl(a\widehat p_{A_L}^{(M)}-Mb\widehat x_{A_L}^{(M)}\bigr)\right]\exp\!\left[\frac{i\alpha_i}{\hbar}\bigl(a\widehat p_{A_R}^{(M)}+Mb\widehat x_{A_R}^{(M)}\bigr)\right]=\widehat U_{A_L}^{(M)}(\alpha_i d)\,\widehat U_{A_R}^{(M)}(\alpha_i d)\;.
\end{equation}
Combining these results, restoring the mass integral and applying the isomorphism $\widehat F_{\boldsymbol A}$, we obtain \cref{eq_app:jump-weyl-full}.
\end{proof}

\subsubsection{Induced factorisation.}\label[appendix]{app:single-particle-jump-ind-fact}
At fixed $M=m_A+m_S$, the ideal jump separates the global centre of mass from the relational factors (see \cref{app:reg-rep}),
\begin{equation}
    \mathcal H_{CM}^{(M)}\otimes\mathcal H_{\mathrm{rel}|\boldsymbol A}^{(M)}\;, \;\; \mathcal H_{\mathrm{rel}|\boldsymbol A}^{(M)} =\mathcal H_{CM|\boldsymbol A}^{(M)} \otimes\bigotimes_{i\neq A}\mathcal H_{i|\boldsymbol A}\;.
\end{equation}
The projector $\widehat\pi_{\boldsymbol A}$ only acts on the relational factor. Writing $m_S=\sum_{i\neq A}m_i$ and $\sigma_{AS}=\sigma_A+m_S$, \cref{eq_app:isometry-projector-jump-mass-sectors} reads
\begin{equation}
    \widehat\pi_{\boldsymbol A} =\int_{\sigma_{AS}}^\oplus\dd M\, \left[ \mathbb I_{CM}^{(M)} \otimes \bigl(\widehat\pi_{\boldsymbol A}^{(M-m_S)}\bigr)_{\mathrm{rel}|\boldsymbol A} \right]\;,
\end{equation}
where the superscript $M-m_S$ labels the mass of the collective mode fixed by the projector. More generally, if $S$ admits several masses, the allowed system masses at fixed $M$ are $\sigma_{S|A}(M)=\sigma_S\cap(M-\sigma_A)$. For fixed $m_S$, the induced Hilbert space factorisation is therefore
\begin{equation}
    \mathcal H_{\mathrm{kin}} \simeq \int_{\sigma_A+m_S}^{\oplus}\dd M\, \left(\mathcal H_{CM}^{(M)} \otimes \mathcal H_{\mathrm{rel}|\boldsymbol A}^{\pi_{\boldsymbol A},(M)}\right)\;, \;\; \mathcal H_{\mathrm{rel}|\boldsymbol A}^{\pi_{\boldsymbol A},(M)} \coloneq\operatorname{Im}\!\left[ \bigl(\widehat\pi_{\boldsymbol A}^{(M-m_S)}\bigr)_{\mathrm{rel}|\boldsymbol A}\right]\;.
    \label{eq_app:single-particle-induced-factorisation}
\end{equation}
The relational chart in \cref{eq:jump_map_action_chart_non_ideal} of the main text identifies the two factors explicitly. The global centre of mass pair acts on the first, while all $N-1$ relational pairs act on the second. Indeed, before the ideal jump the particle-relative observables act on $A_L,S$ and commute with the auxiliary pair on $A_R$. Their images therefore commute with the collective pair $(\widehat x_{\pi_{\boldsymbol A}},\widehat p_{\pi_{\boldsymbol A}})$ and preserve the projected relational space. Since these observables generate the full relational algebra before the jump, their images generate the full algebra on this single relational block. This identifies $\mathcal H_{\mathrm{rel}|\boldsymbol A}^{\pi_{\boldsymbol A},(M)}\simeq\mathcal H_{\mathrm{rel}|A}^{(M)}$. At fixed $M$, the factorisation of $\mathcal H_{\mathrm{rel}|\boldsymbol A}^{(M)}$ can be read directly from the transformed chart. The collective mode can be isolated explicitly and, at fixed $M$, its algebra $\mathcal A_{\pi_{\boldsymbol A}}^{(M)}=\langle(\widehat x_{\pi_{\boldsymbol A}}^{(M-m_S)},\widehat p_{\pi_{\boldsymbol A}}^{(M-m_S)})\rangle$ commutes with $\mathcal A_{\mathrm{rel}|A}^{(M)}\coloneq\bigvee_{i\neq A}\mathcal A_{i|A}^{(M)}$, where each $\mathcal A_{i|A}^{(M)}$ is generated by the relational position and momentum in \cref{eq_app:non-ideal-jump-generators}. Together these two algebras generate the full relational algebra in this sector and induce the factorisation
\begin{equation}
    \mathcal H_{\mathrm{rel}|\boldsymbol A}^{(M)} \simeq \mathcal H_{\pi_{\boldsymbol A}}^{(M)} \otimes \mathcal H_{\mathrm{rel}|A}^{(M)}\;.
\end{equation}
On this space, the projector takes the form $\ketbra{M-m_s;\overline{\psi}}{M-m_s;\overline{\psi}}_{\pi_{\boldsymbol A}}\otimes\mathbb I_{\mathrm{rel}|A}^{(M)}$, while the particle-relative algebras $\mathcal A_{i|A}^{(M)}$ act jointly on the second factor.

\subsection{QRFT}\label[appendix]{app:single-particle-QRFT}

On the image of $\widehat\pi_{\boldsymbol A}$, the jump map is invertible, with inverse
\begin{equation}
    \widehat V_A^\dagger =\bigl(\widehat E_{A\to\boldsymbol A}^\dagger\otimes\mathbb I_S\bigr) \widehat V_{\boldsymbol A}^\dagger\;.
\end{equation}
The adjoint ideal jump first returns to the kinematical factorisation. The adjoint embedding then contracts $A_R$ with the seed in the corresponding mass sector and identifies $A_L$ with $A$. For mass-preserving observables, this gives
\begin{equation}
    \mathrm V_A^\dagger =\int_{\sigma_A}^{\oplus}\dd m_A\, \mathrm{swap}(A_L\to A) \circ\mathcal C_{\,\overline\psi_A,A_R}^{(m_A)}\circ \mathrm V_{\boldsymbol A}^\dagger\;,\;\;\mathcal C_{\,\overline\psi_A,A_R}^{(m_A)}[\widehat X]={}_{A_R}\bra{m_A;\overline\psi_A}\widehat X
      \ket{m_A;\overline\psi_A}_{A_R}.
\end{equation}

With the inverse jump, we can define the QRFT. Let $B$ be the new reference particle. We keep the masses of the particles $j\neq A,B$ fixed and retain the direct integrals over both frame masses. A QRFT from A to B is defined as
\begin{equation}
    \widehat{S}_{A\to B} = \widehat{\mathcal V}_B\circ \widehat{\mathcal V}_A^\dagger\;,
\end{equation}
where
\begin{equation}
    \mathcal V_A^\dagger =\int_{\sigma_A}^{\oplus}\dd m_A \Bigl[\mathrm{swap}(A_L\to A) \circ\mathcal C_{\overline\psi_A,A_R}^{(m_A)} \circ\mathrm V_{\boldsymbol A}^\dagger\Bigr]\;,\;\; \widehat{\mathcal V}_B =\int_{\sigma_B}^{\oplus}\dd m_B\,\Bigl[\pi_{\boldsymbol B}^{(M)}\circ\mathrm V_{\boldsymbol B}\circ i_{B_R}\circ\mathrm{swap}(B\to B_L)\Bigr]\;.
\end{equation}
where 
\begin{equation}
   \mathcal C_{\overline\psi_A,A_R}^{(m_A)}[\,\cdot\,]  =\prescript{}{A_R}{\bra{m_A;\overline\psi_A}} \cdot
      \ket{m_A;\overline\psi_A}_{A_R}\;.
\end{equation}
The QRFT can be re-arranged in the following form
\begin{equation}
    \mathrm{S}_{A\to B}=\int_{\sigma_A}^{\oplus}\dd m_A \int_{\sigma_B}^{\oplus}\dd m_B\, \Bigl[ \widehat{\pi}_{\boldsymbol B}^{(M)}\circ\mathrm{swap}(A_L\to A)\circ\mathcal C_{\,\overline\psi_A,A_R}^{(m_A)}\circ\underbrace{\bigl({\mathrm V}_{\boldsymbol B} \circ{\mathrm V}_{\boldsymbol A}^\dagger\bigr)}_{\displaystyle\widehat{S}_{\boldsymbol A\to\boldsymbol B}}\circ i_{B_R}\circ\mathrm{swap}(B\to B_L)\Bigr]\;.
    \label{eq_app:nonideal-qrft-from-ideal}
\end{equation}
Thus we first identify $B$ with $B_L$ and extend the observable by the identity on $B_R$. We then apply the ideal QRFT of \cref{app:reg-rep}, take the matrix element on $A_R$ in the state $\ket{m_A;\overline\psi_A}_{A_R}$, and identify $A_L$ with $A$. Finally, $\widehat\pi_{\boldsymbol B}^{(M)}$ restricts the observable to the image of the jump into $B$'s perspective. In the following, we fix $(m_A,m_B)$ and compute the action of this integrand on the relational chart.

\subsubsection{Relational Weyl operators}
We apply $\widehat S_{A\to B}$ to the relational Weyl operators already expressed in the perspective of $A$ in \cref{eq_app:jump-weyl-full}, that we report here
\begin{equation}
    \bigl(\widehat V_A\widehat U_{i|A}(\phi,d)\widehat V_A^\dagger\bigr)^{(M)} =\chi_\psi^{(m_A)}(\alpha_i d)\,\widehat\pi_{\boldsymbol A}^{(M)} \Bigg[\widehat U_{{CM}|\boldsymbol A}^{(M)}(0,\alpha_i d) \otimes\widehat U_{i|\boldsymbol A}^{(m_i)}\bigl(\phi,(1+\alpha_i)d\bigr)\bigotimes_{j\neq i,A}\widehat U_{j|\boldsymbol A}^{(m_j)}(0,\alpha_i d)\Bigg]\;.
    \label{eq_app:qrft-chart-input}
\end{equation}
Here $m_S=\sum_{j\neq A}m_j$, $m_A=M-m_S$, $\alpha_i=m_i/(M-m_S)$ and $d=(a,b)$. Below, we will separately show the following results.

\paragraph*{Particle $i\neq A,B$.}
For a particle distinct from both frames, the QRFT gives
\begin{equation}
    \widehat S_{A\to B}^{(M)}\bigl(\widehat V_A\widehat U_{i|A}(\phi,d)\widehat V_A^\dagger\bigr)^{(M)} \widehat S_{A\to B}^{(M)\dagger}= \chi_\psi^{(m_A)}(\alpha_i d)\,\Bigl[\widehat U_{i|\boldsymbol B}^{(m_i)}(\phi,d)\otimes\widehat U_{A|\boldsymbol B}^{(m_A)\dagger}(0,\alpha_i d)\Bigr]\widehat\pi_{\boldsymbol B}^{(M)}\;.
    \label{app_bounded_QRFT:system}
\end{equation}

\paragraph*{Particle $i=B$.}
For the new reference particle, put $\alpha_B=m_B/(M-m_S)$ and $c_B=1+\alpha_B$. The QRFT gives
\begin{equation}
    \widehat S_{A\to B}^{(M)} \bigl(\widehat V_A\widehat U_{B|A}(\phi,d)\widehat V_A^\dagger\bigr)^{(M)} \widehat S_{A\to B}^{(M)\dagger}= \chi_\psi^{(m_A)}(\alpha_B d)e^{i m_B\phi/\hbar} \Bigg[\widehat U_{A|\boldsymbol B}^{(m_A)\dagger}(0,c_B d) \otimes\widehat U_{{CM}|\boldsymbol B}^{(M)\dagger}(0,d) \bigotimes_{j\neq A,B}\widehat U_{j|\boldsymbol B}^{(m_j)\dagger}(0,d)\Bigg] \widehat\pi_{\boldsymbol B}^{(M)}\;.
    \label{app_bounded_QRFT:B|A}
\end{equation}
Notice that, as happens for ideal QRFS (see \cref{sec:ideal_QRF_galilei}), the extra particle $CM|\boldsymbol{B}$ appears in the transformation. The full operators are the direct integral of these expressions over $M\in\sigma_A+m_S$. The factor $\chi_\psi^{(m_A)}(\alpha_i d)$, which encodes the unsharpness of $A$'s POVM, is unchanged by the QRFT, since this passive transformation expresses the same observable in the perspective of $B$. From these results, we recover \cref{eq:non-ideal-QRFT-charts} by looking at each generator contained in the Weyl operators. For $i\neq A,B$, we find
\begin{equation}
    \widehat x_{i|A}^{(M)}\widehat\pi_{\boldsymbol A}^{(M)}\longmapsto \bigl(\widehat x_{i|\boldsymbol B}-\widehat x_{A|\boldsymbol B}\bigr) \widehat\pi_{\boldsymbol B}^{(M)}\;,\;\;    \widehat p_{i|A}^{(M)}\widehat\pi_{\boldsymbol A}^{(M)}\longmapsto \bigl(\widehat p_{i|\boldsymbol B}-\alpha_i\widehat p_{A|\boldsymbol B}\bigr) \widehat\pi_{\boldsymbol B}^{(M)}\;.
\end{equation}
while for $i=B$ we find
\begin{equation}
    \begin{gathered}
        \widehat x_{B|A}^{(M)}\widehat\pi_{\boldsymbol A}^{(M)}\longmapsto -\frac{1}{m_B}\Bigl[(m_A+m_B)\widehat x_{A|\boldsymbol B} +M\widehat x_{{CM}|\boldsymbol B}^{(M)} +\sum_{j\neq A,B}m_j\widehat x_{j|\boldsymbol B}\Bigr]\widehat\pi_{\boldsymbol B}^{(M)}\;,\\
    \widehat p_{B|A}^{(M)}\widehat\pi_{\boldsymbol A}^{(M)} \longmapsto \Bigl[-(1+\alpha_B)\widehat p_{A|\boldsymbol B} +\widehat p_{{CM}|\boldsymbol B}^{(M)} -\sum_{j\neq A,B}\widehat p_{j|\boldsymbol B}\Bigr]\widehat\pi_{\boldsymbol B}^{(M)}\;.
    \end{gathered}
\end{equation}
The position is found by dividing by $m_B$ the boost coefficients in the three Weyl operators of \cref{app_bounded_QRFT:B|A}, that are $-m_Ac_B$, $-M$ and $-m_j$, respectively. Finally, defining
\begin{equation}
    (M-m_B)\widehat x_{S|\boldsymbol B}=\sum_{j\neq B}m_j\widehat x_{j|\boldsymbol B}\;,
    \;\; \widehat p_{S|\boldsymbol B}=\sum_{j\neq B}\widehat p_{j|\boldsymbol B}\;.
\end{equation}
recovers \cref{eq_app:jump-weyl-full} in the main text.

\subsubsection{Proofs}

Using \cref{eq_app:nonideal-qrft-from-ideal}, we compute the QRFT on the relational Weyl operators of \cref{eq_app:jump-weyl-full}, that we report here
\begin{equation}
    \begin{aligned}
        \widehat V_A\widehat U_{i|A}(\phi,d)\widehat V_A^\dagger
    &=\int_{\sigma_A+m_S}^{\oplus}\dd M\, \chi_\psi^{(M-m_S)}\bigl(\alpha_i(M)d\bigr)\, \widehat\pi_{\boldsymbol A}^{(M)} \Bigg[ \widehat U_{{CM}|\boldsymbol A}^{(M)}\bigl(0,\alpha_i(M)d\bigr)\\
    &\otimes \widehat U_{i|\boldsymbol A}^{(m_i)} \bigl(\phi,(1+\alpha_i(M))d\bigr) \bigotimes_{j\neq i,A} \widehat U_{j|\boldsymbol A}^{(m_j)}\bigl(0,\alpha_i(M)d\bigr) \Bigg]\;.
    \label{eq_app:non-ideal-QRFT-jump-Weyl}
    \end{aligned}
\end{equation}
We can first identify $B$ with $B_L$, extend by the identity on $B_R$ and then directly compute ideal QRFT $\widehat S_{\boldsymbol A\to\boldsymbol B}= \mathcal{P}_{\boldsymbol A\to\boldsymbol B} \, \widehat C_{\boldsymbol A\to\boldsymbol B}$ where $\mathcal{P}_{\boldsymbol A\to\boldsymbol B}$ is the parity swap operator, maping $\ket h_{\boldsymbol B|\boldsymbol A}$ to $\ket{h^{-1}}_{\boldsymbol A|\boldsymbol B}$ and exchanging the frame labels on the remaining factors, while
\begin{equation}
    \widehat C_{\boldsymbol A\to\boldsymbol B} =\int\dd\mu(g)\,\ketbra{g^{-1}}{g}_{\boldsymbol B|\boldsymbol A} \otimes\widehat U_{{CM}|\boldsymbol A}^\dagger(g) \bigotimes_{j\neq A,B}\widehat U_{j|\boldsymbol A}^\dagger(g)\;.
      \label{eq_app:active_QRFT}
\end{equation}
We write $g=(\theta,z)$, $z=(x,v)$ and $d=(a,b)$, with $\omega(z,d)=va-xb$. We provide a detailed derivation for $i\neq A,B$. The same steps can be applied to the case $i=B$. 

\paragraph*{Proof for $i\neq A,B$.}
Denote by $\widehat U_\mu(g)$ the joint action on the extra particle and the particles $j\neq i,A,B$, which carries mass
\begin{equation}
    m_\mu=-M+\sum_{j\neq i,A,B}m_j=-(m_A+m_B+m_i)\;.
\end{equation}
Applying $\widehat C_{\boldsymbol A\to\boldsymbol B}$ of \cref{eq_app:active_QRFT} to \cref{eq_app:non-ideal-QRFT-jump-Weyl} for $i\neq A,B$ gives
\begin{equation}
    \begin{aligned}
        \int\dd\mu(g)\,\dd\mu(g^\prime )\,&\ketbra{g^{-1}}{(g^\prime )^{-1}}_{\boldsymbol B|\boldsymbol A}\, \prescript{}{\boldsymbol B|\boldsymbol A}{\bra{g}} \widehat U_{B_L|\boldsymbol A}^{(m_B)}(0,\alpha_i d) \ket{g^\prime }_{\boldsymbol B|\boldsymbol A}\\
        &\otimes\widehat U_{i|\boldsymbol A}^\dagger(g) \widehat U_{i|\boldsymbol A}\bigl(\phi,(1+\alpha_i)d\bigr) \widehat U_{i|\boldsymbol A}(g^\prime ) \otimes\widehat U_\mu^\dagger(g) \widehat U_\mu(0,\alpha_i d) \widehat U_\mu(g^\prime )\;.
    \end{aligned}
\end{equation}
Using the composition law and the orthogonality of the configuration states we write
\begin{equation}
    \prescript{}{\boldsymbol B|\boldsymbol A}{\bra{g}} \widehat U_{B_L|\boldsymbol A}^{(m_B)}(0,\alpha_i d) \ket{g^\prime }_{\boldsymbol B|\boldsymbol A} =2\pi\hbar\, e^{\frac{i}{\hbar}m_B[\theta^\prime -\theta-\frac{\alpha_i}{2}\omega(z,d)]} \delta^{(2)}(z^\prime -z+\alpha_i d)\;.
    \label{eq_app:qrft-i-kernel}
\end{equation}
Integrating over $z^\prime $ sets $z^\prime =z-\alpha_i d$. We now collect the phases depending on $\theta,\theta^\prime $. Expanding the configuration states of the factor $\boldsymbol{B}|\boldsymbol{A}$ over mass sectors $m,m^\prime $ gives $e^{i(m^\prime \theta^\prime -m\theta)/\hbar}$, while the Weyl operators together contribute $e^{i(m_B+m_i+m_\mu)(\theta^\prime -\theta)/\hbar}$. Since $m_B+m_i+m_\mu=-m_A$, integrating over $\theta,\theta^\prime $ gives
\begin{equation}
    \int\dd\theta\,\dd\theta^\prime \, e^{\frac{i}{\hbar}[(m_A-m)\theta+(m^\prime -m_A)\theta^\prime ]} =(2\pi\hbar)^2\delta(m-m_A)\delta(m^\prime -m_A)\;.
\end{equation}
The two delta functions therefore select $m=m^\prime =m_A$. Then, after setting $z^\prime =z-\alpha_i d$, the composition law we write
\begin{equation}
    \begin{gathered}
        \widehat U_\mu^\dagger(0,z) \widehat U_\mu(0,\alpha_i d) \widehat U_\mu(0,z-\alpha_i d) =e^{-\frac{i}{2\hbar}m_\mu\alpha_i\omega(z,d)}\mathbb I_\mu\;,\\
    \widehat U_{i|\boldsymbol A}^\dagger(0,z) \widehat U_{i|\boldsymbol A}\bigl(\phi,(1+\alpha_i)d\bigr) \widehat U_{i|\boldsymbol A}(0,z-\alpha_i d)=e^{-\frac{i}{2\hbar}m_i(2+\alpha_i)\omega(z,d)} \widehat U_{i|\boldsymbol A}(\phi,d)\;.
    \end{gathered}
\end{equation}
Combining these two phases with the phase in \cref{eq_app:qrft-i-kernel} gives $e^{-i m_i\omega(z,d)/(2\hbar)}$, since
\begin{equation}
    m_B\alpha_i+m_\mu\alpha_i+m_i(2+\alpha_i) =\alpha_i(m_B+m_\mu+m_i)+2m_i =-\alpha_i m_A+2m_i=m_i\;.
\end{equation}
We are then left with the following integral
\begin{equation}
    \int\frac{|m_A|\,\dd[2]{z}}{2\pi\hbar}\, e^{-\frac{i}{2\hbar}m_i\omega(z,d)} \ket{(0,-z)}_{\boldsymbol B|\boldsymbol A}^{(m_A)} \prescript{(m_A)}{\boldsymbol B|\boldsymbol A}{\bra{(0,-z+\alpha_i d)}}\;.
\end{equation}
Using the right action to shift the bra back to $(0,-z)$ gives
\begin{equation}
    \prescript{(m_A)}{\boldsymbol B|\boldsymbol A}{\bra{(0,-z+\alpha_i d)}} =e^{-\frac{i}{2\hbar}m_i\omega(z,d)} \prescript{(m_A)}{\boldsymbol B|\boldsymbol A}{\bra{(0,-z)}}\,\widehat U_{B_R|\boldsymbol A}^{(m_A)}(0,\alpha_i d)\;.
\end{equation}
The two half-phases add and leave us with (see previous proofs, \emph{e.g.} \cref{eq_app:jump-weyl-full})
\begin{equation}
    \int\frac{|m_A|\,\dd[2]{z}}{2\pi\hbar}\, \ketbra{(0,z)}{(0,z)}_{\boldsymbol B|\boldsymbol A}^{(m_A)} e^{\frac{i}{\hbar}m_i\omega(z,d)} = \widehat U_{B_L|\boldsymbol A}^{(m_A)\dagger}(0,\alpha_i d) \otimes\widehat U_{B_R|\boldsymbol A}^{(m_A)\dagger}(0,\alpha_i d)\;.
    \label{eq_app:qrft-diagonal-integral}
\end{equation}
The right factor cancels $\widehat U_{B_R|\boldsymbol A}^{(m_A)}(0,\alpha_i d)$ from the shifted bra. Putting all results together we get 
\begin{equation}
    \chi_\psi^{(m_A)}(\alpha_i d)\, \widehat U_{B_L|\boldsymbol A}^{(m_A)\dagger}(0,\alpha_i d) \otimes\widehat U_{i|\boldsymbol A}^{(m_i)}(\phi,d)\;.
\end{equation}
Applying the swap operator then exchange labels $\boldsymbol{A} \leftrightarrow\boldsymbol{B}$. Finally, (see \cref{eq_app:nonideal-qrft-from-ideal}) identifying $A_L$ with $A$ and restricting to the image of the jump into $B$ gives \cref{app_bounded_QRFT:system}.

\paragraph*{Proof for $i=B$.}
We follow the same steps as for $i\neq A,B$. Applying $\widehat C_{\boldsymbol A\to\boldsymbol B}$ of \cref{eq_app:active_QRFT} to \cref{eq_app:non-ideal-QRFT-jump-Weyl} for $i=B$ gives 
\begin{equation}
    \chi_\psi^{(m_A)}(\alpha_Bd)\,e^{im_B\phi/\hbar}\, \widehat U_{B_L|\boldsymbol A}^{(m_A)\dagger}(0,c_Bd) \otimes\widehat U_\mu^\dagger(0,d)\;.
\end{equation}
where $\mu=(i|\boldsymbol{A}, CM|\boldsymbol{A},)$. Applying the swap operator then exchange labels, identifying $A_L$ with $A$ and restricting to the image of the jump into $B$ gives \cref{app_bounded_QRFT:system}.

\end{document}